\documentclass[11pt,a4paper,reqno]{amsart}
\usepackage{mathtools}
\usepackage[T1]{fontenc}
\IfFileExists{newtxmath.sty}{%
  \usepackage{newtxtext}
  \usepackage[smallerops]{newtxmath}
}{\usepackage{lmodern}}
\usepackage{microtype}
\usepackage{tikz-cd}
\usepackage[%
 colorlinks,linkcolor=teal,citecolor=teal,urlcolor=teal]{hyperref}

\usepackage{fullpage}
\usepackage{booktabs}
\usepackage[foot]{amsaddr}
\numberwithin{equation}{section}
\allowdisplaybreaks[2]
\usepackage{enumitem}
\setenumerate{label=(\arabic*),nosep}
\setitemize{nosep}
\usepackage[nameinlink,capitalise]{cleveref}
\theoremstyle{definition}

\newtheorem{mthm}{Theorem}

\crefname{mthm}{Theorem}{Theorems}
\Crefname{mthm}{Theorem}{Theorems}

\newtheorem{thm}{Theorem}[section]
\newtheorem{lem}[thm]{Lemma}
\newtheorem{prp}[thm]{Proposition}
\newtheorem{cor}[thm]{Corollary}
\newtheorem{rmk}[thm]{Remark}
\crefname{thm}{Theorem}{Theorems}
\Crefname{thm}{Theorem}{Theorems}
\crefname{lem}{Lemma}{Lemmas}
\Crefname{lem}{Lemma}{Lemmas}
\crefname{prp}{Proposition}{Propositions}
\Crefname{prp}{Proposition}{Propositions}
\crefname{cor}{Corollary}{Corollaries}
\Crefname{cor}{Corollary}{Corollaries}
\crefname{rmk}{Remark}{Remarks}
\Crefname{rmk}{Remark}{Remarks}

\crefname{section}{\S\!}{\S\S\!}
\Crefname{section}{\S\!}{\S\S\!}
\crefname{subsection}{\S\!}{\S\S\!}
\Crefname{subsection}{\S\!}{\S\S\!}

\newcommand{\cp}{2\pi\rmi}
\newcommand{\ep}{\epsilon}
\newcommand{\oh}{\Omega_{\frh}}
\newcommand{\pd}{\partial}
\newcommand{\ceq}{\coloneqq}
\newcommand{\lto}{\longrightarrow}
\newcommand{\mto}{\mapsto}
\newcommand{\lmto}{\longmapsto}
\newcommand{\bbA}{\mathbb{A}}
\newcommand{\bbC}{\mathbb{C}}
\newcommand{\bbL}{\mathbb{L}}
\newcommand{\bbR}{\mathbb{R}}
\newcommand{\bbZ}{\mathbb{Z}}
\newcommand{\bfG}{\mathbf{G}}
\newcommand{\orb}{\mathrm{orb}}
\newcommand{\rmd}{\mathrm{d}}
\newcommand{\rmi}{\mathrm{i}}
\newcommand{\rsp}{\mathrm{sp}}
\newcommand{\rres}{\mathrm{res}}
\newcommand{\tred}{\mathrm{red}}
\newcommand{\tree}{\mathrm{tree}}
\newcommand{\sfh}{\mathsf{h}}
\newcommand{\sfH}{\mathsf{H}}
\newcommand{\sfM}{\mathsf{M}}
\newcommand{\clA}{\mathcal{A}}
\newcommand{\clD}{\mathcal{D}}
\newcommand{\clE}{\mathcal{E}}
\newcommand{\clF}{\mathcal{F}}
\newcommand{\clG}{\mathcal{G}}
\newcommand{\clH}{\mathcal{H}}
\newcommand{\clJ}{\mathcal{J}}
\newcommand{\clL}{\mathcal{L}}
\newcommand{\clM}{\mathcal{M}}
\newcommand{\clO}{\mathcal{O}}
\newcommand{\clP}{\mathcal{P}}
\newcommand{\clQ}{\mathcal{Q}}
\newcommand{\clR}{\mathcal{R}}
\newcommand{\clS}{\mathcal{S}}
\newcommand{\clT}{\mathcal{T}}
\newcommand{\clV}{\mathcal{V}}
\newcommand{\clX}{\mathcal{X}}
\newcommand{\clY}{\mathcal{Y}}
\newcommand{\clZ}{\mathcal{Z}}
\newcommand{\frg}{\mathfrak{g}}
\newcommand{\frh}{\mathfrak{h}}
\newcommand{\fsl}{\mathfrak{sl}}
\newcommand{\du}{\rmd_u}
\newcommand{\dsp}{\rmd_{\rsp}}
\newcommand{\rclM}{\wt{\clM}}
\newcommand{\rclX}{\wt{\clX}}
\newcommand{\ad}{\operatorname{ad}}
\newcommand{\id}{\operatorname{id}}
\newcommand{\im}{\operatorname{im}}
\newcommand{\Ad}{\operatorname{Ad}}
\newcommand{\End}{\operatorname{End}}
\newcommand{\Obs}{\operatorname{Obs}}
\newcommand{\Res}{\operatorname{Res}}
\newcommand{\CYB}{\operatorname{CYB}}
\newcommand{\diag}{\operatorname{diag}}
\newcommand{\CDYB}{\operatorname{CDYB}}
\newcommand{\ol}[1]{\overline{#1}}
\newcommand{\wh}[1]{\widehat{#1}}
\newcommand{\wt}[1]{\widetilde{#1}}
\newcommand{\xr}[1]{\xrightarrow{#1}}
\newcommand{\pair}[2]{\langle #1,#2\rangle_{\frg}}

\title[Elliptic dynamical $r$-matrices from 4d Chern--Simons]%
{Elliptic dynamical $r$-matrices and Maillet brackets \\ %
 from four-dimensional Chern--Simons theory}
\author{Shintarou Yanagida$^1$}
\address{$^1$ Graduate School of Mathematics, Nagoya University,
 Furo-cho, Chikusa-ku, Nagoya, Japan, 464-8602}
\email{yanagida@math.nagoya-u.ac.jp}
\date{December 24, 2026}

\begin{document}

\begin{abstract}
Inspired by the work of Costello, Witten and Yamazaki
and of Benini, Schenkel and Vicedo,
we study the origin of Felder's classical elliptic dynamical $r$-matrix
in four-dimensional Chern--Simons theory.
We recover this $r$-matrix from a contraction
of the Dolbeault complex of an adjoint bundle over an elliptic curve
onto its cohomology.
The projection onto cohomology accounts for the three derivative terms
in the classical dynamical Yang--Baxter equation.
In the presence of coadjoint orbit fields at fixed marked points,
we construct a Lax connection by homotopy transfer and identify
the obstruction to prescribing its residues before Hamiltonian reduction.
We distinguish between projections that preserve Poisson brackets
at the cochain level and those that do so only on cohomology.
Finally, we derive a Maillet bracket for the reduced Lax matrix
and establish a residue formula that explains why non-ultralocality
persists for a class of local sections of the residual gauge action.
\end{abstract}

\maketitle

\setcounter{tocdepth}{1}
{\footnotesize\tableofcontents}

%%%%%%%%%%%%%%%%%%%%%%%%%%%%%%%%%%%%%%%%%%%%%%%%%%%%%%%%%%%%%%%%%%%%%%%%%%%%%%%%
%%%%%%%%%%%%%%%%%%%%%%%%%%%%%%%%%%%%%%%%%%%%%%%%%%%%%%%%%%%%%%%%%%%%%%%%%%%%%%%%
\section{Introduction}
\label{s:1}

We study four-dimensional Chern--Simons theory on $\Sigma\times E$,
where $\Sigma$ is a surface and $E$ is an elliptic curve.
The gauge group $\bfG$ is a connected complex Lie group
with simple Lie algebra $\frg$.
A point of $E$ serves as a spectral parameter.
Costello, Witten and Yamazaki \cite[Sections 3 and 4]{CWY}
obtain classical $r$-matrices from the interaction of Wilson lines,
which describe parallel transport on $\Sigma$ at fixed spectral parameters.
These $r$-matrices are $\frg\otimes\frg$-valued functions
of two spectral parameters.

The spectral parameter also indexes a family of connections on $\Sigma$.
In the construction of Costello and Yamazaki \cite{CY},
a partial connection on $\Sigma\times E$ specifies covariant derivatives
along $\Sigma$ and in the antiholomorphic direction on $E$.
Its restrictions to $\Sigma\times\{z\}$ are flat by the field equations.
We call this family a \emph{Lax connection}
and its spatial component the \emph{Lax matrix} \cite{Lax}.
The spatial and temporal covariant derivatives form
a \emph{Lax pair} \cite[Sections~2.4 and~3.7]{BBT}.

Felder's elliptic $r$-matrix \cite{FelderICM,Felder} depends
on an additional parameter $\lambda$, the \emph{dynamical variable}.
In our construction, $\lambda$ parametrizes holomorphic structures
on a smooth principal $\bfG$-bundle over $E$.
How does this variable enter both the classical dynamical
Yang--Baxter equation and the Poisson bracket of the Lax matrix?

Our starting point is the homotopy transfer construction
of Benini, Schenkel and Vicedo \cite[(3.33)]{BSV}.
It uses a contraction of a Dolbeault complex on the spectral curve
to pass from four-dimensional fields to Lax connections on $\Sigma$.
A contraction consists of a cochain projection, a cochain section
and a homotopy between their composite on the larger complex and the identity.
Homotopy transfer uses these data to induce operations on the smaller complex.
Benini, Cullinan, Schenkel and Vicedo \cite{BCSV}
give explicit contractions on the projective line.

On $E$, a nonzero holomorphic one-form has no zeros,
so the acyclicity hypothesis of \cite[(4.2)]{BSV} would require
both Dolbeault cohomology groups of the adjoint bundle to vanish.
For the regular holomorphic structures considered here,
both groups are isomorphic to a Cartan subalgebra $\frh$ of $\frg$.
Degree zero describes infinitesimal gauge symmetries
and degree one describes infinitesimal variations of $\lambda$.
We keep the constant Cartan sections in both degrees
(see \cref{ss:1:spc} just before \eqref{eq:1:P} for the definition)
and contract the complementary subcomplex.
The integral kernel of the homotopy yields Felder's $r$-matrix.
The projection onto cohomology gives the three derivative terms
in the classical dynamical Yang--Baxter equation (\cref{thm:1:A}).

When we couple the theory to coadjoint orbit fields at fixed marked points,
the same projection imposes a condition on the residues of the Lax connection.
We identify the obstruction to prescribing these residues
and show how homotopy transfer corrects them before reduction (\cref{thm:1:B}).

The choice of projection also matters for Poisson brackets.
In both the fixed-orbit model and the model with unrestricted residues,
pullback along the projection to the residual fields
preserves Poisson brackets on cochains.
The projection to meromorphic connections preserves brackets on cohomology,
but its pullback fails to preserve them on cochains
when there are at least two marked points (\cref{thm:1:C}).

After Hamiltonian reduction, we obtain a Maillet bracket for the Lax matrix.
The coefficient of the derivative of the delta function can vary
with the choice of a local section of the residual gauge action.
For every section in \cref{thm:1:C}, the projection of this coefficient
onto $\frh\otimes\frh$ has the same nonzero sum of residues
in the spectral parameter (\cref{thm:9:sum}).

%%%%%%%%%%%%%%%%%%%%%%%%%%%%%%%%%%%%%%%%
\subsection{The Dolbeault homotopy and its integral kernel}
\label{ss:1:spc}

Write $\bbZ$ for the ring of integers,
$\bbR$ and $\bbC$ for the fields of real and complex numbers, respectively,
and $\Im$ for the imaginary part.
For $\tau\in\bbC$ with $\Im\tau>0$,
set $\Lambda_\tau\ceq\bbZ+\tau\bbZ$ and $E\ceq\bbC/\Lambda_\tau$.
On the universal cover, write $z=x+\tau y$ with $x,y\in\bbR$.
The measure $\rmd^2z\ceq\rmd x\,\rmd y$ has mass one on $E$.
Put $\kappa\ceq\cp$, where $\rmi$ is the imaginary unit.

A nondegenerate invariant symmetric bilinear form $\pair{\cdot}{\cdot}$
identifies $\frg$ with its dual $\frg^*$ and $\frg\otimes\frg$
with the endomorphisms $\End(\frg)$ by $X\otimes Y\mto(Z\mto X\pair{Y}{Z})$.
For $X\in\frg$, write $\ad X\colon\frg\to\frg$
for the map $Y\mto[X,Y]$ given by the Lie bracket.
Let $\Phi$ be the root system of $(\frg,\frh)$
and $\frg_\alpha$ the root space of $\alpha\in\Phi$.
The root decomposition $\frg=\frh\oplus\bigoplus_{\alpha\in\Phi}\frg_\alpha$
determines the linear map
\[
 P_\frh\colon\frg\lto\frh,\quad
 H+\sum_\alpha X_\alpha \lmto H \quad
 (H\in\frh, \ X_\alpha\in\frg_\alpha).
\]
This is the orthogonal projection for the invariant form (see \cref{ss:2:dat}).
For an orthonormal basis $(H_a)_a$ of $\frh$,
the tensor corresponding to $P_\frh$,
viewed as an endomorphism of $\frg$, is $\oh\ceq\sum_a H_a\otimes H_a$.

We take the dynamical variable $\lambda$ to lie in the open set
\begin{align}\label{eq:1:reg}
 U_\tau\ceq\{\lambda\in\frh\mid
 \alpha(\lambda)\notin\Lambda_\tau\text{ for every }\alpha\in\Phi\}.
\end{align}
We call such $\lambda$ \emph{regular}.

Put $S(z)\ceq\kappa y$ and $\eta\ceq\bar{\pd}S$,
where $\bar{\pd}$ is the $(0,1)$ part of the exterior derivative $\rmd$.
The translation-invariant form $\eta$ descends to $E$.
Let $\clV\ceq C^\infty(E,\frg)$ be the space of smooth $\frg$-valued functions
and $\clV\eta$ the space of smooth $(0,1)$-forms with values in $\frg$.
With $\pd_x,\pd_y$ denoting partial derivatives,
define the Dolbeault differential $D_\lambda\colon\clV\to\clV\eta$
and its coefficient operator $T_\lambda\colon\clV\to\clV$~by
\begin{align}\label{eq:1:T}
 D_\lambda X\ceq\bar{\pd}X-[\lambda,X]\eta=(T_\lambda X)\eta,
 \quad T_\lambda\ceq\kappa^{-1}(\pd_y-\tau\pd_x)-\ad\lambda.
\end{align}
Let $\clP_\lambda$ denote the trivial smooth principal $\bfG$-bundle
$E\times\bfG\to E$ equipped with the holomorphic structure
defined by the $(0,1)$-connection form $-\lambda\eta$.
The integrability condition holds since $E$ is a complex curve.
Let $\Ad\colon\bfG\to\mathrm{GL}(\frg)$ be the adjoint representation.

The adjoint bundle $\ad(\clP_\lambda)\ceq\clP_\lambda\times_{\Ad}\frg$
is smoothly isomorphic to the above $E\times\frg$.
Under this identification,
the induced Dolbeault operator is $\bar{\pd}-\ad(\lambda)\eta$,
which is precisely $D_\lambda$ in \eqref{eq:1:T}.
The Dolbeault complex of $\ad(\clP_\lambda)$ is therefore
\[
 W^\bullet\ceq
 \bigl(0\lto\clV\xr{D_\lambda}\clV\eta\lto 0\bigr),
\]
with $\clV$ in degree zero and $\clV\eta$ in degree one.

The first step in constructing the homotopy
is to isolate the \emph{constant Cartan sections} in each degree.
Here, a constant Cartan section means a section represented
in the smooth product trivialization by $z\mto H$ in degree zero
or by $z\mto H\eta_z$ in degree one,
where $H\in\frh$ is independent of $z$ and $\eta_z$ denotes
the value of $\eta$ at $z$.
We identify these two subspaces with $\frh$ and $\frh\eta$, respectively.

Averaging the Cartan component defines the projections $P\colon\clV\to\frh$
and $P\colon\clV\eta\to\frh\eta$ by
\begin{equation}\label{eq:1:P}
 PX\ceq\int_E P_\frh X(z)\,\rmd^2z,\quad P(Y\eta)\ceq(PY)\eta
 \quad (X,Y\in\clV).
\end{equation}
Since $E$ has measure one, $P$ fixes both $\frh$ and $\frh\eta$ pointwise.
Writing $\ker P$ for the kernel in degree zero, we obtain
\[
 \clV=\frh\oplus\ker P,\quad
 \clV\eta=\frh\eta\oplus(\ker P)\eta.
\]
By \cref{thm:2:inv}, $T_\lambda$ vanishes on $\frh$
and restricts to an automorphism of $\ker P$.
Thus the differential is zero on the constant Cartan subcomplex
and invertible between the two complementary summands.

To contract these summands, define $h_\lambda\colon\clV\to\clV$
to be zero on $\frh$ and $-(T_\lambda|_{\ker P})^{-1}$ on $\ker P$.
The homotopy sends $Y\eta$ to $h_\lambda Y$ and vanishes in degree zero.
With the sign convention of \cref{ss:2:sdr},
we have $T_\lambda h_\lambda=h_\lambda T_\lambda=P-\id$,
where $P$ acts on $\clV$ by inclusion of its image.

Since $T_\lambda$ and $P$ commute with translations on $E$, so does $h_\lambda$.
Its integral kernel
therefore depends only on the difference of the two arguments.
For $Y\in\clV$, we write
\begin{align}\label{eq:1:cnv}
 (h_\lambda Y)(z)=\int_E K_\lambda(z-w)Y(w)\,\rmd^2w.
\end{align}
Here $K_\lambda$ is an $\End(\frg)$-valued distribution on $E$,
smooth on $E\setminus\{0\}$ by \cref{thm:2:src}.

\begin{mthm}[The Dolbeault homotopy and the dynamical Yang--Baxter equation]
\label{thm:1:A}
For $\lambda\in U_\tau$,
let $K_\lambda$ be the kernel in \eqref{eq:1:cnv}.
Define $r\colon U_\tau\times(\bbC\setminus\Lambda_\tau) \to\frg\otimes\frg$ by
\begin{equation}\label{eq:1:r}
 r(\lambda,z)\ceq e^{-S(z)\ad\lambda}
                  \bigl(K_\lambda(z)-S(z)\oh\bigr),
\end{equation}
where the exponential acts on the first tensor factor.
\begin{enumerate}[leftmargin=2em,itemsep=2pt]
\item\label{item:A:skew}
The tensors $K_\lambda$ and $r$ are skew in the sense that
\[
 K_\lambda^{21}(-z)=-K_\lambda(z),\quad
 r^{21}(\lambda,-z)=-r(\lambda,z),
\]
where the superscript $21$ denotes the interchange of the two tensor factors.

\item\label{item:A:cdybe}
Both kernels satisfy the classical dynamical Yang--Baxter equation
(see \eqref{eq:1:cdy} below)
whenever the three spectral arguments
are pairwise distinct modulo $\Lambda_\tau$.

\item\label{item:A:formula}
Choose $e_\alpha\in\frg_\alpha$ with $\pair{e_\alpha}{e_{-\alpha}}=1$
for each $\alpha\in\Phi$.
Then $r$ is meromorphic in $z$ and is given by
\begin{equation}\label{eq:1:fel}
 r(\lambda,z)=\rho(z)\oh+
 \sum_{\alpha\in\Phi}\phi(z,\alpha(\lambda))e_\alpha\otimes e_{-\alpha},
\end{equation}
where $\rho$ is the logarithmic derivative
of the odd Jacobi theta function $\theta$ in \eqref{eq:3:tht}
and $\phi$ is the Kronecker function.
Both formulas are given in \eqref{eq:3:rph}.
\end{enumerate}
\end{mthm}
For distinct points $z_1,z_2,z_3$ of $E$, choose lifts to $\bbC$.
In the tensor cube of the universal enveloping algebra of $\frg$,
place $r(\lambda,z_i-z_j)$ in factors $i,j$ to obtain $r^{ij}$
and $H_a$ in factor $i$ to obtain $H_a^{(i)}$, inserting units elsewhere.
With $\pd_a$ denoting differentiation in $\lambda$ along $H_a$,
the classical dynamical Yang--Baxter equation reads
\begin{align}\label{eq:1:cdy}
 0=[r^{12},r^{13}]+[r^{12},r^{23}]+[r^{13},r^{23}]
   +\sum_a\left(H_a^{(1)}\pd_a r^{23}
   -H_a^{(2)}\pd_a r^{13}+H_a^{(3)}\pd_a r^{12}\right).
\end{align}

%%%%%%%%%%%%%%%%%%%%%%%%%%%%%%%%%%%%%%%%
\subsection{The map to Lax connections}
\label{ss:1:mor}

%%%%%%%%%%%%%%%%%%%%
Let $\Sigma\ceq\clT\times S^1_s$ be the product
of a time interval $\clT\subset\bbR$
and the spatial circle $S^1_s\ceq\bbR/\bbZ$.
Write $\pd_s$ for differentiation along the circle and $X\ceq\Sigma\times E$.
At $n\ge1$ distinct marked points $z_i$ of $E$,
we couple the connection on $X$ to fields on $\Sigma\times\{z_i\}$
taking values in fixed coadjoint orbits $\clO_i\subset\frg^*\cong\frg$.
We also write $z_i$ for chosen lifts to $\bbC$, with $z_1=0$.

We call the fields that remain after contracting the subcomplex
$\ker P\xr{D_\lambda}(\ker P)\eta$ of $W^\bullet$ the \emph{residual fields}.
At fixed time, those of degree zero
are smooth loops $\lambda\colon S^1_s\to U_\tau$,
$p_0\colon S^1_s\to\frh$ and $A_i\colon S^1_s\to\clO_i$.
We collect the orbit variables
into a single loop $A\colon S^1_s\to\prod_{i=1}^n\clO_i$,
$A(s)\ceq(A_1(s),\ldots,A_n(s))$.
The component $A_i$ records the field at the marked point $z_i$
in the gauge used in \eqref{eq:5:j}.
For a loop $v$ in $\frh$, put $v_a\ceq\pair{v}{H_a}$.
Our Poisson bracket
satisfies $\{p_{0,a}(s),\lambda_b(t)\}=\delta_{ab}\delta(s-t)$,
with $\delta_{ab}$ the Kronecker delta and $\delta(s-t)$
the periodic Dirac distribution in the spatial coordinates $s,t$ at equal time.

%%%%%%%%%%%%%%%%%%%%
\subsubsection*{The holomorphic trivialization and the residues}

Fix $s\in S^1_s$ and write $\lambda$ for $\lambda(s)\in U_\tau$.
Similarly, write $p_0$ for $p_0(s)\in\frh$ and $A_i$ for $A_i(s)\in\clO_i$.
Let $\pi_E\colon\bbC\to E$ be the covering map
and $\exp\colon\frg\to\bfG$ the group exponential.
A holomorphic trivialization of $\pi_E^*\clP_\lambda$ is given
in smooth product coordinates by
\begin{equation}\label{eq:1:frm}
 (z,h)\lmto(z,g_\lambda(z)h),\quad g_\lambda(z)\ceq\exp(-S(z)\lambda).
\end{equation}
It sends the Dolbeault operator $D_\lambda$ on adjoint sections to $\bar{\pd}$
because $(\bar{\pd}g_\lambda)g_\lambda^{-1}=-\lambda\eta$ (see \cref{ss:3:mer}).
Put $S_i\ceq S(z_i)$ at the chosen lifts.
The same element of the adjoint fiber at $z_i$ has coordinates $A_i$
in the smooth trivialization and
\begin{equation}\label{eq:1:res}
 J_i\ceq\Ad_{g_\lambda(z_i)}A_i=e^{-S_i\ad\lambda}A_i
\end{equation}
in the holomorphic trivialization.

In the smooth trivialization, the spatial coefficient of the connection
on the section \eqref{eq:5:j} is $p_0+\sum_i K_\lambda(z-z_i)A_i$
away from the marked points.
Conjugation fixes $p_0\in\frh$.
For each summand, \eqref{eq:1:r} and $S(z-z_i)=S(z)-S_i$ give
\begin{equation}\label{eq:1:src}
 \Ad_{g_\lambda(z)}\bigl(K_\lambda(z-z_i)A_i\bigr)
 =r(\lambda,z-z_i)J_i+(S(z)-S_i)P_\frh A_i.
\end{equation}
See \eqref{eq:6:fib} for the calculation in both fibers.
Collecting the terms $-S_iP_\frh A_i$ with $p_0$ gives the momentum
\begin{equation}\label{eq:1:mom}
 p\ceq p_0-\sum_i S_iP_\frh A_i.
\end{equation}

At fixed $s$, the Lax matrix is the $\frg$-valued function
on $\bbC\setminus\bigcup_i(z_i+\Lambda_\tau)$ defined by
\begin{equation}\label{eq:1:L}
 L(z)\ceq p+\sum_i r(\lambda,z-z_i)J_i.
\end{equation}
Since the residue of $r$ at zero acts as the identity on $\frg$,
the residue of $L(z)\,\rmd z$ at $z_i$ is $J_i$.

%%%%%%%%%%%%%%%%%%%%
\subsubsection*{The residual Cartan action}

Let $\mathbf{H}\subset\bfG$ be the Cartan subgroup with Lie algebra $\frh$.
The gauge condition in \eqref{eq:5:j} puts the Dolbeault operator
in the form $D_\lambda$ with $\lambda$ allowed to vary.
At each $s$, its infinitesimal stabilizer is $\ker T_\lambda=\frh$
by \cref{thm:2:inv}.
Near the identity, the transformations preserving this condition
are precisely loops $g\colon S^1_s\to\mathbf H$ independent of $z$.
They act by
\begin{equation}\label{eq:1:act}
 \lambda\mto\lambda,\quad p_0\mto p_0-(\pd_s g)g^{-1},\quad
 A_i\mto\Ad_g A_i.
\end{equation}
The diagonal action of $\mathbf H$
on $\prod_i\clO_i$ has moment map $\mu\colon\prod_i\clO_i\to\frh$.
For the loop action \eqref{eq:1:act} on triples $(\lambda,p_0,A)$,
the moment map $\chi$ takes values in $C^\infty(S^1_s,\frh)$.
Explicitly,
\begin{equation}\label{eq:1:map}
 \mu(A) \ceq \sum_iP_\frh A_i=\sum_iP_\frh J_i,\quad
 \chi   \ceq \pd_s\lambda+\mu(A).
\end{equation}
Here $\mu(A)$ is evaluated pointwise in $s$.
Pairing $\pd_s\lambda$ with a loop in $\frh$ gives the Hamiltonian
for the infinitesimal translation of $p_0$.
We prove the local stabilizer statement
and both moment map formulas in \cref{thm:5:act}.

In the Batalin--Fradkin--Vilkovisky (BFV) formalism \cite[Sections~9.2--9.4]{HT},
the differential $Q$ encodes the infinitesimal action and the constraint $\chi=0$.
We represent an infinitesimal gauge parameter
by a variable $\gamma$ of degree $1$, called a \emph{ghost}.
Its conjugate momentum $\pi_0$ has degree $-1$.
Both are loops in $\frh$.
Then $Q\pi_0=\chi$ and $Q$ acts on ordinary fields
by the infinitesimal action with parameter $-\gamma$ (see \eqref{eq:5:res}).

%%%%%%%%%%%%%%%%%%%%
\subsubsection*{The two contractions}

The diagram \eqref{eq:1:sqr} below involves four graded spaces of fields.
The subscripts $X$ and $\Sigma$ distinguish the original fields
on $X=\Sigma\times E$ from the residual fields on $\Sigma$
obtained by contracting the Dolbeault complex along $E$.
We construct the corresponding spatial complexes
in \cref{s:4,s:5,s:6} and extend them to spacetime
in the proof of \cref{thm:7:map}.

In \eqref{eq:1:sqr}, the two contractions differ 
in how they treat the marked points.
On the left, $\clF_X$ denotes the space of fields
of four-dimensional Chern--Simons theory coupled to the orbit fields,
and $\clF_\Sigma$ denotes the corresponding space of residual fields.
In both spaces, the orbit variables take values
in the prescribed coadjoint orbits $\clO_i$.
On the right, $\clX_X$ denotes the space of fields obtained
by forgetting the orbit variables and taking the curvature equation
modulo point sources at the marked points
with arbitrary $\frg$-valued coefficients (see \eqref{eq:4:dlt}).

Contracting $\clX_X$ yields the space $\clM_\Sigma$ of residual fields.
At fixed time, its degree-zero fields determine
a spatial connection $\pd_s+M(z)$ on the family $\clP_{\lambda(s)}$,
meromorphic in $z$ with at most simple poles at the marked points.
In the trivialization \eqref{eq:1:frm} on the cover,
the coefficient $M$ obeys the transition law
(see \cref{ss:6:mer})
\begin{align}\label{eq:1:dck}
 M(z+1)=M(z),\quad
 M(z+\tau)=\Ad_{\exp(-\kappa\lambda)} M(z)+\kappa\pd_s\lambda.
\end{align}
By \cref{thm:6:mer}, the residues $J_i^\natural$ of $M$ at $z_i$
satisfy $\sum_iP_\frh J_i^\natural=-\pd_s\lambda$.
In the smooth trivialization, the corresponding source coefficients
$A_i^\natural=e^{S_i\ad\lambda}J_i^\natural$
need not belong to the prescribed orbits $\clO_i$.

We now describe how the two contractions give rise to a map
from $\clF_\Sigma$ to $\clM_\Sigma$ by homotopy transfer.
To state the result, we work with formal Taylor series
around a time-independent solution of $\chi=0$
with vanishing ghosts, ghost momenta and temporal component.
As in \cref{ss:5:par}, an $L_\infty$-morphism is a formal map
preserving base points and intertwining the differentials.
It is a quasi-isomorphism if its derivative at the base point
induces an isomorphism on the cohomology of the tangent complexes.
We write $\simeq$ for homotopy using differential forms on $[0,1]$.

\begin{mthm}[The Lax connection by homotopy transfer]
\label{thm:1:B}
Near a solution with $\lambda(s)\in U_\tau$, consider the diagram
\begin{equation}\label{eq:1:sqr}
\begin{tikzcd}[column sep=large,row sep=large]
 \clF_\Sigma \ar[r,"\Lambda"] \ar[d,"j_{\clF}"'] & \clM_\Sigma\\
 \clF_X \ar[r,"f"'] & \clX_X \ar[u,"p_{\clX}"']
\end{tikzcd}
\hspace{2em}
 \Lambda \ceq p_{\clX} f j_{\clF}.
\end{equation}
The map $f$ forgets the orbit variables
and takes the curvature equation modulo point sources at the marked points.
\begin{enumerate}[leftmargin=2em,itemsep=2pt]
\item\label{item:B:maps}
The vertical maps $j_{\clF}$ and $p_{\clX}$ are $L_\infty$-quasi-isomorphisms.
Homotopy transfer gives the inclusion $j_{\clF}$ on the left.
On the right, $\Theta$ takes the residue coordinates on $\clM_\Sigma$
to those given by homotopy transfer.
In centered coordinates, $\Theta$ is the composite of the section $j_{\clX}$
with the linearization of $p_{\clX}$.
It fixes $\lambda,p_0,\gamma$ and the Cartan components of $A_i^\natural$
and acts on the root components by \eqref{eq:6:tht}.
The transferred maps $J_{\tree}=j_{\clX}\Theta^{-1}$
and $P_{\tree}=\Theta p_{\clX}$ of \eqref{eq:6:tpr} satisfy
\[
 P_{\tree}J_{\tree}=\id_{\clM_\Sigma},\quad
 J_{\tree}P_{\tree}=j_{\clX}p_{\clX}
 \simeq\id_{\clX_X}.
\]
\item\label{item:B:homotopy}
The two lifts $f j_{\clF}$ and $j_{\clX}\Lambda$ of $\Lambda$
from $\clF_\Sigma$ to $\clX_X$ are homotopic.
\item\label{item:B:lax}
For the choice of projection specified in \eqref{eq:5:l},
$A_i^\natural=A_i-\delta_{i1}\chi$ at fixed time.
Since $z_1=0$, the spatial component of $\Lambda$ is
\begin{equation}\label{eq:1:ans}
 L^\natural(z)=L(z)-\rho(z)\chi.
\end{equation}
\end{enumerate}
\end{mthm}

%Other projections distribute the correction among the marked points
%and give homotopic maps (\cref{ss:7:wgt}).

%%%%%%%%%%%%%%%%%%%%%%%%%%%%%%%%%%%%%%%%
\subsection{The Poisson comparison}
\label{ss:1:poi}

At fixed time, write $\clF,\clR,\clX,\clM$
for the spatial counterparts of $\clF_X,\clF_\Sigma,\clX_X,\clM_\Sigma$.
To compare Poisson brackets, we also use $\rclX,\rclM$,
in which the residues are unrestricted
but the curvature equation still records their values.

\begin{center}
\renewcommand{\arraystretch}{1.15}
\begin{tabular}{@{}lll@{}}
\toprule
Spatial fields & Projection & Condition on residual variables\\
\midrule
Fixed orbits & $p_{\clF}\colon\clF\to\clR$ & $J_i\in\clO_i$\\
Unrestricted residues & $p_+\colon\rclX\to\rclM$ & $J_i\in\frg$\\
Curvature modulo sources & $p_{\clX}\colon\clX\to\clM$ &
  $\sum_i P_\frh J_i^\natural=-\pd_s\lambda$\\
\bottomrule
\end{tabular}
\end{center}

In both $\clR$ and $\rclM$, we keep the equation $Q\pi_0=\chi$.
The map $\varpi\colon\rclM\to\clM$ drops $\pi_0$
and sends $J_i$ to $J_i^\natural=J_i-\delta_{i1}\chi$.
We use $\Lambda$ also for the spatial map $\clR\to\clM$ obtained
by first allowing unrestricted residues and then applying $\varpi$.

For a field space $Y$, let $\Obs(Y)$ be the graded algebra of functionals
of the fields defined in \cref{ss:4:obs}.
We call these functionals \emph{observables}
and write $H^\bullet\Obs(Y)$ for the cohomology of this algebra under $Q$.
A map $F\colon Y\to Z$ acts by pullback $F^*\colon\Obs(Z)\to\Obs(Y)$.
A strict Poisson morphism preserves the bracket on cochains.
We interpret brackets of fields as distributions
in the spatial arguments, as in \cref{ss:4:obs}.
We write $\{\cdot,\cdot\}_{\orb}$ for the finite-dimensional Poisson bracket
on the orbit product in the coordinates $J_i$ with $p,\lambda$ held fixed.

Take $z,w\in\bbC$ distinct modulo $\Lambda_\tau$
and away from all lifts of the marked points.
Set $\delta\ceq\delta(s-t)$, $\delta'\ceq\pd_s\delta(s-t)$,
$L_1\ceq L(z)\otimes1$ and $L_2\ceq1\otimes L(w)$.
For a field-dependent tensor $R_{12}(z,w;s)$ in $\frg\otimes\frg$,
let $R_{21}(w,z;s)$ be the flip of $R_{12}(w,z;s)$.
Following \cite{Maillet}, we say that the bracket has \emph{Maillet form}
with kernel $R$ if it equals the following expression,
where we suppress the arguments of the matrices and tensors.
\begin{align}\label{eq:1:mlt}
 \sfM_R(L)_{12}\ceq
 \bigl([R_{12},L_1]-[R_{21},L_2]-\pd_s R_{12}\bigr)(s)\delta
 -(R_{12}+R_{21})(s)\delta'.
\end{align}
Here $\pd_s$ differentiates the full coefficient, including the fields.
We omit the subscript $12$ when the tensor factors are clear.
A bracket supported on $s=t$ is called \emph{ultralocal}
if it is a multiple of $\delta(s-t)$ with no derivatives of this distribution.
Thus a nonzero coefficient of $\delta'$
in \eqref{eq:1:mlt} makes the bracket \emph{non-ultralocal}.

For local Hamiltonian reduction, we impose $\chi=0$ (see \eqref{eq:1:map}) 
and choose a local section,
that is, one representative per nearby gauge orbit.
The subscript $\tred$ denotes restriction to this section.

\begin{mthm}[Poisson transfer and the reduced Maillet bracket]
\label{thm:1:C}
\leavevmode
\begin{enumerate}[leftmargin=2em,itemsep=2pt]
\item\label{item:C:transfer}
In the fixed-orbit and unrestricted models, respectively,
the projections $p_{\clF}\colon\clF\to\clR$
and $p_+\colon\rclX\to\rclM$ induce strict quasi-isomorphisms
of differential graded Poisson algebras by pullback.
For the contractions of \cref{thm:8:trf},
all transferred brackets with three or more inputs vanish.
\item\label{item:C:cohomology}
On cohomology, $p_{\clX}^*$ and $\Lambda^*$ are Poisson for the bracket
on $H^\bullet\Obs(\clM)$
defined by transport along $\varpi^*$ in \eqref{eq:8:trp}.
If $n\ge2$, the image of $p_{\clX}^*$ on cochains
for the projection \eqref{eq:6:prj} is not closed under the bracket.
\item\label{item:C:maillet}
Suppose further that the components $\mu_a=\pair{\mu}{H_a}$
have independent differentials on the orbit product
in a chart containing the loop.
Choose commuting Darboux coordinates $\xi^a$
with $\{\xi^a,\mu_b\}_{\orb}=\delta^a_b$ in the orbit bracket.
Take the $\xi^a$ to be functions of the $J_i$ alone and center
the formal calculation on the section $\xi=0$, where $\xi=\sum_a\xi^a H_a$.

Apply the gauge transformation $M\mto\Ad_{\exp(-\xi)}M+\pd_s\xi$
to $L$ and $L^\natural$.
For each smooth test function on $S^1_s$, integrating corresponding entries
of the two transformed matrices against this function gives
the same class in $H^0\Obs(\clR)$.
On the section $\chi=\xi=0$, their bracket
at spectral arguments $z,w$ is represented by $\sfM_R(L_{\tred})$ with
\begin{equation}\label{eq:1:R}
 L_{\tred}=L|_{\chi=\xi=0},\quad
 R_{12}=-r(\lambda,z-w)
 -\sum_a H_a\otimes\left.\{\xi^a,L(w)\}_{\orb}\right|_{\chi=\xi=0}.
\end{equation}
\end{enumerate}
\end{mthm}

By \cref{thm:1:A}\,\ref{item:A:skew}, the $-r$ term in \eqref{eq:1:R}
cancels from the coefficient of $\delta'$ in \eqref{eq:1:mlt}.
For every such section, the remaining term gives a non-ultralocal bracket.
Indeed, by \cref{thm:9:sum}, the residues in $z$ of the projection
of this coefficient onto $\frh\otimes\frh$ sum to $\oh\ne0$.

%%%%%%%%%%%%%%%%%%%%%%%%%%%%%%%%%%%%%%%%
\subsection{Relation to earlier work}
\label{ss:1:lit}

Geometric constructions of dynamical $r$-matrices
for elliptic Calogero--Moser systems go back to Hamiltonian reduction \cite{AM}.
Feh\'er and Pusztai \cite{FP} obtain elliptic dynamical tensors
by evaluation from graded Lie algebras.
Levin, Olshanetsky and Zotov \cite{LOZ} relate four-dimensional gauge theory
and affine Higgs bundles for elliptic field models.
For $N\times N$ matrices, Zotov gives the exchange relation before reduction
for one marked point and its extension to several marked points
\cite[Theorem~2 and (3.45)--(3.48)]{Zotov}.
His gauge transformation formula \cite[Lemma~1]{Zotov}
also accounts for the correction to the kernel in \eqref{eq:1:R}
on the constraint surface (see \cref{ss:10:zot}).
Here we identify the two representatives in BFV cohomology
and determine which residue sum is common to all the sections
in \cref{thm:1:C} for any complex simple $\frg$.

For the rational theory,
Vicedo \cite{Vicedo} derives a Maillet bracket by Dirac reduction.
We compare the normalizations in \cref{ss:11:rat}.

Transfer from a BFV complex has been studied by Sch\"atz \cite{Schaetz}.
We use the derived Poisson transfer theorem of Bandiera,
Chen, Sti\'enon and Xu \cite[Theorem~2.16]{BCSX}.
The distinction in \cref{thm:1:C} concerns the actual projections.
The maps $p_{\clF}$ and $p_+$ give Poisson pullbacks
on cochains, whereas for $n\ge2$ the meromorphic projection
\eqref{eq:6:prj} fails this test (\cref{thm:8:obs}).

%%%%%%%%%%%%%%%%%%%%%%%%%%%%%%%%%%%%%%%%
\subsection{Organization}
\label{ss:1:org}

Let us briefly explain the organization.
\Cref{s:2,s:3} prove \cref{thm:1:A}.
\Cref{s:4,s:5} construct the spatial complexes
and eliminate the components in $\ker P$.
In \cref{s:6,s:7}, we identify the meromorphic target and prove \cref{thm:1:B}.
The proof of \cref{thm:1:C} occupies \cref{s:8,s:9}.
We give matrix examples in \cref{s:10}.
\Cref{s:11} relates the exchange kernel to the linearized Dirac bracket.
\Cref{s:12} constructs a symplectic splitting
of the full spatial theory for fixed orbits.

%%%%%%%%%%%%%%%%%%%%%%%%%%%%%%%%%%%%%%%%%%%%%%%%%%%%%%%%%%%%%%%%%%%%%%%%%%%%%%%%
%%%%%%%%%%%%%%%%%%%%%%%%%%%%%%%%%%%%%%%%%%%%%%%%%%%%%%%%%%%%%%%%%%%%%%%%%%%%%%%%
\section{The Dolbeault complex on the elliptic curve and its contraction}
\label{s:2}

We construct the integral kernel $K_\lambda$ of \cref{thm:1:A}
by inverting $T_\lambda$ on a complement of its null space.
For $\lambda\in U_\tau$, we show by Fourier expansion
that the null space consists precisely of the constant Cartan sections
and that $T_\lambda$ maps $\ker P$ bijectively onto itself.
This justifies the definition of $h_\lambda$ in \cref{ss:1:spc}.
We recover its integral kernel by approximating point sources
with smooth functions.
In \cref{s:3}, we use the identities \eqref{eq:2:h} and \eqref{eq:2:der}
for $h_\lambda$ and its derivative in $\lambda$
to prove the dynamical Yang--Baxter equation.

%%%%%%%%%%%%%%%%%%%%%%%%%%%%%%%%%%%%%%%%
\subsection{Conventions}
\label{ss:2:dat}

We use the elliptic curve $E$, the Lie algebra $\frg$
and the form $\pair{\cdot}{\cdot}$ of \cref{ss:1:spc}.
All tensor products of vector spaces are over $\bbC$ unless specified otherwise.
Let $\Phi\subset\frh^*$ be the root system of $\frg$ relative to $\frh$.
Thus $\alpha\in\Phi$ is a nonzero linear functional for which the root space
$\frg_\alpha\ceq\{X\in\frg\mid[H,X]=\alpha(H)X \text{ for all }H\in\frh\}$
is nonzero.
Write $\Omega$ for the tensor corresponding to $\id_\frg$.
The root decomposition and the expression for $\Omega$ are
\begin{equation}\label{eq:2:omg}
 \frg=\frh\oplus\bigoplus_{\alpha\in\Phi}\frg_\alpha,\quad
 \Omega\ceq\oh+\sum_{\alpha\in\Phi}e_\alpha\otimes e_{-\alpha}.
\end{equation}
Indeed, invariance gives $\pair{H}{[H',X_\alpha]}=\pair{[H,H']}{X_\alpha}=0$
for $H,H'\in\frh$ and $X_\alpha\in\frg_\alpha$.
Taking $\alpha(H')\ne0$ shows that $\frh$ is orthogonal to every root space.
Similarly, $\frg_\alpha$ pairs only with $\frg_{-\alpha}$.

On the cover, $\bar{z}$ and $\Re z$ denote
the complex conjugate and real part of $z$, respectively.
Write $\pd$ for the $(1,0)$ part of $\rmd$ and $\pd_{\bar{z}}f$
for the coefficient of $\rmd\bar{z}$ in $\bar{\pd}f$.
For $z=x+\tau y$ and $S(z)=\kappa y$,
\[
 \bar{\pd}f=\frac{\pd_y f-\tau\pd_x f}{\bar{\tau}-\tau}\,\rmd\bar{z},
 \quad \eta=\bar{\pd}S=\frac{\kappa}{\bar{\tau}-\tau}\,\rmd\bar{z}.
\]
Although $S(z+\tau)=S(z)+\kappa$, the form $\eta$ descends to $E$.
For $\lambda\in U_\tau$, the operators in \eqref{eq:1:T} and \eqref{eq:1:P} are
\begin{align}\label{eq:2:T}
 D_\lambda X=(T_\lambda X)\eta,\quad
 T_\lambda\ceq\frac{\pd_y-\tau\pd_x}{\cp}-\ad\lambda,\quad
 PX\ceq\int_E P_\frh X\,\rmd^2z.
\end{align}
We view $P$ also as an endomorphism of $\clV$ by identifying $PX$
with the corresponding constant section.
In the decomposition $\clV=\frh\oplus\ker P$ from \eqref{eq:1:P},
the second summand consists of functions whose $\frh$-component has mean zero.
In particular, it contains every root space component.
On $\clV\times\clV$,
we use the $\bbC$-valued pairing $(X,Y)\ceq\int_E\pair{X}{Y}\,\rmd^2z$
and abbreviate $T=T_\lambda$ when the parameter is fixed.
This pairing is complex bilinear,
so skewness uses the transpose without complex conjugation.

\begin{lem}\label[lem]{thm:2:inv}
The operator $T$ vanishes on $\frh$ and maps $\ker P$ bijectively onto itself.
There is a unique continuous linear map $h=h_\lambda\colon\clV\to\clV$ with
\begin{align}\label{eq:2:h}
 Th=hT=P-\id,\quad Ph=hP=0.
\end{align}
\begin{enumerate}[leftmargin=2em,itemsep=2pt]
\item
It is skew for $(\cdot,\cdot)$, meaning $(hX,Y)=-(X,hY)$,
and commutes with $\ad A$ for every $A\in\frh$.
\item
For $A\in\frh$, let $\pd_A$ denote differentiation
with respect to $\lambda$ in the direction $A$ at fixed $x,y$.
Thus $\pd_A h\colon\clV\to\ker P$ since $Ph_\lambda=0$
and $P$ is independent of $\lambda$.
Then
\begin{align}\label{eq:2:der}
 \pd_A h=-h(\ad A)h.
\end{align}
\end{enumerate}
\end{lem}

\begin{proof}
Set $\frg_0\ceq\frh$, the weight space for the zero weight.
For $\beta\in\Phi\cup\{0\}$ and $X\in\frg_\beta$,
consider the Fourier mode $e^{\cp(mx+ny)}X$ with $m,n\in\bbZ$.
The eigenvalue of $T$ is $n-m\tau-\beta(\lambda)$.
It vanishes precisely for $m=n=0$ and $\beta=0$.
This zero eigenspace is precisely $\frh$,
and $P$ extracts its Fourier coefficient.
The remaining modes give the Fourier expansion of elements of $\ker P$.
On these modes, define $h$ by multiplication
by the negative reciprocal of the eigenvalue, and set $h=0$ on $\frh$.
For $\lambda$ in a compact subset of $U_\tau$,
the absolute value of the reciprocal
is bounded by a constant times $(1+|m|+|n|)^{-1}$.
Here $|\cdot|$ denotes absolute value.
The bound follows from real linear independence of $1,\tau$
and finiteness of the set of weights.
This gives continuity on smooth sections,
holomorphic dependence on $\lambda$ and \eqref{eq:2:h}.
Conversely, \eqref{eq:2:h} forces $h$ to vanish on $\frh$
and to take values in $\ker P$, where $Th=-\id$ determines it uniquely.

Under the integrated pairing, the Fourier mode $(m,n)$
of weight $\beta$ pairs only with the mode $(-m,-n)$ of weight $-\beta$.
These modes have opposite eigenvalues.
Hence $h$ is skew.
It preserves the weights.
Differentiating $Th=P-\id$ gives $T\pd_Ah=(\ad A)h$.
Apply $h$ on the left and use $P\pd_A h=0$.
\end{proof}

The derivative in \eqref{eq:2:der} is taken at fixed $P$.
On $\ker P$, the sign follows from $h_\lambda=-T_\lambda^{-1}$
and $\pd_A T_\lambda=-\ad A$.

%%%%%%%%%%%%%%%%%%%%%%%%%%%%%%%%%%%%%%%%
\subsection{The deformation retract}
\label{ss:2:sdr}

For $\lambda\in U_\tau$, the Dolbeault complex $W^\bullet$
of \cref{ss:1:spc}
retracts onto its subcomplex $H^\bullet\ceq(\frh\xr{0}\frh\eta)$
of constant Cartan sections.
The inclusion $i\colon H^\bullet\to W^\bullet$,
the projection $P\colon W^\bullet\to H^\bullet$
and the homotopy $\sfh_\lambda\colon W^k\to W^{k-1}$
give a \emph{strong deformation retract}.
Here $\sfh_\lambda(Y\eta)\ceq h_\lambda Y$ and $\sfh_\lambda|_{\clV}\ceq0$.
With $\id$ denoting the identity, our sign convention \cite[(2.31)]{BSV} gives
\[
 Pi=\id,\quad
 D_\lambda\sfh_\lambda+\sfh_\lambda D_\lambda=iP-\id,\quad
 \sfh_\lambda i=P\sfh_\lambda=\sfh_\lambda^2=0.
\]

In degrees zero and one, the cochain maps $i$
and $P$ fit into the commutative diagram
\begin{equation}\label{eq:2:sdr}
\begin{tikzcd}[column sep=large,row sep=large]
 \frh \ar[r,"0"] \ar[d,"i"'] & \frh\eta \ar[d,"i"]\\
 \clV \ar[r,"D_\lambda"] \ar[d,"P"'] & \clV\eta \ar[d,"P"]\\
 \frh \ar[r,"0"] & \frh\eta
\end{tikzcd}\,.
\end{equation}
Indeed, $T_\lambda$ vanishes on constant Cartan sections
and preserves $\ker P$ by \cref{thm:2:inv}.
Moreover, $Pi=\id$ since $P$ fixes constant Cartan sections.

For $X,Y\in\clV$, \eqref{eq:2:h} gives
\begin{align}\label{eq:2:sid}
 \sfh_\lambda D_\lambda X
 =h_\lambda T_\lambda X=iPX-X,\quad
 D_\lambda\sfh_\lambda(Y\eta)
 =(T_\lambda h_\lambda Y)\eta=iP(Y\eta)-Y\eta.
\end{align}
These are the degree-zero and degree-one components
of the homotopy identity, respectively.
The relations $h_\lambda P=Ph_\lambda=0$
in \eqref{eq:2:h} imply $\sfh_\lambda i=P\sfh_\lambda=0$,
and $\sfh_\lambda^2=0$ for degree reasons.
Since $Pi=\id$ and \eqref{eq:2:sid} makes $iP$ homotopic to $\id$,
the maps induced by $i$ and $P$ on cohomology are mutually inverse.

For each integer $j$,
let $V_j\ceq H^j(E,\frg)$ be the Sobolev space of order $j$.
The bilinear integral pairing identifies $V_{-j}$ with the dual of $V_j$.
Testing against constant sections extends $P$
to distributions by $\pair{PY}{H}=(Y,H)$ for $H\in\frh$.
Since $P$ still fixes $\frh$, we have
\[
 V_j=\frh\oplus V'_j,\quad
 V'_j\ceq\ker(P\colon V_j\to\frh)=(1-P)V_j.
\]
Here $1$ denotes the identity operator.
We write $Y'\ceq(1-P)Y$, so $Y=PY+Y'$.
Constant Cartan sections pair trivially with $V'_j$ and $V'_{-j}$.
Thus the integral pairing identifies the dual of $V'_j$ with $V'_{-j}$.
Write $\|\cdot\|_{H^j}$ for a Sobolev norm of order $j$,
obtained by weighting the squared Fourier norms
by $(1+m^2+n^2)^j$ and taking the square root of the sum.
We use a fixed Hermitian norm on $\frg$.

The Fourier formula extends $h_\lambda$
to a bounded map $h_\lambda\colon V_j\to V'_{j+1}$.
In \eqref{eq:2:bnd},
the arrow marked $\sim$ denotes a bounded isomorphism with bounded inverse.
For all $Y\in V_j$ and some constant $C_j>0$ independent of $Y$, we have
\begin{equation}\label{eq:2:bnd}
 T_\lambda\colon V'_{j+1}\xr{\ \sim\ } V'_j,\quad
 \|h_\lambda Y\|_{H^{j+1}}\le C_j\|Y\|_{H^j}.
\end{equation}
The constants may be chosen uniformly
on compact subsets of the regular set $U_\tau$.
In particular, the inverse depends smoothly on a regular loop,
that is, a smooth map $\lambda\colon S^1_s\to U_\tau$,
and acts on smooth families of distributions of a fixed Sobolev order.

%%%%%%%%%%%%%%%%%%%%%%%%%%%%%%%%%%%%%%%%
\subsection{The kernel as a map from a source to an evaluation}
\label{ss:2:trf}

Let $\Sigma$ be an oriented surface and fix $\lambda\in U_\tau$
independent of the point of $\Sigma$.
To see how the homotopy on $E$ enters the transfer on $\Sigma\times E$, consider
the total complex of differential forms on $\Sigma$ with values in $W^\bullet$.
Its term of degree $m$ is
\[
 \Omega^m(\Sigma,\clV)\oplus\Omega^{m-1}(\Sigma,\clV\eta),
\]
where $\Omega^j(\Sigma,V)$ denotes $V$-valued $j$-forms
and is zero outside $0\le j\le2$.
The projection applies $P$ to both coefficients,
with image $\Omega^m(\Sigma,\frh)\oplus\Omega^{m-1}(\Sigma,\frh\eta)$.
The inclusion embeds these coefficients as constant sections on $E$.
Its differential is $\rmd_\Sigma+D_\lambda$,
where $\rmd_\Sigma$ is exterior differentiation on $\Sigma$.
On a homogeneous form $\omega$ on $\Sigma$,
write $\deg\omega$ for its form degree.
Both $D_\lambda$ and $\sfh_\lambda$ acquire the sign $(-1)^{\deg\omega}$
when acting past $\omega$.
For instance, the homotopy sends $\omega\otimes Y\eta$
to $(-1)^{\deg\omega}\omega\otimes hY$.
The two terms involving $\rmd_\Sigma$ in the homotopy identity cancel.

The complex obtained by contraction consists of forms
on $\Sigma$ with values in $\frh\oplus\frh\eta$.
The image of the inclusion has zero Lie bracket because $\frh$ is abelian.
Hence every transferred bracket with at least two inputs vanishes.
Indeed, each term begins by taking a bracket of two elements
in the image of the inclusion.

Although the transferred brackets vanish,
the homotopy itself has a nonzero integral kernel $K_\lambda$.
To recover it at $z_i-z_j\ne0$,
we introduce a source at $z_j$ and evaluate its image near $z_i$.
For $Y\in\frg$, we approximate $Y\delta_{z_j}$ by smooth functions,
apply $h_\lambda$ and average near $z_i$.
Here $K_\lambda(z_i-z_j)$ maps the adjoint fiber at $z_j$ to that at $z_i$.
The smooth product structure of $\clP_\lambda$ identifies
both fibers with $\frg$.

Take smooth scalar functions $f,g$ of integral one on $E$.
The source map $j_f\colon\frg\to\clV$
and the averaging map $e_g\colon\clV\to\frg$
are given by $j_f(Y)\ceq fY$ and $e_g(X)\ceq\int_E gX\,\rmd^2z$.
We regard $Y$ as a source in degree zero and record the average $e_g(X)$
in an additional copy of $\frg$ in degree one.
The resulting two-term complex has differential
\begin{align}\label{eq:2:aux}
 \clV\oplus\frg\lto\clV\oplus\frg,\quad
 (X,Y)\lmto(TX+j_fY,e_gX).
\end{align}

\begin{prp}\label[prp]{thm:2:src}
\leavevmode
\begin{enumerate}[leftmargin=2em,itemsep=2pt]
\item
After contracting the summand $\ker P$ in each copy of $\clV$,
the differential on $\frh\oplus\frg$ in degrees zero and one is
\begin{align}\label{eq:2:eff}
 (A,Y)\lmto(P_\frh Y,A+e_g h j_fY).
\end{align}
\item
The convolution kernel $K_\lambda$ of $h_\lambda$
in \eqref{eq:1:cnv} is smooth on $E\setminus\{0\}$.
\item
Let $f$ and $g$ tend to unit point masses at distinct points $z_j$
and $z_i$, respectively, through smooth approximate identities.
Then $e_g h j_fY\to K_\lambda(z_i-z_j)Y$ for every $Y\in\frg$.
\end{enumerate}
\end{prp}

\begin{proof}
Split the first factor of both copies of $\clV\oplus\frg$ using \eqref{eq:1:P}.
Write $X=A+X'$ with $A=PX$, and let $(U,V)$ be the output of \eqref{eq:2:aux}.
In the domain, replace $X'$ by $Z\ceq X'-h j_fY$.
In the target, replace $V$ by $V+e_g hU$.
Both changes are invertible since they add a term
depending only on coordinates left unchanged.
Since $Th=hT=P-\id$ and $e_g A=A$, we obtain
\[
 PU=P_\frh Y,\quad (1-P)U=TZ,\quad V+e_g hU=A+e_g h j_fY.
\]
The summand $Z\mto TZ$ is invertible by \cref{thm:2:inv}.
Removing it leaves \eqref{eq:2:eff}.

For a point $w\in E$, let $\delta_w$ be the Dirac distribution
on $E$ evaluating a test function at $w$, normalized with respect to $\rmd^2z$.
Translation invariance and \eqref{eq:2:h}
give the Green equation $TK_\lambda=\oh-\delta_0\Omega$ in distributions.
Here $T$ acts on the first tensor factor
and $\oh$ is the constant kernel of $P$.
By elliptic regularity, $K_\lambda$ is smooth away from zero,
which proves the limit.
\end{proof}

For fixed $Y$, the equation $TX+j_fY=0$ is solvable
precisely when $P_\frh Y=0$.
Indeed, applying $P$ gives this condition, and then $X=h j_fY$
is a solution by \eqref{eq:2:h}.
In the Gauss law \eqref{eq:4:gau}, the smooth source $j_fY$
is replaced by a sum of point sources from the orbit couplings.
The corresponding projection gives the constraint $\chi=0$
in \eqref{eq:5:sta}.

%%%%%%%%%%%%%%%%%%%%%%%%%%%%%%%%%%%%%%%%
\subsection{Dependence of the homotopy on the dynamical variable}
\label{ss:2:ins}

We now vary $\lambda$ while keeping the source $j_f$
and the averaging map $e_g$ of \cref{ss:2:trf} fixed.
Fix $\lambda_0\in U_\tau$ and put $h_*\ceq h_{\lambda_0}$.
A constant variation $A\in\frh$ changes $T_{\lambda_0}$ by $-\ad A$.
The splitting $\clV=\frh\oplus\ker P$ is independent of $\lambda$.
Since $P[A,X]=0$ for every $X\in\clV$,
$(\ad A)h_*$ acts on $\ker P$ and vanishes on $\frh$.
For $A$ small enough that $\lambda_0+A\in U_\tau$,
the composite $e_g h_{\lambda_0+A}j_f$ is an endomorphism of $\frg$.
Expanding the inverse of $T_{\lambda_0+A}$ on $\ker P$
and extending its negative by zero on $\frh$ gives
\begin{align}\label{eq:2:ser}
 e_g h_{\lambda_0+A}j_f
 =\sum_{k\ge0}(-1)^k e_g h_*\bigl((\ad A)h_*\bigr)^k j_f.
\end{align}
Indeed, $T_{\lambda_0+A}=T_{\lambda_0}(\id+h_*\ad A)$
on $\ker P$ by \eqref{eq:2:h}.
The series converges for small $A$ in every fixed Sobolev operator norm
by the Fourier estimate of \cref{thm:2:inv}.
In the term of order $k$, the map $j_f$ first sends $Y$ to $fY$.
Each factor $(\ad A)h_*$ sends a function $X$ to $[A,h_*X]$.
After $k$ such steps, we apply $h_*$ and take the average against $g$.
In particular, the linear term is $e_g(\pd_A h_*)j_f$ by \eqref{eq:2:der}.

%%%%%%%%%%%%%%%%%%%%%%%%%%%%%%%%%%%%%%%%%%%%%%%%%%%%%%%%%%%%%%%%%%%%%%%%%%%%%%%%
%%%%%%%%%%%%%%%%%%%%%%%%%%%%%%%%%%%%%%%%%%%%%%%%%%%%%%%%%%%%%%%%%%%%%%%%%%%%%%%%
\section{The equation for the periodic kernel}
\label{s:3}

We use \cref{thm:2:inv}
to derive a bilinear identity for $h_\lambda$ on $\clV$.
Pairing it with a third function on $E$ gives an identity of kernels
on $E^3$ away from the pairwise diagonals.
This yields the dynamical Yang--Baxter equation for $K_\lambda$
before we express the meromorphic tensor $r$ in terms of theta functions.

%%%%%%%%%%%%%%%%%%%%%%%%%%%%%%%%%%%%%%%%
\subsection{The operator identity}
\label{ss:3:opr}

Here $z_1,z_2,z_3\in\bbC$ are spectral arguments
that are pairwise distinct modulo $\Lambda_\tau$
and independent of the marked points.
To treat $K_\lambda$ and $r$ in the same notation,
let $F\colon U_\tau\times(\bbC\setminus\Lambda_\tau)\to\frg\otimes\frg$
be differentiable in $\lambda$.
Write $F^{ij}$ for $F(\lambda,z_i-z_j)$ in factors $i,j$.
With $\pd_a\ceq\pd_{H_a}$, denote
the commutator part of the Yang--Baxter expression by $\CYB$
and its dynamical extension by $\CDYB$.
Both expressions take values in $\frg^{\otimes 3}$.
Explicitly,
\begin{align}
 \CYB(F)&\ceq [F^{12},F^{13}]+[F^{12},F^{23}]
                   +[F^{13},F^{23}],\notag\\
 \CDYB(F)&\ceq\CYB(F)+\sum_a\bigl(
 H_a^{(1)}\pd_a F^{23}-H_a^{(2)}\pd_a F^{13}
 +H_a^{(3)}\pd_a F^{12}\bigr).
 \label{eq:3:cdy}
\end{align}
The superscript $(i)$ places a Lie algebra element in the $i$th factor.
Brackets are commutators in the tensor cube of the universal enveloping algebra.

\begin{thm}\label{thm:3:ker}
The kernel $K=K_\lambda$ in \cref{thm:2:src} satisfies $\CDYB(K)=0$
away from the pairwise diagonals, that is,
when $z_i-z_j\notin\Lambda_\tau$ for $i\ne j$.
\end{thm}

\begin{proof}
For $F,G\in\clV$, the operator $T$ is a derivation of the pointwise Lie bracket.
Thus
\begin{align*}
 T[hF,hG]=[PF-F,hG]+[hF,PG-G].
\end{align*}
The bracket $[hF,hG]$ need not lie in $\ker P$.
Applying $h$ to the left side
therefore gives $P[hF,hG]-[hF,hG]$ by \eqref{eq:2:h}.
Using \eqref{eq:2:der} on the right and rearranging gives
\begin{align}\label{eq:3:opr}
 [hF,hG]-h\bigl([F,hG]+[hF,G]\bigr)=P[hF,hG]+(\pd_{PF}h)G-(\pd_{PG}h)F.
\end{align}
The notation $\pd_{PF}h$ means differentiation of $h_\lambda$
in the constant direction $PF\in\frh$ with $F,G$ held fixed.
Here $PF$ and $PG$ are the averages of $P_\frh F$
and $P_\frh G$ over $E$ as in \eqref{eq:1:P}.
Since $h=h_\lambda$ vanishes on constant Cartan sections,
these averages enter through the brackets with $hG$ and $hF$.
Indeed, \eqref{eq:2:der} gives
\[
 -h[PF,hG]= (\pd_{PF}h)G,\quad
 -h[hF,PG]=-(\pd_{PG}h)F.
\]

For the remaining term, pair $P[hF,hG]\in\frh$ with $A\in\frh$.
Invariance of the form and skewness of $h$ give
\begin{align}\label{eq:3:tri}
 \pair{A}{P[hF,hG]}=([A,hF],hG)=-(h[A,hF],G)=((\pd_A h)F,G).
\end{align}
Taking $A=H_a$ in \eqref{eq:3:tri} identifies
the $H_a$ component of $P[hF,hG]$ with $((\pd_a h)F,G)$.

Pair \eqref{eq:3:opr} with $X\in\clV$.
Skewness of $h$ and invariance of the form turn its left side
into the cyclic sum of $(X,[hF,hG])$.
We write $\sum_{\mathrm{cyc}}$ for the sum over $(X,F,G)$,
$(F,G,X)$ and $(G,X,F)$.
Since $(\pd_A h)$ is skew, \eqref{eq:3:tri} gives
\begin{align}\label{eq:3:wk}
 \sum_{\mathrm{cyc}}\bigl((X,[hF,hG])+
                  (F,(\pd_{PX}h)G)\bigr)=0.
\end{align}
Since $P[hF,hG]$ is a constant Cartan section,
only $PX$ contributes to its pairing with $X$.
Thus \eqref{eq:3:tri} with $A=PX$ gives
\[
 (X,P[hF,hG])=\pair{PX}{P[hF,hG]}
 =((\pd_{PX}h)F,G)=-(F,(\pd_{PX}h)G).
\]

Take $X,F,G$ supported in pairwise disjoint small discs.
In the first cyclic sum,
$(X,[hF,hG])$ pairs $X(z_1)\otimes F(z_2)\otimes G(z_3)$ with $[K^{12},K^{13}]$
and integrates over the triple product $E^3=E\times E\times E$.
The other two terms give $[K^{12},K^{23}]$ and $[K^{13},K^{23}]$,
since $K^{ji}=-K^{ij}$.

In the second sum, use $PX=\sum_a(X,H_a)H_a$.
The first integrand then contains $\sum_a H_a^{(1)}\pd_a K^{23}$.
The cyclic permutations give the other two terms of \eqref{eq:3:cdy},
including the minus sign from $K^{31}=-K^{13}$.
The kernel derivatives are smooth off zero
by differentiating the Green equation and using elliptic regularity.
Taking three approximate identities
with arbitrary Lie algebra coefficients proves the claim.
No product of distributions at coincident points is used.
\end{proof}

%%%%%%%%%%%%%%%%%%%%%%%%%%%%%%%%%%%%%%%%
\subsection{The meromorphic representative}
\label{ss:3:mer}

We work on the universal cover $\bbC$ of $E$.
For fixed $\tau$ with $\Im\tau>0$, we define the odd Jacobi theta function
$\theta=\theta_1(\cdot\mid\tau)\colon\bbC\to\bbC$ by
\begin{equation}\label{eq:3:tht}
 \theta(z)\ceq-\rmi\sum_{n\in\bbZ}(-1)^n
 \exp\left(
  \pi\rmi\tau\left(n+\tfrac{1}{2}\right)^2
  +\cp\left(n+\tfrac{1}{2}\right)z
 \right).
\end{equation}
The series converges absolutely and locally uniformly in $z$
since $\Im\tau>0$, so $\theta$ is entire.
Replacing $n$ by $-n-1$ gives $\theta(-z)=-\theta(z)$.
Translation by $1$ multiplies each summand by $-1$.
To compute the effect of translation by $\tau$,
we complete the square and shift the summation index.
This gives the second identity in
\begin{equation}\label{eq:3:tpr}
 \theta(z+1)=-\theta(z),\quad
 \theta(z+\tau)=-e^{-\pi\rmi\tau-\cp z}\theta(z).
\end{equation}
The zeros of $\theta$ are simple and occur precisely at $\Lambda_\tau$.
Indeed, oddness and \eqref{eq:3:tpr} give a zero
at each lattice point.
By \eqref{eq:3:tpr}, the logarithmic derivative $\theta'/\theta$
is $1$-periodic and changes by $-\cp$ under translation by $\tau$.
Its integral around a positively oriented fundamental parallelogram
with no zeros on the boundary is therefore $\cp$.
The argument principle gives exactly one zero counted
with multiplicity in each such parallelogram.

%%%%%%%%%%%%%%%%%%%%
\subsubsection*{The holomorphic trivialization on the cover}

Fix $\lambda\in U_\tau$ and recall the bundle $\clP_\lambda$
of \cref{ss:1:spc}.
Write $\pi_E\colon\bbC\to E$ for the covering map
and $g_\lambda\colon\bbC\to\bfG$ for the map in \eqref{eq:1:frm}.
Since $\bar{\pd}S=\eta$,
we have $(\bar{\pd}g_\lambda)g_\lambda^{-1}=-\lambda\eta$.
In smooth product coordinates,
the bundle map $\pi_E^*\clP_\lambda\to\bbC\times\bfG$
is $(z,h)\mto(z,g_\lambda(z)h)$.
In the new coordinates, the $(0,1)$-connection form becomes
\[
 \Ad_{g_\lambda}(-\lambda\eta)-(\bar{\pd}g_\lambda)g_\lambda^{-1}=0.
\]
This proves that the bundle map is holomorphic for the prescribed structure
on $\pi_E^*\clP_\lambda$ and the product structure on the target,
even though $g_\lambda$ generally depends on $\bar{z}$.
For a section $Y$ of the pulled-back adjoint bundle
in the original smooth coordinates, the Leibniz rule gives
\[
 \bar{\pd}(\Ad_{g_\lambda}Y)=\Ad_{g_\lambda}(D_\lambda Y).
\]
Thus $D_\lambda Y=0$ precisely
when the new coordinates $\Ad_{g_\lambda}Y$ are holomorphic in $z$.

To apply this criterion to the first tensor factor of $K_\lambda$,
we must first remove a constant term.
By the proof of \cref{thm:2:src},
$T_\lambda K_\lambda=\oh$ away from the lattice.
This term comes from the projection $P$ in \eqref{eq:2:h}.
On each open set $O\subset\bbC$,
we use the scalar operator $T_0\colon C^\infty(O,\bbC)\to C^\infty(O,\bbC)$
given by $T_0\ceq(\pd_y-\tau\pd_x)/(\cp)$.
It acts componentwise on tensors.
Here $S(z)=\kappa y$ as in \cref{ss:1:spc}.
Since $T_0S=1$, set
\begin{align}\label{eq:3:r}
 r(\lambda,z)\ceq e^{-S(z)\ad\lambda}
             \bigl(K_\lambda(z)-S(z)\oh\bigr).
\end{align}
Subtracting $S\oh$ cancels the constant term $\oh$
in the Green equation for $K_\lambda$.
In \eqref{eq:3:r}, only the first tensor factor changes
under the trivialization \eqref{eq:1:frm}.
It corresponds to the fiber at $z$, whereas the second corresponds
to the fiber at the source $0$, where $g_\lambda(0)=1$.
Equating coefficients of $\eta$ in the Dolbeault identity
for $\Ad_{g_\lambda}X$ gives, for any smooth $\frg$-valued function $X$,
$T_0(e^{-S\ad\lambda}X)=e^{-S\ad\lambda}T_\lambda X$.
Applying this identity to the first factor in \eqref{eq:3:r} gives $T_0r=0$
off $\Lambda_\tau$, so $r$ is holomorphic there.

\begin{thm}\label{thm:3:fel}
\leavevmode
\begin{enumerate}[leftmargin=2em,itemsep=2pt]
\item
The tensor in \eqref{eq:3:r} satisfies $\CDYB(r)=0$
and $r^{21}(\lambda,-z)=-r(\lambda,z)$, where $21$ here denotes the flip.
\item
For $\theta$ as in \eqref{eq:3:tht},
define $\rho\colon\bbC\setminus\Lambda_\tau\to\bbC$
and $\phi\colon(\bbC\setminus\Lambda_\tau)^2\to\bbC$ by the following formulas,
where a prime indicates differentiation in $z$.
\begin{align}\label{eq:3:rph}
 \rho(z)\ceq\frac{\theta'(z)}{\theta(z)},\quad
 \phi(z,u)\ceq\frac{\theta'(0)\theta(z+u)}{\theta(z)\theta(u)}.
\end{align}
Then
\begin{align}\label{eq:3:fel}
 r(\lambda,z)=\rho(z)\oh+
 \sum_{\alpha\in\Phi}
 \phi(z,\alpha(\lambda))e_\alpha\otimes e_{-\alpha}.
\end{align}
If $\Omega_{\mathrm F}$ denotes the tensor that Felder writes
as $\Omega$ in the Knizhnik--Zamolodchikov--Bernard equations
in \cite[Section~2, p.~1249]{FelderICM},
then $r(\lambda,z)=\Omega_{\mathrm F}(z,\tau,-\lambda)$.
\end{enumerate}
\end{thm}

\begin{proof}
\emph{Compatibility with the dynamical equation.}
For $A\in\frh$, the operator $h$ commutes with $\ad A$.
Thus its kernel $K$ has weight zero for the diagonal action of $\frh$,
meaning that $[A^{(i)}+A^{(j)},K^{ij}]=0$ for every $A\in\frh$.
The operations in \eqref{eq:3:r} preserve this identity,
so $[A^{(i)}+A^{(j)},r^{ij}]=0$ as well.

Set $s_i\ceq S(z_i)$ and $c_{ij}\ceq s_i-s_j$.
Define $\clA\colon\frg^{\otimes 3}\to\frg^{\otimes 3}$
as the tensor product of the three automorphisms $e^{s_i\ad\lambda}$
acting in factors $i=1,2,3$, respectively.
Each Lie algebra automorphism extends uniquely
to a unital automorphism of the universal enveloping algebra.
We use $\clA$ also for the tensor product of these extensions.
In particular, it fixes the unit in the unused factor of $r^{ij}$.
Weight zero gives
\begin{align}\label{eq:3:chg}
 K^{ij}=B^{ij}+c_{ij}\oh^{ij},\quad B^{ij}\ceq\clA r^{ij}.
\end{align}
This also proves skew symmetry of $r$ from skew symmetry of $K$.

When differentiating $B^{ij}$, the extra term is $c_{ij}[H_a^{(i)},B^{ij}]$
in addition to $\clA\pd_a r^{ij}$.
Thus the extra terms in the derivative part of \eqref{eq:3:cdy} are
\begin{align*}
 \sum_a\bigl(c_{23}H_a^{(1)}[H_a^{(2)},B^{23}]
            -c_{13}H_a^{(2)}[H_a^{(1)},B^{13}]
            +c_{12}H_a^{(3)}[H_a^{(1)},B^{12}]\bigr).
\end{align*}

The mixed commutators of \eqref{eq:3:chg} give the same three tensors
with coefficients $c_{12}-c_{13}$,
$c_{12}+c_{23}$ and $c_{23}-c_{13}$, respectively.
For instance, the terms in $B^{23}$
come from $[c_{12}\oh^{12}+c_{13}\oh^{13},B^{23}]$.
Weight zero replaces $[H_a^{(3)},B^{23}]$ by $-[H_a^{(2)},B^{23}]$.
The coefficients cancel because $c_{13}=c_{12}+c_{23}$.
All commutators between the tensors $\oh^{ij}$ vanish because $\frh$ is abelian.
Consequently,
\begin{align*}
 0=\CDYB(K)=\clA\CDYB(r)
\end{align*}
by \cref{thm:3:ker}.
This proof of the equation uses no theta function identity.

\emph{Determining the meromorphic function.}
On a disc around zero, $T_0 r=-\delta_0\Omega$ follows from \eqref{eq:3:r}.
With our normalization of the measure, $T_0(1/z)=-\delta_0$,
since $\pd_y-\tau\pd_x=(\bar{\tau}-\tau)\pd_{\bar{z}}$
and $\rmd\Re z\,\rmd\Im z=(\Im\tau)\rmd x\,\rmd y$.
Hence $r-\Omega/z$ is holomorphic there.
In \eqref{eq:3:r}, $K$ is periodic and $S(z+\tau)=S(z)+\kappa$.
The exponential therefore acquires a factor $e^{-\kappa\ad\lambda}$
on the first tensor factor,
while the subtraction of $S\oh$ contributes $-\kappa\oh$
since the exponential fixes $\frh$.
Thus
\begin{align}\label{eq:3:per}
 r(\lambda,z+1)=r(\lambda,z),\quad 
 r(\lambda,z+\tau)=e^{-\cp\ad\lambda}r(\lambda,z)-\cp\oh.
\end{align}

For each Fourier mode, $h$ acts on its $\frh$-valued coefficient
by a scalar independent of the vector in $\frh$.
Thus the restriction of $r(\lambda,z)$
to $\frh$ is a scalar multiple of the identity.
The scalar has the same principal parts and additive periods
as $\rho$ by \eqref{eq:3:per} and \eqref{eq:3:tpr}.
Their difference is constant and vanishes by oddness.

On $\frg_\alpha$, put $u=\alpha(\lambda)$.
The function $\phi(z,u)$ has residue one at zero
and multipliers $1,e^{-\cp u}$ by the simple zero of $\theta$ at zero
and the translation laws \eqref{eq:3:tpr}.
The difference from the root coefficient of $r$
is therefore entire and $1$-periodic.
Let $a_n$ be the coefficient of $e^{\cp nz}$
in its Laurent expansion in $e^{\cp z}$, for $n\in\bbZ$.
Translation by $\tau$ gives $(e^{\cp n\tau}-e^{-\cp u})a_n=0$.
All vanish since $u\notin\Lambda_\tau$.
This proves \eqref{eq:3:fel}.
\end{proof}

%%%%%%%%%%%%%%%%%%%%%%%%%%%%%%%%%%%%%%%%
\subsection{Constant root vectors and constant Cartan sections}
\label{ss:3:rol}

For $\alpha\in\Phi$, the constant section with value $e_\alpha\in\frg_\alpha$
is an eigenvector of $T$ with eigenvalue $-\alpha(\lambda)$.
Its contribution to $h$ is $1/\alpha(\lambda)$,
giving the pole along $\alpha(\lambda)=0$ near the origin.
The constant Cartan sections, on the other hand, remain in both degrees.
In \eqref{eq:3:wk}, the averages $PX,PF,PG\in\frh$
of the Cartan components of the three test functions specify
the three directions of differentiation in $\lambda$.
If a skew contraction of a derivation has $P=0$,
the same computation gives the ordinary classical Yang--Baxter equation.

\begin{proof}[Proof of \cref{thm:1:A}]
For $K_\lambda$, skewness in part~\ref{item:A:skew} follows
from \cref{thm:2:inv}, and part~\ref{item:A:cdybe} is \cref{thm:3:ker}.
For $r$, \cref{thm:3:fel} proves both assertions
and gives the formula in part~\ref{item:A:formula}.
In Felder's formula for $\Omega$ \cite[Section~2, p.~1249]{FelderICM},
the coefficient of the root component is $\sigma(w,z)=\phi(z,-w)$,
where $w$ is the dynamical argument and $z$ the spectral argument.
This accounts for the change of sign in the dynamical coordinate.
\end{proof}

Felder and Wieczerkowski \cite[Section~4.2, p.~154]{FW}
derive the dynamical Yang--Baxter equation
from the flatness of the Knizhnik--Zamolodchikov--Bernard connection,
with the sign convention for $\lambda$ described above.
The meromorphic tensor \eqref{eq:3:fel} is the elliptic solution
in Etingof and Varchenko's classification of dynamical $r$-matrices
with spectral parameter \cite[(4.7) and Theorem~4.2]{EV}.
Here the three derivatives already arise for the periodic kernel $K_\lambda$
from the three projections in \eqref{eq:3:wk}.

%%%%%%%%%%%%%%%%%%%%%%%%%%%%%%%%%%%%%%%%%%%%%%%%%%%%%%%%%%%%%%%%%%%%%%%%%%%%%%%%
%%%%%%%%%%%%%%%%%%%%%%%%%%%%%%%%%%%%%%%%%%%%%%%%%%%%%%%%%%%%%%%%%%%%%%%%%%%%%%%%
\section{Four-dimensional Chern--Simons theory with coadjoint orbit defects}
\label{s:4}

In the classical action, we fix the complex structure of $E$,
the differential $\rmd z$ and the marked points $z_i$.
We call fields defined on all of $X$ \emph{bulk fields}.
A \emph{coadjoint orbit defect} at $z_i$ consists here of a field
$I_i\colon\Sigma\to\clO_i$ on the cylinder $\Sigma\times\{z_i\}$
and its coupling to the connection in \eqref{eq:4:srf}.
We first use smooth bulk fields to derive the variational equations.
The resulting spatial constraint is distributional.
Its domain and the algebra of observables are specified in \cref{ss:4:obs}.

%%%%%%%%%%%%%%%%%%%%%%%%%%%%%%%%%%%%%%%%
\subsection{The action and its normalization}
\label{ss:4:act}

Recall that $X=\clT\times S^1_s\times E$ and that $\bfG$ has Lie algebra $\frg$.
We use the trivial smooth $\bfG$-bundle on $X$ and work locally in the group.
Here $t$ denotes time, $\pd_t$ is the time derivative,
and $s$ is the coordinate on the spatial circle, also denoted by $S^1$.
We consider variations supported in the interior of $\clT$.

Since the action pairs the Chern--Simons form with $\rmd z$,
a component of the connection along $\rmd z$ does not contribute.
We therefore take the quotient of the de Rham complex on $X$
by the differential ideal generated by $\rmd z$.
Thus forms that differ by a term
containing a factor $\rmd z$ represent the same class.
In degree $j$, this quotient is $\Omega^j(X)/(\rmd z\wedge\Omega^{j-1}(X))$.
The coframe $\rmd t,\rmd s,\rmd z,\eta$ gives a unique representative
using only $\rmd t,\rmd s,\eta$.
Since $\rmd(\rmd z)=0$, exterior differentiation induces a map $d_X'$
from this quotient in degree $j$ to the quotient in degree $j+1$.
Denote by $D_E$ the scalar operator $\kappa T_0$ of \cref{ss:3:mer}.
On functions, the induced differential $d_X'$ is
\begin{align*}
 d_X'=\rmd t\,\pd_t+\rmd s\,\pd_s+\eta D_E/\kappa,
 \quad D_E=\pd_y-\tau\pd_x.
\end{align*}

A partial connection on this bundle is an operator $d_X'+\clA$
with $\clA$ a $\frg$-valued one-form in this quotient.
From now on, $\clA$ denotes this connection form.
We write
\begin{equation}\label{eq:4:con}
 \clA=-a_t\,\rmd t+b\,\rmd s-C\,\eta/\kappa.
\end{equation}
Here $a_t,b,C$ are $\frg$-valued functions.
In particular, the three covariant derivatives
in our coordinates are $\pd_t-a_t$, $\pd_s+b$ and $D_E-C$.

Denote the exterior product by $\wedge$.
We extend the pairing and the Lie bracket to forms
by wedging their form parts in the displayed order
and pairing or bracketing their Lie algebra parts.
Write $[\,\cdot\,]_{ts\eta}$
for the coefficient of $\rmd t\wedge\rmd s\wedge\eta$.
We use the bulk functional
\begin{equation}\label{eq:4:cs}
 -\frac{1}{2}\int_{\clT\times S^1\times E}
  \left[\pair{\clA}{d_X'\clA}+\frac{1}{3}\pair{\clA}{[\clA,\clA]}
  \right]_{ts\eta}\rmd t\,\rmd s\,\rmd^2 z.
\end{equation}
Since $\rmd z\wedge\eta=\kappa\,\rmd x\wedge\rmd y$,
this is the Chern--Simons three-form paired with $\rmd z$
and multiplied by $-1/(2\kappa)$.
This choice fixes the residue normalization.

%%%%%%%%%%%%%%%%%%%%
\subsubsection*{The action on the cylinders}
For each $1\le i\le n$, fix $\nu_i\in\clO_i$.
We view $\clO_i$ as the adjoint orbit of $\nu_i$
by the identification $\frg^*\cong\frg$.
The orbit field is a map $I_i\colon\clT\times S^1\to\clO_i$.
The orbit map $\bfG\to\clO_i$, $g\mto\Ad_g\nu_i$, is a submersion.
On an open set $O_i\subset\clO_i$
admitting a local section $\sigma_i\colon O_i\to\bfG$,
put $g_i=\sigma_i\circ I_i$ wherever $I_i$ takes values in $O_i$.
Then $I_i=\Ad_{g_i}\nu_i$.

Write $\delta$ for exterior differentiation in field space.
Thus $g_i^{-1}\delta g_i$ is the pullback of the left Maurer--Cartan form,
which sends a tangent vector $v$ at $g$ to $g^{-1}v$.
On $O_i$, we use the local potential
$\Theta_i\ceq\pair{\nu_i}{\sigma_i^{-1}\delta\sigma_i}$
for the orbit symplectic form $\delta\Theta_i$.
For $X,Y\in\frg$, the Maurer--Cartan identity
gives $\delta\Theta_i([X,I_i],[Y,I_i])=-\pair{I_i}{[X,Y]}$.
A change of local lift changes the potential by a locally exact form.

The cylinder at $z_i$ contributes
\begin{equation}\label{eq:4:srf}
 \int_{\clT\times S^1}
 \left(\Theta_i(\pd_t I_i)-\pair{I_i}{a_t(s,z_i)}\right)
 \rmd t\,\rmd s.
\end{equation}
Time dependence is suppressed in the integrand.
The fields on different cylinders are independent
before the constraint is imposed.
For a related coupling on the projective line, see Caudrelier, Stoppato
and Vicedo \cite[Section~2.2, (2.6)--(2.8)]{CSV}.
Their two families of defects couple to different components
of the connection on $\Sigma$.
In \eqref{eq:4:srf}, every orbit field couples to $a_t$.

%%%%%%%%%%%%%%%%%%%%
\subsubsection*{The Hamiltonian form of the action}
For $M=S^1_s\times E$ or $M=S^1_s$, integrating the invariant form
gives a pairing $C^\infty(M,\frg)\times C^\infty(M,\frg)\to\bbC$.
We write $(\cdot,\cdot)_4$ for the pairing with measure $\rmd s\,\rmd^2z$
and $(\cdot,\cdot)_1$ for the one with measure $\rmd s$.
When one argument is a distribution, the pairing is understood by duality.

Collect the orbit fields into $I\ceq(I_1,\ldots,I_n)$.
For a tuple $B=(B_i)_{i=1}^n$ of $\frg$-valued loops,
let $\Delta B\ceq\sum_i B_i\delta_{z_i}$ be the corresponding point source,
where $\delta_{z_i}$ is the unit point mass at $z_i$ on $E$.
At fixed $s$, this defines a linear map
from $\frg^n$ to $\frg$-valued distributions on $E$.
Testing near each of the distinct points recovers its coefficient,
so the map is injective.
Define the constraint $\clG$ and its bulk part $G$ by
\begin{align}\label{eq:4:gau}
 \clG\ceq G+\Delta I, \quad 
 G\ceq \kappa^{-1}(\pd_s C+D_E b-[C,b]).
\end{align}
The equation $\clG=0$ will be called the \emph{Gauss law}.
Its term $G$ is determined solely by the bulk connection.
The contribution $\Delta I$ is supported on the marked points.

Denote the spatial symplectic potential by $\Theta_{\rsp}$
and the total action by $\clS$.
We obtain
\begin{align}\label{eq:4:act}
 \Theta_{\rsp}\ceq-\kappa^{-1}(b,\delta C)_4
                  +\sum_i\int_{S^1}\Theta_i\,\rmd s,\quad
 \clS=\int_{\clT}\bigl(\Theta_{\rsp}(\pd_t)-(a_t,\clG)_4\bigr)\,\rmd t.
\end{align}
In this formula, $\Theta_{\rsp}(\pd_t)$ means evaluation
on the velocity of the spatial fields.

To check the signs, the time derivatives in the three-form in \eqref{eq:4:cs}
contribute $\kappa^{-1}(\pair{b}{\pd_t C}-\pair{C}{\pd_t b})$.
After integration by parts in the spatial variables,
the terms with $a_t$ give $2\pair{a_t}{G}$.
Adding \eqref{eq:4:srf} gives \eqref{eq:4:act} up to an endpoint term.
Thus $a_t$ is a Lagrange multiplier imposing $\clG=0$.

%%%%%%%%%%%%%%%%%%%%%%%%%%%%%%%%%%%%%%%%
\subsection{Spatial brackets and gauge transformations}
\label{ss:4:brk}

Let $\omega\ceq\delta\Theta_{\rsp}$ be the spatial symplectic form.
For even functions $F,H$ on field space,
define the Hamiltonian vector field $X_F$ by $\iota_{X_F}\omega=-\delta F$
and the bracket by $\{H,F\}=X_F(H)$.
Here $\iota_{X_F}$ inserts $X_F$ in the first slot of a form.

Write $\delta_{st}\ceq\delta(s-t)$ for the periodic delta function,
where $s,t\in S^1_s$ now denote two spatial arguments at a fixed time.
The spectral arguments $z,w$ in the first bracket below are points of $E$.
For the orbit variables, we take brackets of the scalar functions
obtained by pairing $I_i$ with Lie algebra elements.
The nonzero equal-time Poisson brackets of the fields
are given, up to skew-symmetry, by
\begin{align}\label{eq:4:brk}
 \{C_1(s,z),b_2(t,w)\}
   &=-\kappa\Omega_{12}\delta_{st}\delta_w(z), \quad 
 \{\pair{I_i(s)}{X},\pair{I_j(t)}{Y}\}
   =\delta_{ij}\pair{I_i(s)}{[X,Y]}\delta_{st}.
\end{align}
In the first equation, the subscripts refer to the two tensor factors
and $\Omega$ is defined in \eqref{eq:2:omg}.
In the second, $X,Y\in\frg$ are arbitrary.

For a smooth gauge parameter $X\colon S^1\times E\to\frg$,
define its Hamiltonian generator $\clJ_X\ceq(\clG,X)_4$.
We write $X(z_i)$ for the loop $s\mto X(s,z_i)$.
Integrating by parts on $S^1\times E$ to remove derivatives
from the variations gives
\begin{align}\label{eq:4:gge}
 \{C,\clJ_X\}&=D_E X+[X,C],\quad
 \{b,\clJ_X\}=-\pd_s X+[X,b],\quad
 \{I_i,\clJ_X\}=[X(z_i),I_i].
\end{align}
For later use, the corresponding finite transformation
by a smooth map $a\colon S^1_s\times E\to\bfG$ is
\begin{equation}\label{eq:4:fin}
 C^a=\Ad_a C+(D_Ea)a^{-1},\quad
 b^a=\Ad_a b-(\pd_s a)a^{-1},\quad I_i^a=\Ad_{a(z_i)}I_i.
\end{equation}
The signs follow by conjugating $D_E-C$ and $\pd_s+b$, respectively.
The field $I_i$ is a section of the adjoint bundle along the cylinder at $z_i$,
so its transformation involves only the value of $a$ there.
Differentiating \eqref{eq:4:fin} at $a=\exp(tX)$
for $t=0$ recovers \eqref{eq:4:gge}.
The bulk constraint $-\kappa G$ is the curvature $[\pd_s+b,D_E-C]$.
Conjugation of the two operators conjugates their commutator.
For the sources, multiplication by a smooth function evaluates
that function at the support of each point mass,
so $\Ad_a(I_i\delta_{z_i})=(\Ad_{a(z_i)}I_i)\delta_{z_i}$.
Thus $\clG=G+\Delta I$ transforms by the adjoint action.
Together with \eqref{eq:4:gge}, this identifies $\clG$
as the moment map paired with smooth gauge parameters by $(\cdot,\cdot)_4$.
In particular, $\{\clJ_X,\clJ_Y\}=\clJ_{[X,Y]}$.
The constraints are therefore first class,
meaning that the bracket of two constraint generators vanishes on $\clG=0$.
Integration by parts produces no boundary term
because $S^1\times E$ has no boundary.
The Hamiltonian of \eqref{eq:4:act} is $\clJ_{a_t}$,
so its evolution is a gauge transformation.

%%%%%%%%%%%%%%%%%%%%%%%%%%%%%%%%%%%%%%%%
\subsection{The BFV differential}
\label{ss:4:bfv}

For the homological interpretation of BFV reduction of a constrained
Poisson algebra, see Stasheff \cite{Stasheff}.
Here the constraints are the components of the Gauss law \eqref{eq:4:gau}.
To record the constraints and their infinitesimal symmetries in one complex,
introduce a variable $c$ of degree $1$ in the Lie algebra
of gauge transformations and its conjugate variable $\pi$ of degree $-1$
in the dual space (see \eqref{eq:4:scl} for the spaces used here).
We call $c$ the \emph{ghost} and $\pi$ the \emph{ghost momentum}.
For a homogeneous quantity $F$, write $|F|$ for its degree.
Parity means degree modulo two, and interchanging homogeneous coefficients $F,H$
introduces the sign $(-1)^{|F||H|}$.
We extend the Lie bracket to graded coefficients with this rule.
In particular, $[c,c]$ need not vanish.
The degree-zero Poisson bracket obeys $\{F,H\}=-(-1)^{|F||H|}\{H,F\}$,
so it is symmetric on odd functions.
For smooth $\frg$-valued test functions $X,Y$ of degree zero on $S^1\times E$,
the conjugacy of $c$ and $\pi$ means $\{(c,X)_4,(\pi,Y)_4\}=(X,Y)_4$.
All brackets between these variables and the original fields vanish.

Define the degree-one Hamiltonian $\clQ$, called the \emph{BFV charge},
and the derivation $Q$ by
\begin{equation}\label{eq:4:chg}
 \clQ\ceq(\clG,c)_4-\frac{1}{2}(\pi,[c,c])_4,\quad Q\ceq\{\clQ,-\}.
\end{equation}
In $\{\clQ,\clQ\}$, the first term paired with itself gives $(\clG,[c,c])_4$.
The two mixed brackets each contribute minus one half of this expression.
The remaining term vanishes by the Jacobi identity.
Thus $\clQ$ satisfies the \emph{classical master equation}
$\{\clQ,\clQ\}=0$, which implies $Q^2=0$ by the graded Jacobi identity.

We denote by $\clF$ the graded space of fields $(C,b,I,c,\pi)$
with this differential.
We use $Q$ both for the vector field
and for the derivation it induces on functions.
For degree-zero fields,
the sign of the gauge action is reversed relative to \eqref{eq:4:gge},
since the generator in that formula is in the second argument.
In components, we obtain
\begin{align}\label{eq:4:Q}
 Qc&=-[c,c]/2,& 
 QC&=-D_Ec-[c,C],\notag\\
 Qb&=\pd_s c-[c,b],& 
 QI_i&=-[c(z_i),I_i],\notag\\
 Q\pi&=G+\Delta I-[c,\pi],&
 G&=\kappa^{-1}(\pd_s C+D_E b-[C,b]).
\end{align}

In the last line of \eqref{eq:4:Q},
the term with $\pi$ is the coadjoint action on the ghost momentum,
identified with the adjoint action by the invariant form.
At $c=\pi=0$, the equation $Q\pi=0$ is exactly the Gauss law \eqref{eq:4:gau}.

%%%%%%%%%%%%%%%%%%%%%%%%%%%%%%%%%%%%%%%%
\subsection{Spaces of fields and observables}
\label{ss:4:obs}

%%%%%%%%%%%%%%%%%%%%
\subsubsection*{Sobolev spaces in the elliptic variable}
Fix an integer $k>1$.
Recall that $V_j=H^j(E,\frg)$ in \eqref{eq:2:bnd}.
All fields depend smoothly on the spatial coordinate $s$.
At each $s\in S^1_s$, we require $I_i(s)\in\clO_i$
and impose the following regularity in the elliptic variable
\begin{equation}\label{eq:4:scl}
 C\in V_k,\quad b\in V_{-k},\quad
 c\in V_{k+1},\quad\pi\in V_{-k-1}.
\end{equation}

Thus each of $C,b,c,\pi$ splits as $Y=PY+Y'$ with $Y'$
in the corresponding space $V'_j$ of \cref{ss:2:sdr}.
In particular, the pairs $(C,b)$ and $(c,\pi)$ have opposite Sobolev orders,
so their constant and complementary components pair separately.
The curvature takes values in $V_{-k-1}$.
At each $s$, the source map $\Delta$ of \eqref{eq:4:gau}
is linear on $\frg^n$, the space of all $n$-tuples.
We denote its image, the space of allowed sources, by $\clD$.
\begin{equation}\label{eq:4:dlt}
 \Delta\colon\frg^n\lto V_{-k-1},\quad
 \Delta I=\sum_i I_i\delta_{z_i},\quad
 \clD=\im\Delta.
\end{equation}

For a loop $\lambda$ in $U_\tau$, compactness of $S^1$ allows us to keep
the values of all nearby loops in a single compact subset of $U_\tau$.
The bounds in \eqref{eq:2:bnd} are then uniform in $s$.

The Sobolev embedding and multiplication theorems
on a surface give continuous evaluation on $V_k$
and bounded multiplication $H^k\times H^k\to H^k$.
Multiplication by a member of $H^{k+1}$ preserves both $H^k$
and $H^{k+1}$, hence their duals.
Consequently, $\Delta I=\sum_i I_i\delta_{z_i}$ belongs to $V_{-k}$,
$D_E b$ belongs to $V_{-k-1}$ and $D_Ec$ belongs to $V_k$.
In particular, \eqref{eq:4:chg} and all its first variations are defined.
Since $G\in V_{-k-1}$, its pairing with $c$ uses the duality
between $V_{-k-1}$ and $V_{k+1}$.
This explains the choice of one more derivative for $c$ than for $C$.

%%%%%%%%%%%%%%%%%%%%
\subsubsection*{Observables and their completion}
We describe the algebra $\Obs(Y)$ for $Y=\clF$
and use the same construction for the other spaces of fields below.
Choose local Darboux coordinates on each orbit
and let $x$ denote the tuple of all field coordinates.
Before completion, we take the unital graded commutative algebra generated
by functionals of the following form, where $m$ is a nonnegative integer
and $\pd_s^j$ means the $j$-fold spatial derivative, with $\pd_s^0=\id$.
\begin{equation}\label{eq:4:gen}
 F(x)=\int_{S^1} f(s,x(s),\pd_s x(s),\ldots,\pd_s^m x(s))\,\rmd s.
\end{equation}
The density $f$ is smooth in $s$ and polynomial in the remaining entries,
with continuous multilinear coefficients on the indicated Sobolev spaces.

We use the graded symmetry rule for odd arguments.
Locality here means dependence on finitely many derivatives
at the same spatial point.
We do not require locality on $E$.

For the completion, take formal Taylor series in the deviations
from a fixed solution, using local coordinates centered at that solution.
We specify the solutions in \cref{ss:5:par}.
At each homogeneous degree,
allow a finite sum of products of integrals of the form \eqref{eq:4:gen}.
The maximal number $m$ of spatial derivatives may depend on this degree.
This description allows pullback by the formal maps used below.
Write $\Obs^j(Y)$ for the part of cochain degree $j$.
The differential acts by $Q\colon\Obs^j(Y)\to\Obs^{j+1}(Y)$.
The cochain degree is independent of the order of the Taylor expansion.

%%%%%%%%%%%%%%%%%%%%
\subsubsection*{The bracket on observables}
Here $a$ indexes field coordinates, including the coordinates on the orbits.
For the component $x^a$,
the variational derivative $\delta F/\delta x^a$
is the coefficient paired with a variation of $x^a$
after integration by parts on the circle.
In \eqref{eq:4:gen}, this gives
\begin{equation}\label{eq:4:var}
 \frac{\delta F}{\delta x^a}
 =\sum_{j=0}^m(-\pd_s)^j \frac{\pd f}{\pd(\pd_s^j x^a)}.
\end{equation}
The partial derivative on the right treats the derivatives of the fields
as independent arguments of $f$.
For an odd coordinate $\psi$, the left derivative of $f$ is defined
by writing the term linear in its variation as $\delta\psi\,(\pd^L_\psi f)$,
with $\delta\psi$ on the left.
At each polynomial degree, the sum is finite.
The derivative takes values in the appropriate continuous dual
by \eqref{eq:4:scl} and reflexivity.
At fixed $s$, the derivatives with respect to $C,b,c,\pi$ take values
in $V_{-k},V_k,V_{-k-1},V_{k+1}$, respectively.
The derivative with respect to the orbit variable $I_i$ is a covector
in $T^*_{I_i(s)}\clO_i$.

The Poisson tensor interchanges the two paired spaces.
Contracting two variational derivatives gives a density
depending on only finitely many spatial derivatives of the fields.
The product rule then proves closure for products of integrals.
The graded Jacobi identity follows in Darboux coordinates
by cancellation of the graded symmetric second variations
after integration by parts.

To check that the bracket extends to formal series,
consider two homogeneous terms of Taylor degrees $a$ and $b$.
Each variational derivative lowers the degree by one.
A constant Poisson tensor therefore gives degree $a+b-2$,
and a linear Lie--Poisson tensor at the origin gives degree $a+b-1$.
Translation to another base point adds a constant tensor in the latter case.
Thus only finitely many pairs of degrees contribute at each order.
At each Taylor degree,
the coordinate changes below use only finitely many spatial derivatives
and depend smoothly on the Sobolev variables.
Their pullbacks therefore act on these algebras.

We interpret the bracket of two fields
as a distribution in their spatial arguments.
For example, let $F,G$ be scalar field components
and let $f,g$ be smooth functions on the circle.
The distribution $\{F(s),G(t)\}$ acts on $f\otimes g$ by
\[
 \left\{\int_{S^1} f(s)F(s)\,\rmd s,
         \int_{S^1} g(t)G(t)\,\rmd t\right\}.
\]
At each $s$, the original field $b(s)$ belongs to $V_{-k}$
and acts on $V_k$ by duality.
In particular, point evaluation $b\mto b(z)$ is not continuous on $V_{-k}$.
We evaluate $b$ at individual points of $E$ only after restricting
to a section on which elliptic regularity gives smoothness
away from the marked points.
A field such as $L(z)$ is a distribution in $s$
with observable coefficients in this sense.

For instance, the original $\{b_1,b_2\}$ vanishes,
whereas the bracket of the spatial field
after restriction to a gauge section need not vanish.
A projection of the fields that pulls observables back
by a Poisson map will be constructed in \cref{s:8}.
It is important to keep track of the direction of each map.

%%%%%%%%%%%%%%%%%%%%%%%%%%%%%%%%%%%%%%%%%%%%%%%%%%%%%%%%%%%%%%%%%%%%%%%%%%%%%%%%
%%%%%%%%%%%%%%%%%%%%%%%%%%%%%%%%%%%%%%%%%%%%%%%%%%%%%%%%%%%%%%%%%%%%%%%%%%%%%%%%
\section{The spatial complexes and the residual fields}
\label{s:5}

To compare the fixed-orbit theory with the curvature equation
modulo point sources, we factor the map $f$ of \eqref{eq:1:sqr}
at fixed time as $\clF\xrightarrow{a}\rclX\xrightarrow{q}\clX$.
The map $a$ includes each orbit $\clO_i$ in $\frg$.
The map $q$ forgets the variables $I_i$ and takes the quotient by point sources
in spatial form degree two (see \eqref{eq:5:f} and \eqref{eq:5:frm}).

%%%%%%%%%%%%%%%%%%%%%%%%%%%%%%%%%%%%%%%%
\subsection{Formal maps and contractible pairs}
\label{ss:5:par}

%%%%%%%%%%%%%%%%%%%%
\subsubsection*{The base point and the tangent complex}
Fix a solution of the Gauss law with $C=\kappa\lambda$,
$\lambda(s)\in U_\tau$ and $c=\pi=0$.
On the section \eqref{eq:5:j}, the orbit variables satisfy $A_i=I_i$
and $b=p_0+h_\lambda\Delta A$ with $p_0=Pb$.
Use the images of this solution as base points for the other field spaces.
The statements below are local near such a solution.
We do not assume existence for every choice of orbits.

Let $\clY$ denote a graded space of fields
with a degree-one vector field $Q$ vanishing at the base point.
Write $x$ for coordinates centered there.
For each $m\ge1$, let $Q_m$ be the $m$th derivative of $Q$ at that point,
a multilinear map from $m$ copies of the tangent space to itself.
The Taylor expansion of $Q$ is
\begin{equation}\label{eq:5:tay}
 Q(x)=\sum_{m\ge1}\frac{1}{m!}Q_m(x,\ldots,x).
\end{equation}
The coefficients $Q_m$ are graded symmetric.
The identity $Q^2=0$ on functions implies $Q_1^2=0$.

Write the tangent space of $\clY$ at the base point as $V[1]$
for a graded space $V$, with $V[1]^k\ceq V^{k+1}$.
The pair $(V[1],Q_1)$ is the \emph{tangent complex}.
Each graded symmetric $Q_m$ of degree one on $V[1]$
corresponds to a graded antisymmetric $L_\infty$-bracket of degree $2-m$ on $V$.
Polarizing each homogeneous part of $Q^2=0$
gives the corresponding $L_\infty$ identity.

For spaces $\clY,\clZ$ with vector fields $Q_{\clY},Q_{\clZ}$,
a formal map $F\colon\clY\to\clZ$
preserving the base points defines an $L_\infty$-morphism if
\begin{equation}\label{eq:5:mor}
 Q_{\clY}F^*=F^*Q_{\clZ}.
\end{equation}
Its derivative is then a map of tangent complexes.
We call $F$ a quasi-isomorphism
if this derivative induces an isomorphism on cohomology.
In \cref{s:8}, we ask separately whether the pullback $F^*$ induces
an isomorphism on the cohomology of observables.

For two such morphisms $F,G\colon\clY\to\clZ$,
a homotopy $F\simeq G$ is a base-point-preserving algebra map from functions
on $\clZ$ to functions on $\clY$ with values in differential forms on $[0,1]$.
It intertwines $Q_{\clZ}$
with the sum of $Q_{\clY}$ and the exterior derivative on the interval,
and restricts to $F^*$ and $G^*$ at the two endpoints.
We call two maps in opposite directions \emph{homotopy inverses}
if each composite is homotopic to the identity on its domain.

%%%%%%%%%%%%%%%%%%%%
\subsubsection*{Elimination of a contractible pair}
We describe the elementary contraction used below to remove variables
from the spatial complexes without changing their cohomology.
Suppose the coordinates can be written as $(x,y,w)$
with $Qx=Q_0(x)$, $Qy=w$ and $Qw=0$.
Here $Q_0$ is the differential on the $x$ variables alone.
We call $(y,w)$ a contractible pair.
Let $Y$ be the space of triples and $Z$ the space of $x$ coordinates.
The projection $p\colon Y\to Z$ sends $(x,y,w)$ to $x$,
and the section $j\colon Z\to Y$ sends $x$ to $(x,0,0)$.
Thus $pj=\id$, whereas $jp$ sets $y,w$ to zero.
To construct a homotopy $jp\simeq\id$, write $u_0$ for the coordinate
on $[0,1]$ and $\rmd_{u_0}$ for its exterior derivative.
The pullback fixes $x$ and sends
\begin{equation}\label{eq:5:hom}
 y\lmto u_0y,\quad w\lmto u_0w+\rmd u_0\,y.
\end{equation}
The pullback intertwines $Q$ with $Q+\rmd_{u_0}$
because $(Q+\rmd_{u_0})(u_0y)=u_0w+\rmd u_0\,y$.

On functions, let $N$ count the occurrences of $y,w$,
including their spatial derivatives.
Define the derivation $\sigma$ of degree $-1$ by $\sigma w=y$,
$\sigma y=\sigma x=0$ and extend it to commute with $\pd_s$.
Then $Q\sigma+\sigma Q=N$, as one checks on generators.
Group the terms of a function according to their total degree in $y,w$
and their spatial derivatives, independently of cochain degree.
The constant term in these variables is the restriction to $y=w=0$.
On the homogeneous part of degree $m$, $N$ acts by multiplication by $m$.
Define the cochain homotopy $K$ to vanish on the constant term
and to act by $\sigma N^{-1}=\sigma/m$ for $m>0$.
Thus $K\colon\Obs^j(Y)\to\Obs^{j-1}(Y)$ lowers cochain degree by one,
while preserving the number of pair variables.
This $K$ is distinct from the spectral kernel $K_\lambda$.
It satisfies
\begin{equation}\label{eq:5:obs}
 QK+KQ=\id-p^*j^*.
\end{equation}
Together with $j^*p^*=\id$, this shows that $p^*$
and $j^*$ induce mutually inverse maps on cohomology.
The formula for $K$ respects integration by parts and extends
to the completion of \cref{ss:4:obs} degree by degree.
For the use of contractible pairs in gauge theory,
see \cite[Section~2.6.1, p.~8]{BG}.

%%%%%%%%%%%%%%%%%%%%%%%%%%%%%%%%%%%%%%%%
\subsection{Relaxing the orbit condition}
\label{ss:5:mod}

The model $\clF$ of \cref{ss:4:bfv} includes
the orbit conditions $I_i\in\clO_i$.
Define $\rclX$ by the same equations \eqref{eq:4:Q} with arbitrary $I_i\in\frg$.
The map $a\colon\clF\to\rclX$ is orbit inclusion.
Since $QG=-[c,G]$ and $Q\Delta I=-[c,\Delta I]$,
Jacobi gives $Q^2=0$ in both models.
The unrestricted equations are at most quadratic.
In orbit coordinates, higher Taylor terms are allowed.

For $Y\in V_{-k-1}$, let $\ol Y$ denote
its class modulo point sources in $V_{-k-1}/\clD$.
The fields of $\clX$ are $C,b,c$ and $\ol{\pi}\in V_{-k-1}/\clD$.
Keep the equations in \eqref{eq:4:Q} for $C,b,c$ and set
\begin{equation}\label{eq:5:qot}
 Q\ol{\pi}=\ol{G}-[c,\ol{\pi}].
\end{equation}
Multiplication by $c$ preserves $\clD$.
The maps
\begin{equation}\label{eq:5:f}
 q\colon\rclX\to\clX,\quad
 (C,b,c,\pi,I)\mto(C,b,c,\ol{\pi}),\quad f=q a
\end{equation}
intertwine the differentials.
Here $q$ takes the quotient
and $f\colon\clF\to\clX$ is its restriction to $\clF$.
In the original affine bulk coordinates,
the map $f$ is linear and forgets the orbit variables.

%%%%%%%%%%%%%%%%%%%%%%%%%%%%%%%%%%%%%%%%
\subsection{The differential graded Lie algebra on the Lax side}
\label{ss:5:dgl}

In spatial form degrees zero, one and two, respectively,
take smooth loops with values in the following spaces of coefficients
\begin{equation}\label{eq:5:frm}
 V_{k+1}
 \lto
 \rmd s\,V_{-k}\oplus\eta V_k
 \lto
 \rmd s\wedge\eta\,(V_{-k-1}/\clD)
\end{equation}
with differential $\dsp=\rmd s\,\pd_s+\eta D_E/\kappa$.
The bracket wedges the forms and takes the Lie bracket of their coefficients,
passing to the quotient in degree two.
This is well defined because the subspace of degree-two forms
with coefficients in $\clD$ is an ideal.
Indeed, bracketing a point mass with a function evaluates the function
at its support, and all forms of higher degree vanish.
In a bracket of two one-forms,
only the mixed product $V_k\times V_{-k}\to V_{-k}$ survives.
Leibniz follows by approximation or duality.
Thus \eqref{eq:5:frm} is a differential graded Lie algebra.

We add form degree to field degree to obtain total degree,
placing forms to the left with the graded sign rule.
The total degree-one element $\bbA$ collecting the fields
\begin{align*}
 \bbA=c+\rmd s\,b-\eta C/\kappa
                +\rmd s\wedge\eta\,\ol{\pi}
\end{align*}
satisfies $(\dsp+Q)\bbA+[\bbA,\bbA]/2=0$.
The coefficient of $\rmd s\wedge\eta$ in this equation
is $-\ol{G}+Q\ol{\pi}+[c,\ol{\pi}]$, which vanishes by \eqref{eq:5:qot}.
To see why the quotient is needed, replace $\ol{\pi}$ by $\pi$
in $\bbA$ and compute with the differential of $\rclX$.
The coefficient of $\rmd s\wedge\eta$
is now $-G+Q\pi+[c,\pi]=\Delta I$ by \eqref{eq:4:Q}.
Passing to the quotient removes exactly this source term.

\begin{prp}\label[prp]{thm:5:rsl}
The map $q\colon\rclX\to\clX$ in \eqref{eq:5:f} is a quasi-isomorphism.
It admits a local section $j_q$ with $qj_q=\id_{\clX}$
and $j_q q\simeq\id_{\rclX}$.
\end{prp}

\begin{proof}
Choose smooth test functions $\psi_i\colon E\to\bbC$
with $\psi_i(z_j)=\delta_{ij}$,
$\sum_i\psi_i=1$ and $\int_E\psi_i\,\rmd^2z=\delta_{i1}$.
For $i>1$, choose a smooth function supported near $z_i$,
equal to one there and zero near every other marked point.
To make its integral zero, subtract its integral
times a fixed smooth function of integral one
supported away from all marked points.
Take $\psi_1=1-\sum_{i>1}\psi_i$.

For $Y\in V_{-k-1}$, let $\langle Y,\psi_i\rangle_E\in\frg$
denote componentwise distributional evaluation on $\psi_i$.
Define the map $\ell\colon V_{-k-1}\to\frg^n$
and the projection $D\colon V_{-k-1}\to\clD$ by the first two formulas below.
The identity $\sum_i\psi_i=1$ gives the third formula.
\begin{equation}\label{eq:5:l}
 \ell Y=(\langle Y,\psi_i\rangle_E)_i,\quad
 D=\Delta\ell,\quad P D=P.
\end{equation}
Since $\ell\Delta=\id_{\frg^n}$,
$D$ fixes $\clD=\im\Delta$ and $\ker D=\ker\ell$.
Thus $D$ is a bounded projection and
\[
 V_{-k-1}=\clD\oplus\ker\ell,\quad Y=\Delta\ell Y+(1-D)Y.
\]
Each class modulo $\clD$ therefore has a unique representative in $\ker\ell$.
For $\ol{\pi}$, this representative is $(1-D)\pi$.
Equivalently, the inverse of the quotient map restricted to $\ker\ell$
is the bounded map $V_{-k-1}/\clD\to\ker\ell$,
$\ol Y\mto(1-D)Y$.
It is well defined since $(1-D)\Delta=0$.
The remaining coordinates are $y=\ell\pi$ and $w=Qy$.
Indeed, $w=I+\ell(G-[c,\pi])$ solves uniquely for the unrestricted $I$.
In these coordinates, $q$ forgets the pair $(y,w)$.
The differential on the remaining variables
is independent of this pair by \eqref{eq:5:qot}.
Setting $y=w=0$ gives the section $j_q\colon\clX\to\rclX$.
Explicitly, it keeps $C,b,c$, takes the unique lift $\pi\in\ker\ell$ of $\ol\pi$
and sets $I=-\ell(G-[c,\pi])$.
Formula \eqref{eq:5:hom} gives the homotopy $j_q q\simeq\id$.
This construction requires the freedom to solve for $I$ in $\frg^n$.
The resulting entries need not lie on the prescribed coadjoint orbits.
\end{proof}

%%%%%%%%%%%%%%%%%%%%%%%%%%%%%%%%%%%%%%%%
\subsection{Local coordinates near the Cartan slice}
\label{ss:5:chr}

Recall that $\lambda\colon S^1_s\to U_\tau$ is a smooth loop.
At each $s\in S^1_s$, we write $T_\lambda$ for the operator
$T_{\lambda(s)}$ of \eqref{eq:2:T}.
By \eqref{eq:2:bnd}, its restrictions $V'_{k+1}\to V'_k$
and $V'_{-k}\to V'_{-k-1}$ are invertible.
We use the first inverse to solve for a gauge transformation putting $C$
in $\frh$ and making it constant on $E$.
The second inverse determines $b'$ from the equation $(1-P)\clG=0$
on this slice, as in \eqref{eq:5:sta}.

We call the locus $C'=0$ the \emph{Cartan slice},
where $C'\ceq(1-P)C$.
On this locus, $C$ is constant on $E$ and takes values in $\frh$.
For each $s$, we seek $u\in V'_{k+1}$ and $\lambda\in U_\tau$
satisfying the first line of \eqref{eq:5:chr}
with $H\ceq\exp u$ a map from $E$ to $\bfG$.
The second line of \eqref{eq:5:chr} defines the degree-one variables
$v\in V'_{k+1}$ and $\gamma\in\frh$ at the same point $s$.
The term $H^{-1}QH$ accounts
for the dependence of the gauge transformation on the field $C$.
Expressions such as $(D_EH)H^{-1}$ and $H^{-1}QH$ denote
right and left translation of tangent vectors to the identity, respectively,
and $H^{-1}cH$ means $\Ad_{H^{-1}}c$.
\begin{align}\label{eq:5:chr}
\begin{split}
 C&=\Ad_H(\kappa\lambda)+(D_EH)H^{-1},\\
 v&=Qu,\quad
 \gamma=H^{-1}cH+H^{-1}QH.
\end{split}
\end{align}
By \eqref{eq:4:fin}, the first line of \eqref{eq:5:chr}
is equivalent to $C^{H^{-1}}=\kappa\lambda$.
This transformation is periodic on $E$.
It puts the Dolbeault operator in the form $D_\lambda$ of \eqref{eq:1:T}.
To obtain $\bar{\pd}$, one then pulls back to $\bbC$
and applies the generally nonperiodic $g_\lambda$ of \eqref{eq:1:frm}.

At each $s$, the first line of \eqref{eq:5:chr}
defines a map $U_\tau\times V'_{k+1}\to V_k$, $(\lambda,u)\mto C$.
Its derivative at $(\lambda,0)$ sends $(\delta\lambda,\delta u)$
to $\kappa\delta\lambda+\kappa T_\lambda\delta u$.
With respect to $V_k=\frh\oplus V'_k$, this derivative acts
by $\kappa$ on $\frh$ and by $\kappa T_\lambda$ on $V'_{k+1}$.
It is therefore a bounded isomorphism by \eqref{eq:2:bnd}.
The map is smooth by Sobolev multiplication
and smoothness of exponentiation on $H^{k+1}$.
We can thus apply the inverse function theorem at each $s$.
Compactness and uniqueness of the local inverses
give a chart near the chosen loop.

To determine $\gamma$, differentiate the first line of \eqref{eq:5:chr}.
With $X=(QH)H^{-1}$, this gives
\begin{align*}
 QC=\kappa\Ad_H Q\lambda+(D_E-\ad C)X.
\end{align*}
On the other hand, $QC=-(D_E-\ad C)c$ by \eqref{eq:4:Q}.
Conjugating by $H^{-1}$ gives $Q\lambda=-T_\lambda\gamma$.
Apply $P\colon V_k\to\frh$ to this equality.
Since $Q\lambda$ is a constant Cartan section and $PT_\lambda=0$,
we obtain $Q\lambda=0$.
By regularity, the kernel of $T_\lambda$
consists of constant Cartan sections, so $\gamma=P\gamma$.

In what follows, $(\rmd\exp)_u$ denotes
the differential of the exponential at $u$.
At $u=0$, the relation $c=\Ad_H\gamma-((\rmd\exp)_u v)H^{-1}$
reduces to $c=\gamma-v$.
Since $\gamma\in\frh$ and $v\in V'_{k+1}$,
its inverse is $\gamma=Pc$, $v=-c'$ there.
At fixed $u$, the map
\[
 \frh\oplus V'_{k+1}\lto V_{k+1},\quad
 (\gamma,v)\lmto\Ad_H\gamma-((\rmd\exp)_u v)H^{-1}
\]
depends continuously on $u$ in operator norm.
It therefore remains invertible for small $u$
by openness of the set of bounded isomorphisms.
We have $Qv=0$ since $v=Qu$ and $Q^2=0$.
The identity $Q\gamma=-[\gamma,\gamma]/2$ follows
by applying $Q$ to the definition of $\gamma$.
It implies $Q\gamma=0$.

Apply \eqref{eq:4:fin} with $a=H^{-1}$ to the remaining degree-zero fields.
Since $-(\pd_s H^{-1})H=H^{-1}\pd_s H$,
the spatial component acquires the additive term in \eqref{eq:5:nrm}.
The dual action on $\pi$ is represented by $\Ad_{H^{-1}}$
because the bilinear form is invariant.
Write $B$, $\Pi$ and $A_i$ for the transformed spatial component,
ghost momentum and coefficients of the point sources, respectively.
Denote the transformed bulk constraint by $U$.
At fixed $s$, $B\in V_{-k}$ and $\Pi,U\in V_{-k-1}$.
Conjugation on either dual space is defined by testing
against the opposite conjugation on $V_k$ or $V_{k+1}$, respectively.
Thus
\begin{align}\label{eq:5:nrm}
   B=\Ad_{H^{-1}}b+H^{-1}\pd_s H, \quad 
 \Pi=\Ad_{H^{-1}}\pi,\quad 
 A_i=\Ad_{H(z_i)^{-1}} I_i,\quad 
   U=\pd_s\lambda+T_\lambda B.
\end{align}
We write $A=(A_1,\ldots,A_n)$ and $\Delta A=\sum_i A_i\delta_{z_i}$.

In $\clX$, take the class $\ol{\Pi}$ modulo $\clD$ and omit $A_i$.
The variable $U$ is the bulk term of the Gauss law in this gauge,
namely $U=\Ad_{H^{-1}}G$.
More explicitly, the operators $D_E-C,\pd_s+b$
conjugate by $H^{-1}$ to $D_E-\kappa\lambda,\pd_s+B$,
and the negative of their commutator
in the order $(\pd_s+b,D_E-C)$ is $\kappa G$.

Differentiating \eqref{eq:5:nrm} now gives
\begin{align}\label{eq:5:nQ}
   QB=\pd_s\gamma-[\gamma,B], \quad 
 QA_i=-[\gamma,A_i],\quad
 Q\Pi=U+\Delta A-[\gamma,\Pi],\quad
 QU=-[\gamma,U].
\end{align}
On $\clX$, the third equation reads $Q\ol{\Pi}=\ol{U}-[\gamma,\ol{\Pi}]$.
In $\clF,\rclX$ and $\clX$, the equations for the remaining variables
are independent of $u,v$.
These two variables therefore form a contractible pair
in the sense of \cref{ss:5:par}.

%%%%%%%%%%%%%%%%%%%%%%%%%%%%%%%%%%%%%%%%
\subsection{Fixed orbits and unrestricted residues}
\label{ss:5:res}

After removing the pair $(u,v)$,
we split the equation for $Q\Pi$ in \eqref{eq:5:nQ} using $P$ and $1-P$.
The first component gives the residual constraint $\chi$.
The second determines the complementary part of $B$
on the section \eqref{eq:5:j}.
Write $B=p_0+B'$ and $\Pi=\pi_0+\Pi'$ using the splittings of $V_{-k}$
and $V_{-k-1}$, respectively.
The residual variables are
\begin{align*}
 \lambda,\quad p_0=PB,\quad A_i,\quad\gamma,\quad \pi_0=P\Pi.
\end{align*}
Here $\lambda$ is a loop in $U_\tau$
and $p_0,\gamma,\pi_0$ are loops in $\frh$.
Let $\clR$ denote the resulting space when each $A_i$ is a loop in $\clO_i$.
Allowing each $A_i$ to be an arbitrary loop in $\frg$ gives $\rclM$.
In either case, the differential induced by \eqref{eq:5:nQ} is
\begin{align}\label{eq:5:res}
\begin{split}
 &Q\lambda=Q\gamma=0,\quad Qp_0=\pd_s\gamma,\quad
  QA_i=-[\gamma,A_i],\\
 &Q\pi_0=\chi,\quad
 \chi=\pd_s\lambda+\mu,\quad \mu=P\Delta A.
\end{split}
\end{align}
The variable $\pi_0$ is an $\frh$-valued loop of degree $-1$.
Since $P_\frh J_i=P_\frh A_i$,
the expression $P\Delta A$ agrees with $\mu$ in \eqref{eq:1:map}.
We verify its moment map property in \cref{thm:5:act}.
The signs of $Qp_0$ and $QA_i$ in \eqref{eq:5:res} correspond
to the infinitesimal loop action with parameter $-\gamma$.
Write $p_{\clF}\colon\clF\to\clR$ and $p_+\colon\rclX\to\rclM$
for the maps that keep these variables.
To verify the last line of \eqref{eq:5:res},
use $P[\gamma,\Pi]=0$ and $PT_\lambda=0$.

\begin{prp}\label[prp]{thm:5:par}
\leavevmode
\begin{enumerate}[leftmargin=2em,itemsep=2pt]
\item
The projections $p_{\clF}$ and $p_+$ are quasi-isomorphisms.
\item
Their sections $j_{\clF}\colon\clR\to\clF$ and $j_+\colon\rclM\to\rclX$,
respectively, are given by
\begin{equation}\label{eq:5:j}
 C=\kappa\lambda,\quad c=\gamma,\quad I_i=A_i,\quad
 \pi=\pi_0,\quad b=p_0+h_\lambda\Delta A.
\end{equation}
For either pair $(p,j)=(p_{\clF},j_{\clF})$ or $(p_+,j_+)$,
we have $pj=\id$ and $jp\simeq\id$.
\end{enumerate}
\end{prp}

\begin{proof}
After removing the pair $(u,v)$, set $y=\Pi'$ and $w=Q\Pi'$.
Then $Qy=w$ and $Qw=0$.
The equation
\begin{align*}
 T_\lambda B'=w-(1-P)\Delta A+[\gamma,y]
\end{align*}
determines $B'\in V'_{-k}$ uniquely.
Indeed, the right side belongs to $V'_{-k-1}$
since $Py=Pw=0$ and $P[\gamma,y]=[\gamma,Py]=0$.
The inverse of $T_\lambda$ on this summand is $-h_\lambda$
by \eqref{eq:2:bnd} and \eqref{eq:2:h}.
The zero section for both pairs is \eqref{eq:5:j},
and \eqref{eq:5:hom} applies.
This proof works uniformly on all orbits, including singular ones.
It requires no independence of the components of $\mu$.
\end{proof}

%%%%%%%%%%%%%%%%%%%%%%%%%%%%%%%%%%%%%%%%
\subsection{Stationarity of the BFV charge
under variations of \texorpdfstring{$b'$ and $c'$}{the complementary variables}}
\label{ss:5:sta}

We can recover the section $j_{\clF}$ in \eqref{eq:5:j}
by requiring the first variation of the BFV charge \eqref{eq:4:chg}
to vanish for all variations of $b'$ and $c'$ alone.
Set $C=\kappa\lambda$ and $\pi=\pi_0$, so $C'=\pi'=0$.
Then $H=1$ in the local chart \eqref{eq:5:chr} and $I_i=A_i$.
The variation in $b'$ pairs $-T_\lambda c'$
with arbitrary elements of $V'_{-k}$ at each $s$.
Nondegeneracy of the pairing gives $T_\lambda c'=0$, hence $c'=0$.
The $c'$ variation then gives $(1-P)\clG=0$ since $[\pi_0,\gamma]=0$.
Indeed, variations of $c'$ range over $V'_{k+1}$,
so they detect precisely the component of $\clG$ in $V'_{-k-1}$.
Separating this condition from the Cartan average of $\clG$ gives
\begin{align}\label{eq:5:sta}
 T_\lambda b'=-(1-P)\Delta A,\quad
 P\clG=\pd_s\lambda+P\Delta A=\chi.
\end{align}

By \eqref{eq:2:h}, the first equation in \eqref{eq:5:sta}
determines $b'=h_\lambda\Delta A$ uniquely.
Adding the free component $Pb=p_0$ gives the field $b$ in \eqref{eq:5:j}.
The second equation leaves $\chi=0$ as the residual constraint.
Each source $A_i\delta_{z_i}$ comes from the coupling in \eqref{eq:4:srf}
and contributes $K_\lambda(z-z_i)A_i$ to $b'(z)$
away from the marked points, as in \cref{thm:2:src}.

On the section, the spatial potential and BFV charge become
\begin{align}\label{eq:5:plb}
 j_{\clF}^*\Theta_{\rsp}
 =-(p_0,\delta\lambda)_1+\sum_i\int_{S^1}\Theta_i\,\rmd s,\quad
 j_{\clF}^*\clQ=(\chi,\gamma)_1.
\end{align}
Only $Pb$ pairs with $\delta\lambda$.
The cubic term in \eqref{eq:4:chg} vanishes
because $c=\gamma$ takes values in the abelian Lie algebra $\frh$.
The ghost pairing restricts to that of $\gamma$ with $\pi_0$,
since both are constant on $E$ and its measure has mass one.
The residual variables therefore have canonical pairs $(\lambda,-p_0)$
and $(\gamma,\pi_0)$ together with the orbit brackets.
In particular, the minus sign in $(\lambda,-p_0)$
gives $\{\lambda_a(s),p_{0,b}(t)\}=-\delta_{ab}\delta(s-t)$.

Allowing each $A_i$ to range over all of $\frg^*\cong\frg$
gives the linear Lie--Poisson bracket,
whose restriction to each orbit is the orbit bracket in \eqref{eq:4:brk}.
In \cref{s:8}, we check directly that these are the transferred brackets.

%%%%%%%%%%%%%%%%%%%%%%%%%%%%%%%%%%%%%%%%%%%%%%%%%%%%%%%%%%%%%%%%%%%%%%%%%%%%%%%%
%%%%%%%%%%%%%%%%%%%%%%%%%%%%%%%%%%%%%%%%%%%%%%%%%%%%%%%%%%%%%%%%%%%%%%%%%%%%%%%%
\subsection{The residual gauge group and its moment map}
\label{ss:5:act}

We determine which gauge transformations preserve the slice $C=\kappa\lambda$
as $\lambda$ varies, and compute their moment map
using the symplectic potential in \eqref{eq:5:plb}.
With the convention of \cref{ss:4:brk}, a moment map pairs
with a Lie algebra element $\ep$ to give a function $F_\ep$
whose Hamiltonian vector field acts by $f\mto\{f,F_\ep\}$.
For loops, we identify smooth $\frh$-valued loops
with a subspace of the continuous dual of $C^\infty(S^1_s,\frh)$
by the integral pairing $(\cdot,\cdot)_1$ of \cref{ss:4:act}.

\begin{prp}\label[prp]{thm:5:act}
Assume $\lambda(s)\in U_\tau$ for every $s$.
\begin{enumerate}[leftmargin=2em,itemsep=2pt]
\item
Near the identity, the periodic gauge transformations
that carry $C=\kappa\lambda$ into the Cartan slice
are precisely the loops in $\mathbf H$ independent of the point of $E$.
They fix $\lambda$ and act on the residual fields by \eqref{eq:1:act}.
\item
The moment map for diagonal conjugation by $\mathbf H$
on $\prod_i\clO_i$ is $\mu$ in \eqref{eq:1:map}.
The moment map for the loop action
on $(\lambda,p_0,A)$ is $\chi$ in the same equation.
Both maps are equivariant.
\end{enumerate}
\end{prp}

\begin{proof}
\emph{Preservation of the slice.}
By \eqref{eq:4:gge}, an infinitesimal gauge parameter $X$
changes $C=\kappa\lambda$ by $\kappa T_\lambda X$.
Tangency to the slice requires this variation
to be constant on $E$ with values in $\frh$.
Since $PT_\lambda=0$, the variation must vanish.
By \eqref{eq:2:bnd}, this is equivalent to $X(s,z)=\ep(s)$
for some loop $\ep$ in $\frh$.

For the finite statement, fix $s$ and write a gauge transformation
near the identity uniquely as $a=\exp(u)\exp(\ep)$,
where $u\in V'_{k+1}$ and $\ep\in\frh$ are small.
Indeed, the derivative of this product map
at the origin is $(u,\ep)\mto u+\ep$,
an isomorphism by $V_{k+1}=V'_{k+1}\oplus\frh$.
The inverse function theorem in the Sobolev chart of \cref{ss:5:chr}
gives the factorization, smoothly in $s$.
The right factor fixes $\kappa\lambda$ by \eqref{eq:4:fin}.
If $C^a=\kappa\lambda'$ is on the slice, the pairs $(\lambda,u)$
and $(\lambda',0)$ therefore have the same image under \eqref{eq:5:chr}.
Local uniqueness gives $u=0$ and $\lambda'=\lambda$.

Conversely, every loop $g$
in $\mathbf H$ independent of $z$ fixes $C=\kappa\lambda$ since $D_Eg=0$.
In \eqref{eq:4:fin}, the orbit variable $I_i=A_i$ is conjugated by $g$,
and projecting the spatial coefficient gives
\[
 P b^g=P\Ad_g b-P((\pd_s g)g^{-1})
       =p_0-(\pd_s g)g^{-1}.
\]
Here $P\Ad_g=P$ and the logarithmic derivative
is a constant Cartan section on $E$.
Moreover, $h_\lambda$ commutes with $\Ad_g$
since $g$ is independent of $z$ and preserves the root decomposition.
Thus the complementary part $h_\lambda\Delta A$
in \eqref{eq:5:j} is sent to $h_\lambda\Delta(\Ad_g A)$.
This proves that the section is preserved and gives \eqref{eq:1:act}.

\emph{The orbit moment map.}
For $H\in\frh$, orthogonality of $P_\frh$
gives $\pair{\mu(A)}{H}=\sum_i\pair{A_i}{H}$.
For any $Y\in\frg$,
the finite-dimensional orbit bracket underlying \eqref{eq:4:brk} gives
\[
 \bigl\{\pair{A_i}{Y},\pair{\mu(A)}{H}\bigr\}_{\orb}
 =\pair{A_i}{[Y,H]}=\pair{[H,A_i]}{Y}.
\]
The linear functions $\pair{A_i}{Y}$ distinguish tangent vectors on each orbit.
Thus the Hamiltonian vector field
is the simultaneous infinitesimal conjugation $A_i\mto[H,A_i]$.

\emph{The loop moment map.}
For a smooth loop $\ep$ in $\frh$, we have
\begin{align}\label{eq:5:gen}
 F_\ep\ceq(\chi,\ep)_1
 =-(\lambda,\pd_s\ep)_1+\sum_i(A_i,\ep)_1.
\end{align}
Here $\ep$ is viewed as a gauge parameter independent of $z$.
The first term is $(\pd_s\lambda,\ep)_1$ integrated by parts on the circle,
and the second is $(\mu(A),\ep)_1$.
Using $\{p_{0,a}(s),\lambda_b(t)\}=\delta_{ab}\delta(s-t)$
and the orbit calculation pointwise gives
\begin{align}\label{eq:5:lop}
 \{\lambda,F_\ep\}=0,\quad
 \{p_0,F_\ep\}=-\pd_s\ep,\quad
 \{A_i,F_\ep\}=[\ep,A_i].
\end{align}
These are the derivatives of \eqref{eq:1:act}
at $g=\exp(t\ep)$ for $t=0$.
Finally, $\lambda$ and every $P_\frh A_i$ are invariant.
As both groups are abelian, invariance of $\mu$
and $\chi$ is precisely equivariance.
\end{proof}

The same calculation applies to unrestricted $A_i\in\frg$
with the Lie--Poisson bracket.
On the section \eqref{eq:5:j}, 
the original gauge generator $\clJ_\ep=(\clG,\ep)_4$
restricts to $(P\clG,\ep)_1=F_\ep$ by \eqref{eq:5:sta}.
The minus sign in the infinitesimal action with parameter $-\gamma$
in \eqref{eq:5:res} comes from placing the BFV charge
in the first slot of the bracket.

For a loop $g$ in $\mathbf H$, commutation with $g_\lambda(z_i)$
and \eqref{eq:1:res} give $J_i\mto\Ad_gJ_i$.
The shift in \eqref{eq:1:mom} is invariant,
so $p$ transforms in the same way as $p_0$.
By Cartan equivariance of $r$ in \eqref{eq:1:fel}, we obtain
\begin{equation}\label{eq:5:Lac}
 L\lmto\Ad_gL-(\pd_s g)g^{-1}.
\end{equation}

%%%%%%%%%%%%%%%%%%%%%%%%%%%%%%%%%%%%%%%%%%%%%%%%%%%%%%%%%%%%%%%%%%%%%%%%%%%%%%%%
\section{Meromorphic connections and the transferred maps}
\label{s:6}

We contract the complex $\clX$ of \cref{ss:5:dgl}
to a space $\clM$ of residual fields.
For fixed $\lambda$, the remaining degree-zero fields parametrize
meromorphic spatial connections on the cover satisfying \eqref{eq:1:dck},
with at most simple poles over the marked points.
Averaging the Cartan component of the curvature equation over $E$
gives the constraint \eqref{eq:6:cnd} on the residues.

%%%%%%%%%%%%%%%%%%%%%%%%%%%%%%%%%%%%%%%%
\subsection{Contraction of the complex modulo point sources}
\label{ss:6:spl}

Let $\clM$ be the space of tuples $(\lambda,p_0,A^\natural,\gamma)$.
As in \eqref{eq:5:res}, $\lambda$ is a loop in $U_\tau$
and $p_0,\gamma$ are loops in $\frh$.
The superscript in $A^\natural=(A_i^\natural)_{i=1}^n$ distinguishes
the coordinates on $\clM$ from the orbit variables $A_i$ on $\clR$.
Put $J_i^\natural\ceq e^{-S_i\ad\lambda}A_i^\natural$.
Since $e^{-S_i\ad\lambda}$ preserves the projection onto $\frh$,
we have $P\Delta A^\natural=\sum_i P_\frh J_i^\natural$.
The only constraint on the loop $A^\natural$ in $\frg^n$ is
\begin{equation}\label{eq:6:cnd}
 P\Delta A^\natural=-\pd_s\lambda.
\end{equation}
The differential on $\clM$ is obtained from \eqref{eq:5:res}
by replacing $A_i$ with $A_i^\natural$ and omitting $\pi_0$.
It preserves \eqref{eq:6:cnd} since $Q\lambda=0$
and $P_\frh[\gamma,A_i^\natural]=0$.
The constraint determines $P_\frh A_1^\natural$
as $-\pd_s\lambda-\sum_{i>1}P_\frh A_i^\natural$.

\begin{thm}\label{thm:6:tgt}
\leavevmode
\begin{enumerate}[leftmargin=2em,itemsep=2pt]
\item
A projection $p_{\clX}\colon\clX\to\clM$ is given by
\begin{equation}\label{eq:6:prj}
 (\lambda,p_0,A^\natural,\gamma)
       =(\lambda,PB,-\ell U,\gamma).
\end{equation}
It is a quasi-isomorphism.
\item
Its section $j_{\clX}\colon\clM\to\clX$ has $C=\kappa\lambda$,
$c=\gamma$, $\ol{\pi}=0$ and $b=p_0+h_\lambda\Delta A^\natural$.
\end{enumerate}
\end{thm}

\begin{proof}
For $A^\natural=-\ell U$, we have $P\Delta A^\natural=-PDU=-PU=-\pd_s\lambda$
by \eqref{eq:5:l} and \eqref{eq:5:nrm}.
Thus the projection takes values in $\clM$.
Since $\gamma$ is constant on $E$, the map $\ell$ commutes with $\ad\gamma$,
and \eqref{eq:5:nQ} gives $QA^\natural=-\ell QU=-[\gamma,A^\natural]$.
Conjugating a point source by $H^{-1}$ conjugates its coefficient
by $H(z_i)^{-1}$ at each $z_i$.
Thus $\Ad_{H^{-1}}$ induces an automorphism of $V_{-k-1}/\clD$,
and $\ol\Pi=\Ad_{H^{-1}}\ol\pi$ is independent of the lift of $\ol\pi$.
Use the decomposition $V_{-k-1}=\clD\oplus\ker\ell$
from the proof of \cref{thm:5:rsl} to represent $\ol{\Pi}$ by $y=(1-D)\Pi$.
Put $w=Qy=(1-D)U-[\gamma,y]$.
Both $y$ and $w$ belong to $\ker\ell$ since $\ell(1-D)=0$
and $\ell$ commutes with $\ad\gamma$.
Moreover, $\ker\ell\subset V'_{-k-1}$ by $P=PD$.
By \eqref{eq:6:prj}, the source component is $DU=-\Delta A^\natural$,
while $(1-D)U=w+[\gamma,y]$.
Solving first for $U$ and then for $B=p_0+B'$ gives
\begin{align}\label{eq:6:inv}
 U=-\Delta A^\natural+w+[\gamma,y],\quad
 B=p_0-h_\lambda(U-\pd_s\lambda).
\end{align}
Here $D=\Delta\ell$ extracts the point sources,
whereas $P$ takes the mean of the Cartan component.
Since $P(1-D)=0$, we have $PU=PDU=-P\Delta A^\natural=\pd_s\lambda$
by \eqref{eq:6:cnd}.
Thus $U-\pd_s\lambda$ belongs to $V'_{-k-1}$,
where $-h_\lambda$ inverts $T_\lambda\colon V'_{-k}\to V'_{-k-1}$.
Thus \eqref{eq:6:inv} recovers $U,B$
from the residual variables and the pair $(y,w)$.
Together with the coordinate formulas in \eqref{eq:5:chr},
this identifies $p_{\clX}$ with the projection that forgets $(u,v)$ and $(y,w)$.
Both pairs are contractible by \eqref{eq:5:hom}.
Setting them to zero gives the section $j_{\clX}$,
so $p_{\clX}j_{\clX}=\id_{\clM}$.
Applying \eqref{eq:5:hom}
to both pairs gives $j_{\clX}p_{\clX}\simeq\id_{\clX}$.
\end{proof}

%%%%%%%%%%%%%%%%%%%%%%%%%%%%%%%%%%%%%%%%
\subsection{Identification by residues}
\label{ss:6:mer}

Recall the kernel in \eqref{eq:3:r}
and the translation laws in \eqref{eq:3:per}.
We use the fixed lifts $z_i\in\bbC$ and allow arbitrary smooth loops
$A_i\colon S^1_s\to\frg$ as coefficients of the point sources $\Delta A$.
This includes both the orbit variables of $\clR$
and the constrained tuple $A^\natural$ of $\clM$.
In the holomorphic trivialization of the pullback of $\clP_\lambda$
to $\bbC$, the formulas \eqref{eq:1:res},
\eqref{eq:1:mom} and \eqref{eq:1:L} become
\begin{align}\label{eq:6:L}
 S_i=S(z_i),\quad 
 J_i=e^{-S_i\ad\lambda} A_i,\quad
 p=p_0-\sum_i S_iP_\frh A_i,\quad
 L_A(z)=p+\sum_i r(\lambda,z-z_i)J_i.
\end{align}
Since $r(\lambda,z)$ has residue $\id$ as an endomorphism at $z=0$,
the residue of $L_A(z)\,\rmd z$ at $z_i$ is $J_i$.
For a point of $\clM$, substituting $A^\natural$
for $A$ gives $L_{A^\natural}$ with residues $J_i^\natural$.

Conjugation by $g_\lambda(z_i)$ preserves each root space
and fixes $\frh$, so $P_\frh J_i=P_\frh A_i$.
Consequently, \eqref{eq:6:L} is inverted by $A_i=e^{S_i\ad\lambda}J_i$
and $p_0=p+\sum_i S_iP_\frh J_i$.

The trivialization \eqref{eq:1:frm} is periodic under $z\mto z+1$,
whereas $g_\lambda(z+\tau)=a\,g_\lambda(z)$
with $a(s)\ceq\exp(-\kappa\lambda(s))$.
Consequently, $\pd_s+M$ descends
to the family of bundles $\clP_{\lambda(s)}$ over $E$
precisely when $M(z+\tau)=\Ad_a M(z)-(\pd_s a)a^{-1}$ and $M(z+1)=M(z)$.
Substituting $(\pd_s a)a^{-1}=-\kappa\pd_s\lambda$
gives the two identities in \eqref{eq:6:dck} below.

For $\frg=\fsl_N$, Levin, Olshanetsky and Zotov
\cite[Section~6.1, (6.4)--(6.5)]{LOZH}
give the elliptic Gaudin Lax matrix and the constraint
obtained from the diagonal part of the moment map equation.
In our normalization, the corresponding formulas are \eqref{eq:6:L}
and \eqref{eq:6:cnd}.
The following proposition also proves uniqueness for fixed residue data
and $p_0$ for any simple $\frg$.

\begin{prp}\label[prp]{thm:6:mer}
\leavevmode
\begin{enumerate}[leftmargin=2em,itemsep=2pt]
\item
Fix a smooth loop $\lambda\colon S^1_s\to U_\tau$.
The assignment
\[
 (p_0,A^\natural)\lmto M=L_{A^\natural},
\]
where $L_{A^\natural}$ is defined by \eqref{eq:6:L} with $A=A^\natural$,
gives a bijection between the pairs of smooth loops
$p_0\colon S^1_s\to\frh$ and $A^\natural\colon S^1_s\to\frg^n$
satisfying \eqref{eq:6:cnd} and the $\frg$-valued meromorphic functions
$M(z)$ on $\bbC$ depending smoothly on $s$,
with at most simple poles over the marked points and satisfying
\begin{align}\label{eq:6:dck}
 M(z+1)=M(z),\quad
 M(z+\tau)=\Ad_{\exp(-\kappa\lambda)} M(z)+\kappa\pd_s\lambda.
\end{align}
\item
The differential acts on $M$ by $QM=\pd_s\gamma-[\gamma,M]$.
\end{enumerate}
\end{prp}

\begin{proof}
For arbitrary $A$, the additive term in the second translation
of $L_A$ is $-\kappa P\Delta A$ by \eqref{eq:3:per}.
Thus \eqref{eq:6:cnd} is sufficient.

Conversely, let $\Res_{z_i}$ denote the residue at the chosen lift,
that is, the coefficient of $(z-z_i)^{-1}\rmd z$.
Set $J_i^\natural\ceq\Res_{z_i} M(z)\,\rmd z$
and recover $A_i^\natural=e^{S_i\ad\lambda}J_i^\natural$ by \eqref{eq:6:L}.
Integrating $P_\frh M(z)\,\rmd z$
around a positively oriented period parallelogram
gives $\kappa\sum_iP_\frh J_i^\natural=-\kappa\pd_s\lambda$
by \eqref{eq:6:dck}, which proves \eqref{eq:6:cnd}.
The projections $P_\frh J_i^\natural$ are independent of the lifts
because $\Ad_{\exp(-\kappa\lambda)}$ acts trivially on $\frh$.

Subtract $\sum_i r(\lambda,z-z_i)J_i^\natural$ from $M(z)$.
The $\frh$-component of the difference is entire
and doubly periodic, hence constant.
Its $\frg_\alpha$-component is entire and is multiplied by $1$
and $e^{-\kappa\alpha(\lambda)}$ under translation by $1$
and $\tau$, respectively.
Its Fourier coefficients vanish since $\alpha(\lambda)\notin\bbZ+\tau\bbZ$.
The constant difference is therefore a unique $p\in\frh$.
The inverse of the parametrization in \eqref{eq:6:L} is completed
by $p_0=p+\sum_i S_iP_\frh J_i^\natural$.
The residue condition \eqref{eq:6:cnd} is preserved by Cartan conjugation.
By \eqref{eq:5:res}, $Q$ acts on $(\lambda,p_0,A^\natural)$
by the infinitesimal transformation \eqref{eq:5:lop}
with parameter $-\gamma$.
Differentiating \eqref{eq:5:Lac}
in this direction gives $QM=\pd_s\gamma-[\gamma,M]$.
\end{proof}

%%%%%%%%%%%%%%%%%%%%
\subsubsection*{The kernel in holomorphic coordinates}

We derive \eqref{eq:1:src} and the shift in \eqref{eq:1:mom}.
Fix $s\in S^1_s$ and write $g=g_{\lambda(s)}$ as in \eqref{eq:1:frm}.
For $z\in\bbC$ with $z-z_i\notin\Lambda_\tau$, put $u=z-z_i$.
View $K_\lambda(u)$ as a map from the adjoint fiber at $z_i$
to the adjoint fiber at $z$, using smooth coordinates in both fibers.
To write this map in holomorphic coordinates,
we first convert the argument back by $\Ad_{g(z_i)}^{-1}$
and then transform the value by $\Ad_{g(z)}$.
Since $K_\lambda(u)$ commutes with $\ad\lambda$
and $g(z)g(z_i)^{-1}=\exp(-S(u)\lambda)$, we obtain
\begin{align}\label{eq:6:fib}
 \Ad_{g(z)} K_\lambda(u)\Ad_{g(z_i)}^{-1}
 =e^{-S(u)\ad\lambda}K_\lambda(u)
 =r(\lambda,u)+S(u)P_\frh.
\end{align}
The second equality uses \eqref{eq:3:r} and the identification of $\oh$
with $P_\frh$ in \cref{ss:1:spc}.
Applying \eqref{eq:6:fib} to $J_i=\Ad_{g(z_i)}A_i$
proves \eqref{eq:1:src} since $P_\frh J_i=P_\frh A_i$.

Away from the marked points,
the spatial coefficient of the section \eqref{eq:5:j}
is $p_0+\sum_iK_\lambda(z-z_i)A_i$.
The Cartan terms contributed by \eqref{eq:6:fib} sum
to $S(z)P\Delta A-\sum_i S_iP_\frh A_i$.
The second term combines with $p_0$ to give $p$.
Applying the local formula \eqref{eq:4:fin}
on the cover gives $-(\pd_s g)g^{-1}=S(z)\pd_s\lambda$,
so the full change of the spatial connection on the cover is
\begin{equation}\label{eq:6:frm}
 \Ad_g(p_0+h_\lambda\Delta A)-(\pd_s g)g^{-1}
 =L_A+S(\pd_s\lambda+P\Delta A).
\end{equation}

If $A=A^\natural$, the term $S(\pd_s\lambda+P\Delta A)$
in \eqref{eq:6:frm} vanishes by \eqref{eq:6:cnd}.
Conversely, a simple pole contributes a point mass
under the Dolbeault differential.
This justifies the use of the quotient in \eqref{eq:5:frm}.
We needed no point evaluation of a general distribution $b$
to construct the projection.

%%%%%%%%%%%%%%%%%%%%
\subsubsection*{Dependence on the lifts of the marked points}

The decomposition of $L_A$ in \eqref{eq:6:L} uses chosen lifts.
To compare two choices, keep $A_i,p_0$ fixed in the smooth trivialization.
Translation of $z_i$ by $1$ has no effect.
Replacing $z_i$ by $z_i+\tau$ changes $S_i$ to $S_i+\kappa$, so
\[
 J_i\lmto e^{-\kappa\ad\lambda}J_i,\quad
 p\lmto p-\kappa P_\frh A_i.
\]
By \eqref{eq:3:per} and Cartan equivariance,
\[
 r(\lambda,z-z_i-\tau)e^{-\kappa\ad\lambda}J_i
 =r(\lambda,z-z_i)J_i+\kappa P_\frh A_i.
\]
The extra summand cancels the change in $p$.
Thus $L_A$ at a fixed evaluation point $z$ is independent of the lifts used
to express the source terms.
Translating $z$ itself is a different operation,
governed for $A=A^\natural$ by \eqref{eq:6:dck}.

%%%%%%%%%%%%%%%%%%%%%%%%%%%%%%%%%%%%%%%%
\subsection{Homotopy transfer for the fixed orbit theory}
\label{ss:6:ftr}

We now compare the two explicit sections with the maps computed by transfer.
This comparison is necessary because a nonlinear coordinate change
can alter the higher Taylor components of an inclusion.
We use differences from the chosen solution as coordinates
for the bulk fields and use the same local coordinates
on each orbit in the residual and ambient spaces.

Let $d_1$ denote the linear part of the differential
on functions in centered coordinates.
Linearize the pair decomposition of \cref{thm:5:par}
at a solution in the image of $j_{\clF}$.
Write $T_*\clF$ and $T_*\clR$ for the tangent spaces
at the chosen solution and its projection, respectively.
The derivatives of $p_{\clF}$ and $j_{\clF}$ are $P_1\colon T_*\clF\to T_*\clR$
and $i_1\colon T_*\clR\to T_*\clF$.
Write $P_1^*$ and $i_1^*$ for pullback along these linear maps.
For a field space $Y$, let $\clL^j(Y)$ denote the linear functions
of cochain degree $j$ on $T_*Y$ in our algebra of observables.
Then $P_1^*$ maps $\clL^j(\clR)$ to $\clL^j(\clF)$
and $i_1^*$ acts in the reverse direction.
On the linearized pairs, the homotopy $k_1\colon\clL^j(\clF)\to\clL^{j-1}(\clF)$
of \eqref{eq:5:obs} satisfies
\begin{equation}\label{eq:6:sdr}
 d_1 k_1+k_1d_1=1-P_1^* i_1^*.
\end{equation}
The sign in \eqref{eq:6:sdr}
is opposite to that of the homotopy on fields in \cref{ss:2:sdr}.
On functions, the composite $P_1^* i_1^*$ first restricts to the section
and then pulls back along the projection.
For each pair $Qy=w$, the homotopy on linear functions sends $\delta w$
to $\delta y$ and $\delta y$ to zero.
It vanishes on the linear residual coordinates.
Here $\delta$ denotes the linear part of a coordinate
in the expansion at the chosen solution.

The recursion for the formal inclusion $J\colon\clR\to\clF$ obtained
by homotopy transfer with the sign convention of \eqref{eq:6:sdr} reads
\begin{equation}\label{eq:6:rec}
 J^*l=i_1^*l-J^*(Q-d_1)k_1 l
\end{equation}
for each centered linear function $l$ on the ambient fields.
For example, write $Q_{[2]}$
for the homogeneous quadratic part of $Q$ on linear functions.
The linear term of $J^*l$ is $i_1^*l$
and its quadratic term is $-i_1^*Q_{[2]}k_1l$.

Iterating \eqref{eq:6:rec} gives a sum over rooted trees.
Each leaf contributes $i_1$.
At each internal vertex,
we apply a nonlinear Taylor coefficient of $Q$ to the incoming branches,
followed by the homotopy with the minus sign in \eqref{eq:6:rec}.
Polarizing reproduces the symmetrized tree expansion
of \cite[(2.31)--(2.33)]{BSV},
allowing vertices of higher valence in orbit coordinates.
As $Q-d_1$ starts in degree two on generators,
this determines the map recursively in the number of inputs.

\begin{prp}\label[prp]{thm:6:ftr}
Write $\lambda_*$ for the value of $\lambda$
at the chosen solution and put $h_*\ceq h_{\lambda_*}$.
\begin{enumerate}[leftmargin=2em,itemsep=2pt]
\item
The solution of \eqref{eq:6:rec} is $j_{\clF}$.
\item
We interpret the following identities as equalities of linear functionals
by pairing each coordinate with an element of its dual space.
The two occurrences of $h_*$ act, respectively, from $V'_k$ to $V'_{k+1}$
and from $V'_{-k-1}$ to $V'_{-k}$ by \eqref{eq:2:bnd}.
The only nonzero components of $k_1$ on the original linear coordinates are
\begin{align}\label{eq:6:lin}
 k_1\delta c'=\kappa^{-1}h_*\delta C', \quad
 k_1\delta b'=-h_*\delta\pi'.
\end{align}
\end{enumerate}
The same conclusions hold for $j_+$ with unrestricted residues.
\end{prp}

\begin{proof}
For the first pair, we have $\delta u=-\kappa^{-1}h_*\delta C'$
and $\delta v=-\delta c'$.
For the second pair $y=\Pi'$ and $w=Qy$, we have $\delta y=\delta\pi'$
since $\pi=0$ at the base point.
To first order, the variations $\delta A_i$ and $\delta B$ differ
from $\delta I_i$ and $\delta b$, respectively, by terms linear in $\delta u$.
The homotopy $k_1$ vanishes on $\delta u$, $\delta A_i$,
$\delta\lambda$ and $\delta p_0$.
Consequently, only $T_{\lambda_*}\delta b'$
in $\delta w$ contributes to $k_1\delta w=\delta\pi'$.
Applying the inverse $-h_*\colon V'_{-k-1}\to V'_{-k}$ of $T_{\lambda_*}$
gives the second formula in \eqref{eq:6:lin}.

On linear functions, the image of $k_1$
consists of linear functionals of the variations $\delta u$ and $\delta y$.
They vanish on the entire section because $C'=\pi'=0$.
In centered coordinates, we also have $P_1j_{\clF}=1$.
Indeed, the projection on $C'=\pi'=0$
reads off exactly $PC/\kappa,Pb,I_i,Pc,P\pi$, independently of $b',c'$.
Its linearization has this same restriction.
Apply $j_{\clF}^*$ to \eqref{eq:6:sdr} on $l$
and use $j_{\clF}^*Q=Q_{\clR}j_{\clF}^*$,
where $Q_{\clR}$ denotes \eqref{eq:5:res}.
This gives \eqref{eq:6:rec}.
The transferred differential
on each residual coordinate $x$ is $j_{\clF}^* Q P_1^*x=Q_{\clR}x$.
The proof uses no orbit constraint, so it applies to $j_+$ as well.
\end{proof}

For example, put $\lambda=\lambda_*+A_{\frh}$
with $A_{\frh}\colon S^1\to\frh$ a smooth loop.
By \eqref{eq:2:ser}, the spatial component expands as
\begin{equation}\label{eq:6:ser}
 j_{\clF}^*b=p_0+\sum_{m\ge0}(-1)^m
 h_*\bigl((\ad A_{\frh})h_*\bigr)^m\Delta A.
\end{equation}
The expansion is pointwise in $s$ and converges
in a fixed Sobolev norm on $E$ for small $A_{\frh}$.

%%%%%%%%%%%%%%%%%%%%%%%%%%%%%%%%%%%%%%%%
\subsection{Homotopy transfer for meromorphic connections}
\label{ss:6:tre}

The projection $p_{\clX}$ reads off the residue data $A^\natural$
by \eqref{eq:6:prj}.
The section $j_{\clX}$ satisfies $p_{\clX}j_{\clX}=\id$.
Homotopy transfer instead normalizes the inclusion
using the derivative of $p_{\clX}$ at the base point.
The two normalizations can differ
because $p_{\clX}$ is nonlinear in the original bulk coordinates.
To compare the two coordinate systems on $\clM$, choose a base point
in the image of $j_{\clX}$ with vanishing ghost and ghost momentum.
Use differences from the base point on $\clX$ and from its projection on $\clM$.
The latter differences obey the linear constraint \eqref{eq:6:cnd}.

\begin{prp}\label[prp]{thm:6:tre}
At the corresponding base points,
write $P_1\colon T_*\clX\to T_*\clM$ and $i_1\colon T_*\clM\to T_*\clX$
for the derivatives of $p_{\clX}$ and $j_{\clX}$, respectively.
In the centered coordinates above,
define $\Theta\colon\clM\to\clM$ by $\Theta\ceq P_1j_{\clX}$.
More explicitly, if $m_*$ is the base point of $\clM$, this means
\[
 \Theta(m)=m_*+P_1\bigl(j_{\clX}(m)-j_{\clX}(m_*)\bigr).
\]
The difference belongs to $T_*\clX$ in the affine bulk coordinates.
Let $J_{\tree}\colon\clM\to\clX$ denote the inclusion
obtained by the rooted tree expansion
for the linearized contraction of \cref{thm:6:tgt}.

\begin{enumerate}[leftmargin=2em,itemsep=2pt]
\item
The map $\Theta$ is a formal change of coordinates on $\clM$
with identity linear term.
It fixes $\lambda,p_0,\gamma$ and acts on $A^\natural$ by \eqref{eq:6:tht}.
The map from $\clR$ to $\clM$ that produces $A^\natural$
from $A$ is computed separately in \cref{thm:7:map}.
In the new coordinates, the transferred inclusion and projection are
\begin{equation}\label{eq:6:tpr}
 J_{\tree}=j_{\clX}\Theta^{-1},\quad
 P_{\tree}=\Theta p_{\clX}.
\end{equation}
They satisfy $P_{\tree}J_{\tree}=\id_{\clM}$
and $J_{\tree}P_{\tree}\simeq\id_{\clX}$.
\item
Let $Q_{\clM}$ denote the differential on $\clM$.
The transferred differential $Q_{\mathrm{tr}}$ is determined
by $\Theta^*Q_{\mathrm{tr}}=Q_{\clM}\Theta^*$.
\end{enumerate}
\end{prp}

\begin{proof}
Differentiating $p_{\clX}j_{\clX}=\id$ gives $P_1i_1=\id$.
This is the linear term of $\Theta$, so $\Theta$ is formally invertible.
On the section $j_{\clX}$, we have $u=0$
and $B=b=p_0+h_\lambda\Delta A^\natural$ by \cref{thm:6:tgt}.
Let $\lambda_*,B_*$ denote the values at the base point
and put $\delta B\ceq B-B_*$, including all orders in the deviations.
On this section, the projection
reads off $\lambda,p_0,\gamma$ linearly as $PC/\kappa,Pb,Pc$.
In the original, uncentered variables, the remaining component of $\Theta$ is
\begin{equation}\label{eq:6:tht}
 A^\natural\mto A^\natural-\ell[\lambda-\lambda_*,\delta B].
\end{equation}

In the ambient variables $\lambda,B$, the only term beyond first order
in $U=\pd_s\lambda+T_\lambda B$ is $-[\lambda-\lambda_*,\delta B]$.
Replacing $U$ by its affine linearization therefore adds
$[\lambda-\lambda_*,\delta B]$ to $U$.
Applying $-\ell$ gives the minus sign in \eqref{eq:6:tht}.
Since $\lambda-\lambda_*\in\frh$, this bracket has zero $\frh$-component,
and pairing with the functions $\psi_i$ defining $\ell$ preserves this property.
Thus $\Theta$ leaves each $P_\frh A_i^\natural$ unchanged
and preserves \eqref{eq:6:cnd}.

On $\clL^j(\clX)$ in the notation of \cref{ss:6:ftr},
write $d_1$ for the linear part of $Q$
and $k_1\colon\clL^j(\clX)\to\clL^{j-1}(\clX)$ for the linearized pair homotopy.
They satisfy $d_1 k_1+k_1 d_1=1-P_1^*i_1^*$.
The homotopy $k_1$ sends linear functions to linear functionals of $\delta u$
and $\delta y$, where $y=(1-D)\Pi$.
The former variation depends only on $C'$ and the latter only on $\ol{\pi}$
because $\ol{\pi}=0$ at the base point.
Both $C'$ and $\ol{\pi}$ vanish on $j_{\clX}(\clM)$.
Consequently, $J\ceq j_{\clX}\Theta^{-1}$ satisfies $J^*k_1=0$
on linear functions, and $P_1J=\Theta\Theta^{-1}=\id$.

Let $Q_{\mathrm{tr}}$ be the pushforward of $Q_{\clM}$ by $\Theta$.
Since $j_{\clX}$ intertwines the differentials, $J^*Q=Q_{\mathrm{tr}}J^*$.
Apply $J^*$ to the homotopy identity
on an affine coordinate $l$ centered at the base point.
This gives
\begin{equation}\label{eq:6:tre}
 J^*l=i_1^*l-J^*(Q-d_1)k_1 l.
\end{equation}
The second term starts in order two.
Iteration uniquely determines the rooted tree expansion,
with the sign of the homotopy adjusted to \cite[(2.31)--(2.33)]{BSV}.
The transferred differential on a residual linear coordinate $x$
is $J^*Q P_1^*x$, which is precisely the pushforward differential.
Finally, $J=J_{\tree}$ by the uniqueness of the recursion.
Since $p_{\clX}j_{\clX}=\id$, composing in the two orders gives
\[
 P_{\tree}J=\Theta(p_{\clX}j_{\clX})\Theta^{-1}=\id,\quad
 JP_{\tree}=j_{\clX}p_{\clX}.
\]
The second composite sets $(u,v)$ and $(y,w)$ to zero.
Applying \eqref{eq:5:hom} to both pairs deforms this composite
to the identity while fixing the image of $J$ pointwise.
\end{proof}

On the fixed-orbit side, $P_1j_{\clF}=\id$
by the proof of \cref{thm:6:ftr}, so the source coordinates do not change.
On the meromorphic side, \eqref{eq:6:tpr}
gives $P_{\tree} f j_{\clF}=\Theta\Lambda$ at fixed time.
Applying $\Theta^{-1}$ returns the residue data used in \eqref{eq:6:L}.
This change of coordinates on $\clM$ is separate from the correction
$A_1\mto A_1-\chi$ of the first source coefficient in \eqref{eq:7:cor}.

%%%%%%%%%%%%%%%%%%%%%%%%%%%%%%%%%%%%%%%%%%%%%%%%%%%%%%%%%%%%%%%%%%%%%%%%%%%%%%%%
%%%%%%%%%%%%%%%%%%%%%%%%%%%%%%%%%%%%%%%%%%%%%%%%%%%%%%%%%%%%%%%%%%%%%%%%%%%%%%%%
\section{The Lax connection on spacetime}
\label{s:7}

The spatial composite $p_{\clX} f j_{\clF}\colon\clR\to\clM$
must turn the orbit variables $A_i$
into coefficients satisfying \eqref{eq:6:cnd}.
We compute this correction at fixed time
and then extend the maps to differential forms on $\clT$
to obtain the spacetime diagram \eqref{eq:1:sqr}.

\begin{thm}\label{thm:7:map}
\leavevmode
\begin{enumerate}[leftmargin=2em,itemsep=2pt]
\item
At fixed time, the composite $p_{\clX} f j_{\clF}\colon\clR\to\clM$
keeps $\lambda,p_0,\gamma$, drops $\pi_0$ and sends
\begin{equation}\label{eq:7:cor}
 A_i\lmto A_i^\natural=A_i-\delta_{i1}\chi.
\end{equation}
Its meromorphic component is \eqref{eq:1:ans} with $L=L_A$.
\item
The maps $f j_{\clF},j_{\clX}\Lambda\colon\clR\to\clX$ are homotopic.
\item
All these maps and identities extend to spacetime.
\end{enumerate}
\end{thm}

\begin{proof}
On the section $j_{\clF}$ of \eqref{eq:5:j},
the bulk term $U$ of \eqref{eq:5:nrm} is
\begin{align*}
 U=\pd_s\lambda+T_\lambda h_\lambda\Delta A
  =\chi-\Delta A.
\end{align*}
In the splitting $V_{-k-1}=\clD\oplus\ker\ell$,
the source component of $U$ is $DU=\Delta(\ell\chi-A)$ since $\ell\Delta=\id$.
Thus \eqref{eq:6:prj} gives $A^\natural=A-\ell\chi$.
The normalization $\int_E\psi_i\,\rmd^2z=\delta_{i1}$
gives $(\ell\chi)_i=\delta_{i1}\chi$, proving \eqref{eq:7:cor}.
Substituting \eqref{eq:7:cor} into \eqref{eq:6:L}
gives $J_i^\natural=J_i-\delta_{i1}\chi$ and leaves $p$ fixed since $S_1=0$.
The Cartan part of \eqref{eq:1:fel} gives $r(\lambda,z)\chi=\rho(z)\chi$,
proving \eqref{eq:1:ans}.

To prove the homotopy assertion, compose $f j_{\clF}$ with the homotopy
from $j_{\clX}p_{\clX}$ to $\id$ of \cref{thm:6:tgt}.
The endpoints are $j_{\clX}\Lambda$ and $f j_{\clF}$.
Recall from the proof of \cref{thm:6:tgt}
that the second contractible pair on $\clX$ is $y=(1-D)\Pi$, $w=Qy$.
Along $f j_{\clF}$, we have $(u,v)=(0,0)$ and $(y,w)=((1-D)\pi_0,(1-D)\chi)$.
Here $[\gamma,(1-D)\pi_0]=0$ because both entries are Cartan-valued.
The homotopy \eqref{eq:5:hom} contracts this pair to zero.

For the extension in time, let $\Omega^\bullet(\clT)$
be the algebra of differential forms on the time interval,
graded by form degree, with exterior derivative $\rmd_t$.
For a spatial coordinate function $X$ of degree $d$,
a \emph{time superfield} is a form on $\clT$ of total degree $d$
written as $\boldsymbol X=X^{(0)}+\rmd t\,X^{(1)}$.
The superscripts indicate the form degree on $\clT$.
The coefficients have field degrees $\deg X^{(0)}=d$ and $\deg X^{(1)}=d-1$.
We place time forms on the left.
Moving $\rmd t$ past a homogeneous coefficient of degree $d$
gives the sign $(-1)^d$.
The differential $Q_{\clT}$
on functions of the component fields raises field degree by one.
We extend it to time forms by the rule $Q_{\clT}(\rmd t\,F)=-\rmd t\,Q_{\clT}F$.

Write $\boldsymbol X$ collectively for the time superfields.
We determine $Q_{\clT}$ on their components
by requiring that every function $F$ of the spatial fields
and their spatial derivatives satisfy
\begin{equation}\label{eq:7:tim}
 (\rmd_t+Q_{\clT})F(\boldsymbol X)=(QF)(\boldsymbol X).
\end{equation}
For $(QX)(\boldsymbol X)=F_0+\rmd t\,F_1$,
this means $Q_{\clT} X^{(0)}=F_0$ and $Q_{\clT} X^{(1)}=\pd_t X^{(0)}-F_1$.
The graded chain rule implies $Q_{\clT}^2=0$
and extends every map above since none has explicit time dependence.

At a time-independent background, the recursion \eqref{eq:6:tre} extends
by multiplication of time forms at vertices
and the sign $(-1)^{|\omega|}$ on $\omega\otimes k_1$ for each homotopy,
where $|\omega|$ is the degree of the time form $\omega$.
The extended homotopy anticommutes with the time differential.
The pair contractions persist by extension with the tensor product sign,
or by applying \eqref{eq:5:hom} with a separate parameter.
Take $\clF_X,\clF_\Sigma,\clX_X,\clM_\Sigma$
to be the time extensions of $\clF,\clR,\clX,\clM$ respectively.
For example, the extension $\clF_\Sigma\to\clF_X$ of $j_{\clF}$
sends a residual superfield $\boldsymbol X$ to $j_{\clF}(\boldsymbol X)$.
The coefficient of $\rmd t$ is obtained by applying the derivative of $j_{\clF}$
at $X^{(0)}$ to $X^{(1)}$, with time forms placed on the left.
In particular, applying \eqref{eq:7:tim} to $\Theta$
and $\Theta^{-1}$ gives inverse changes of coordinates on time superfields.
We use the same symbols for these extensions in \cref{thm:1:B}.
Evaluation at a time, discarding $\rmd t$, recovers the spatial composite.
\end{proof}

%%%%%%%%%%%%%%%%%%%%%%%%%%%%%%%%%%%%%%%%
\subsection{Comparison with the equations of motion}
\label{ss:7:mot}

To compare \eqref{eq:7:tim} with the Euler--Lagrange equations
of \eqref{eq:4:act}, set all component fields of nonzero degree to zero.
The superfields of $C,b,I_i$ then have just their ordinary components.
The ghost gives $\boldsymbol c=-\rmd t\,a_t$,
and both components of the ghost momentum vanish.

At a zero of $Q_{\clT}$, the time-one-form component of \eqref{eq:7:tim}
for the degree-zero fields and the scalar component for $\pi$ give
\begin{align*}%\label{eq:7:mot}
 \pd_t C  =D_Ea_t+[a_t,C],\quad
 \pd_t b  =-\pd_s a_t+[a_t,b],\quad
 \pd_t I_i=[a_t(z_i),I_i],\quad
      \clG=0.
\end{align*}
The first three equations are Hamilton's equations
for $\clJ_{a_t}$ by \eqref{eq:4:gge}.
The equation $\clG=0$ comes from varying the multiplier $a_t$
in \eqref{eq:4:act}.
Thus the time extension recovers the full system of equations,
including the cylinder variables.
On the section \eqref{eq:5:j},
the temporal multiplier is a constant Cartan section in the spectral variable.

%%%%%%%%%%%%%%%%%%%%%%%%%%%%%%%%%%%%%%%%
\subsection{The Lax connection on the cover}
\label{ss:7:cov}

Let $\boldsymbol\gamma$ and $\boldsymbol M$ be the time superfields
associated with the residual ghost $\gamma$
and the meromorphic coefficient $M$ of \cref{thm:6:mer}, respectively.
For a differential $d$, the Maurer--Cartan equation
for an element $F$ of total degree one is $dF+[F,F]/2=0$.
On the cover away from poles,
the element $\boldsymbol\gamma+\rmd s\,\boldsymbol M$ satisfies
the Maurer--Cartan equation for $\dsp+\rmd_t+Q_{\clT}$.
This follows from meromorphicity, $Q\gamma=0$ and \cref{thm:6:mer}.

In terms of degree-zero solutions, write $\boldsymbol\gamma=-\rmd t\,a_{\frh}$,
where $a_{\frh}\colon\clT\times S^1_s\to\frh$ is the temporal gauge field.
Then
\begin{equation}\label{eq:7:zer}
 [\pd_t-a_{\frh},\pd_s+M]=0,\quad \pd_t\lambda=0.
\end{equation}
On the fixed-orbit side of \eqref{eq:1:sqr},
the equation for $\pi_0$ imposes $\chi=0$ on such solutions.
Then $A^\natural=A$ by \eqref{eq:7:cor}, so $M=L$.
Moreover, $-(\pd_t g_\lambda)g_\lambda^{-1}=S(z)\pd_t\lambda=0$
by \eqref{eq:7:zer}.
The temporal coefficient $-a_{\frh}$ is unchanged
because it commutes with $g_\lambda$.
With the marked points fixed, the first equation in \eqref{eq:7:zer} says
that time evolution is an infinitesimal gauge transformation
with parameter $a_{\frh}$.
Thus the Hamiltonian in \eqref{eq:4:act}
generates only gauge transformations on these solutions.

%%%%%%%%%%%%%%%%%%%%%%%%%%%%%%%%%%%%%%%%
\subsection{Dependence on the projection}
\label{ss:7:wgt}

The correction in \eqref{eq:7:cor} singles out the first marked point
because the test functions $\psi_i$ in \eqref{eq:5:l}
have integrals $\delta_{i1}$.
To distribute the correction among the marked points, choose
$w_1,\ldots,w_n\in\bbC$ with $\sum_iw_i=1$.
Let $\psi$ be a smooth function of integral one on $E$
supported away from the marked points.
Replacing $\psi_i$ by $\psi_i+(w_i-\delta_{i1})\psi$
changes its integral to $w_i$ without changing its values at the marked points.
The added terms sum to zero.
The resulting map $\clR\to\clM$ keeps $\lambda,p_0,\gamma$,
drops $\pi_0$ and sends $A_i$ to $A_i-w_i\chi$.
Its image satisfies \eqref{eq:6:cnd} because $\sum_i w_i=1$.
For $w\ceq(w_1,\ldots,w_n)$, the same calculation gives
the corrected Lax matrix $L^{(w)}$ with scalar correction factor $F_w$ given by
\begin{align}\label{eq:7:wgt}
 L^{(w)}(z)=L(z)-F_w(z)\chi,\quad
     F_w(z)=\sum_iw_i\bigl(\rho(z-z_i)-S_i\bigr).
\end{align}
Indeed, $\chi\in\frh$ is fixed by every $\Ad_{g_\lambda(z_i)}$.
Thus, replacing $A_i$ by $A_i-w_i\chi$ sends $J_i$ to $J_i-w_i\chi$
and $p$ to $p+\sum_i w_i S_i\chi$ by \eqref{eq:1:mom}.
The first change contributes $-\sum_i w_i\rho(z-z_i)\chi$
to the Lax matrix by \eqref{eq:1:fel}, giving \eqref{eq:7:wgt}.
For two choices of weights $w,w'$, the additive periods cancel
because $\sum_i(w_i-w'_i)=0$.
Thus $F_w-F_{w'}$ is periodic
and $L^{(w)}-L^{(w')}=Q\bigl((F_{w'}-F_w)\pi_0\bigr)$ by \eqref{eq:5:res}.

We now lift this equality modulo $Q$-exact terms to a homotopy
between the maps $\clR\to\clM$ associated with $w$ and $w'$.
To see this, take a smooth path of weights $w(t)$,
where $t\in[0,1]$ now denotes the homotopy parameter
and $\dot w_i(t)\ceq\pd_t w_i(t)$.
Replace $A_i$ by
\begin{align*}
 A_i-w_i(t)\chi-\rmd t\,\dot w_i(t)\pi_0.
\end{align*}
This satisfies \eqref{eq:6:cnd}
and intertwines $Q$ with $Q+\rmd_t$ by $Q\pi_0=\chi$.

No choice of weights can preserve all the residues when $\chi\ne0$.
Indeed, by \cref{thm:6:mer}, a meromorphic connection with these simple poles
and residues $J_i$ must satisfy $\pd_s\lambda+\sum_iP_\frh J_i=0$
if it obeys \eqref{eq:6:dck}.
In \cref{ss:8:rsl}, we keep the original residues on $\rclM$
and express the discrepancy in the transition law
as $-\kappa\chi=Q(-\kappa\pi_0)$.

%%%%%%%%%%%%%%%%%%%%%%%%%%%%%%%%%%%%%%%%
\subsection{The two representatives on the punctured curve}
\label{ss:7:pct}

The full matrix $L$, although it need not satisfy \eqref{eq:1:dck},
also has a flatness interpretation before reduction.
The negative degree of the residual ghost momentum is needed in this comparison.

Write $E^\circ\ceq E\setminus\{z_1,\ldots,z_n\}$
for the punctured curve and recall that $\eta=\bar{\pd} S$.
On spatial forms with residual BFV coefficients,
write $d_{\rsp}$ for the spatial differential of \eqref{eq:5:frm}
and $\mathsf D$ for the total differential.
Thus
\begin{align*}
 d_{\rsp}=\rmd s\,\pd_s+\eta\,D_E/\kappa,\quad
 \mathsf D=d_{\rsp}+Q.
\end{align*}
Forms are on the left and all tensor products use total degree.
Thus $Q(\rmd s\,F)=-\rmd s\,Q F$.
The differential acts on the coefficient fields by the residual formulas
and commutes with spatial derivatives on coefficients.
Identities can equivalently be tested against smooth functions.

Write $B\ceq j_{\clF}^*b$ for the pullback of $b$ to $\clR$.
On the punctured curve, we use $\bbA$ for the pullback of the total field
of \cref{ss:5:dgl} along $f j_{\clF}$ and $\bbL$ for the form built from $L$.
Both have total degree one.
\begin{align}\label{eq:7:tot}
 \bbA=\gamma+\rmd s\, B-\eta\lambda+\rmd s\wedge\eta\,\pi_0,\quad
 \bbL=\gamma+\rmd s\,L.
\end{align}
The first form is periodic.
The second is defined using lifts on the cover.
The term with $\pi_0$ has degree $2-1=1$.

For a field $F$ of total degree one
and a gauge transformation $a$ of total degree zero,
write $F^a$ for the gauge transform defined in \eqref{eq:7:gge}.

\begin{thm}\label{thm:7:mc}
\leavevmode
\begin{enumerate}[leftmargin=2em,itemsep=2pt]
\item
On $S^1\times E^\circ$, the form $\bbA$
satisfies $\mathsf D\bbA+[\bbA,\bbA]/2=0$ without imposing $\chi=0$.
\item
On the cover, let $g=g_\lambda$ as in \eqref{eq:1:frm}
and set $Z=\rmd s\,S\pi_0$. Then
\begin{align}
 \bbA^g=\bbL^{\exp Z},\quad
 F^a\ceq\Ad_a F-(\mathsf D a)a^{-1}.
 \label{eq:7:gge}
\end{align}
Here $Z$ has total degree zero and $\exp Z=1+Z$ since $\rmd s\wedge\rmd s=0$.
In particular, $\bbL$ also satisfies
the Maurer--Cartan equation for $\mathsf D$.
\end{enumerate}
\end{thm}

\begin{proof}
The component of the curvature of spatial form degree zero vanishes
because $Q\gamma=0$ and $\frh$ is abelian.
The coefficients of $\rmd s$ and $\eta$ vanish
by $Q B=\pd_s\gamma-[\gamma,B]$ and $Q\lambda=0$.
For the coefficient of $\rmd s\wedge\eta$, we obtain
\begin{align}\label{eq:7:crv}
 -\pd_s\lambda-T_\lambda B+Q\pi_0=-\pd_s\lambda-\mu+\chi=0.
\end{align}
Here $T_\lambda B=\mu-\Delta A$ as distributions on $E$,
and we restricted to $E^\circ$.
On the entire curve, the curvature would contain the sources.
The bracket of $\gamma$ with $\pi_0$ vanishes.

Since $Q\lambda=0$, we have $Qg=0$.
The term $-(\bar{\pd}g)g^{-1}=\lambda\eta$
in \eqref{eq:1:frm} cancels $-\eta\lambda$ in \eqref{eq:7:tot}.
Conjugation fixes $\gamma$ and $\pi_0$ since both are Cartan-valued.
For the coefficient of $\rmd s$, we use \eqref{eq:6:frm}, obtaining
\begin{align*}
 \bbA^g=\bbL+\rmd s\,S\chi + \rmd s\wedge\eta\,\pi_0.
\end{align*}
On the other hand, $\mathsf D Z=-\rmd s\wedge\eta\,\pi_0 -\rmd s\,S\chi$.
The brackets $[Z,\bbL]$ and $[Z,\mathsf D Z]$ vanish because $\gamma,\pi_0,\chi$
take values in the abelian algebra $\frh$ and $\rmd s\wedge\rmd s=0$.
This proves \eqref{eq:7:gge}.
\end{proof}

In \eqref{eq:7:gge}, the factor $\exp Z$ involves both the one-form $\rmd s$
and the variable $\pi_0$ of degree $-1$.
The equality holds on the cover in the algebra of forms with BFV coefficients.
To decide whether $\pd_s+L$ descends to the elliptic curve,
we must also check the transition law \eqref{eq:6:dck}.
Using \eqref{eq:3:per} gives
\begin{align}\label{eq:7:per}
\begin{split}
&L(z+\tau)=\Ad_{\exp(-\kappa\lambda)}L(z)-\kappa\mu,\\
&L(z+\tau)-\bigl(\Ad_{\exp(-\kappa\lambda)}L(z)+\kappa\pd_s\lambda\bigr)
 =-\kappa\chi=-Q(\kappa\pi_0).
\end{split}
\end{align}
By \eqref{eq:7:per}, $L$ satisfies \eqref{eq:6:dck} precisely when $\chi=0$.
For the corrected coefficient, \eqref{eq:3:tpr} gives 
$\rho(z+\tau)-\rho(z)=-\kappa$.
Since $\chi$ is Cartan-valued, subtracting $\rho\chi$ adds $\kappa\chi$
to the discrepancy in \eqref{eq:7:per}.
This proves \eqref{eq:6:dck} for $L^\natural$ even when $\chi\ne0$.

The curvature in \eqref{eq:7:crv} vanishes on the punctured curve
for every $\chi$, since applying $Q$ to $\pi_0$ contributes the term $\chi$.
The time extension \eqref{eq:7:tim} carries this cancellation
to the corresponding time superfields.
This gives a comparison on the punctured curve with the flatness
and Dolbeault equations of \cite[(4.12)]{BSV}.

\begin{rmk}\label[rmk]{thm:7:BSV}
In \cite[Remark 4.6]{BSV}, nonzero Dolbeault cohomology obstructs eliminating
the $(0,1)$-component of a connection by a gauge transformation on the curve.
Here we keep the parameter $\lambda$.
The periodic gauge transformation $H^{-1}$ in \cref{ss:5:chr}
reduces the $(0,1)$-connection form to $-\lambda\eta$.
The further transformation $g_\lambda$ of \eqref{eq:1:frm} eliminates
this form on the cover and generally fails to be periodic.
\end{rmk}

\begin{proof}[Proof of \cref{thm:1:B}]
The bottom arrow is the map \eqref{eq:5:f}.
The vertical quasi-isomorphisms in part~\ref{item:B:maps}
are given by \cref{thm:5:par,thm:6:tgt}.
On the left, \cref{thm:6:ftr} identifies
the transferred inclusion with $j_{\clF}$.
On the right, \cref{thm:6:tre} identifies the transferred pair
with $j_{\clX}\Theta^{-1},\Theta p_{\clX}$.
Extending the homotopy of \cref{thm:6:tre} to time superfields
as in \cref{thm:7:map} gives the two composition laws
in part~\ref{item:B:maps}.
Returning to residue coordinates gives the projection $p_{\clX}$
in \eqref{eq:1:sqr} and the meromorphic connection of \cref{thm:6:mer}.
The homotopy in part~\ref{item:B:homotopy} and the formula
in part~\ref{item:B:lax} follow from \cref{thm:7:map}.
The comparison uses the quotient \eqref{eq:5:frm}
in place of the divisor conditions in \cite[(3.34)]{BSV}.
\end{proof}

%%%%%%%%%%%%%%%%%%%%%%%%%%%%%%%%%%%%%%%%%%%%%%%%%%%%%%%%%%%%%%%%%%%%%%%%%%%%%%%%
%%%%%%%%%%%%%%%%%%%%%%%%%%%%%%%%%%%%%%%%%%%%%%%%%%%%%%%%%%%%%%%%%%%%%%%%%%%%%%%%
\section{Transfer of the Poisson structure}
\label{s:8}

The maps of \cref{s:7} act on fields.
To compare brackets, we must reverse their direction and act on observables.
A section of the spatial projection computes the Lax matrix by restriction.
It is the projection, acting by pullback,
that extends a residual observable to a function on the full space.

%%%%%%%%%%%%%%%%%%%%%%%%%%%%%%%%%%%%%%%%
\subsection{Comparison of the two descriptions of the residues}
\label{ss:8:rsl}

Let $a_0\colon\clR\to\rclM$ be the inclusion of the chosen orbits.
It applies the inclusion $\clO_i\hookrightarrow\frg$ to each $A_i$
and leaves $\lambda,p_0,\gamma,\pi_0$ unchanged.
In the notation of \cref{ss:5:res}, we have
\begin{equation}\label{eq:8:dia}
\begin{tikzcd}[column sep=large,row sep=large]
 \clR \ar[r,"a_0"] \ar[d,"j_{\clF}"'] & \rclM\\
 \clF \ar[r,"a"'] & \rclX \ar[u,"p_+"']
\end{tikzcd}
\hspace{2em}
 a_0=p_+a j_{\clF},\quad
 j_+a_0=a j_{\clF},\quad p_+a=a_0p_{\clF}.
\end{equation}
These identities hold as equalities of maps on fields.
Indeed, requiring $A_i\in\clO_i$ leaves the formulas
for the projections and sections in \cref{thm:5:par} unchanged.
In particular, $a_0$ preserves both $\mu$ and $\chi$ by \eqref{eq:1:map},
since it leaves all $A_i$ and $\lambda$ unchanged.
In this diagram, $L_A$ keeps its original residues.
By \eqref{eq:7:per}, its failure to obey \eqref{eq:6:dck} 
is $-\kappa\chi=Q(-\kappa\pi_0)$.

Define $\varpi\colon\rclM\to\clM$ by keeping $\lambda,p_0,\gamma$,
dropping $\pi_0$ and replacing $A_i$
by $A_i^\natural$ as in \eqref{eq:7:cor}.
Since $z_1=0$, we have $g_\lambda(z_1)=1$ and $S_1=0$.
Thus the change of $A_1$ by $-\chi$ changes $J_1$ by $-\chi$
and leaves $p$ unchanged in \eqref{eq:6:L}.
It follows that $\varpi$ replaces $L_A$ by $L_{A^\natural}=L_A-\rho\chi$.
Thus \eqref{eq:1:res} expresses a fixed fiber element in new coordinates,
whereas $\varpi$ changes that element when $\chi\ne0$.
The calculation in the proof of \cref{thm:7:map} also applies
to unrestricted $A_i$ and gives
\begin{equation}\label{eq:8:cmp}
 \varpi=p_{\clX}q j_+,\quad \Lambda=\varpi a_0.
\end{equation}
For fixed $\lambda$, the equation \eqref{eq:6:cnd}
determines the Cartan component of $A_1^\natural$.
The missing component of the unrestricted tuple is recovered
from $\chi$ by $A_i=A_i^\natural+\delta_{i1}\chi$.
Hence $(\lambda,p_0,A^\natural,\gamma,\pi_0,\chi)$ are coordinates
on $\rclM$ in which $\varpi$ forgets the pair $(\pi_0,\chi)$.
Setting $\pi_0=\chi=0$ defines
a section $j_\varpi\colon\clM\to\rclM$ of $\varpi$.
It sends $A^\natural$ to the same tuple in $\frg^n$
and keeps $\lambda,p_0,\gamma$.
Since $Q\pi_0=\chi$ and $Q\chi=0$,
\eqref{eq:5:hom} makes this section a homotopy inverse of $\varpi$.
By \eqref{eq:5:obs},
restriction to the section induces the inverse of $\varpi^*$ on cohomology.
Precomposing $p_{\clX}q$ with the homotopy from $\id$ to $j_+p_+$
on $\rclX$ gives a homotopy from $p_{\clX}q$
to $p_{\clX}q j_+p_+=\varpi p_+$ by \eqref{eq:8:cmp}.
This argument takes place in the unrestricted model,
so the corrected residue need not belong to the original orbit.

%%%%%%%%%%%%%%%%%%%%%%%%%%%%%%%%%%%%%%%%
\subsection{Poisson maps on observables}
\label{ss:8:poi}

Recall the algebra of observables $\Obs(\clF)$ of \cref{ss:4:obs}.
Its Poisson bracket is determined by the equal-time Poisson brackets
in \eqref{eq:4:brk} and the bracket of $c$ with $\pi$ in \cref{ss:4:bfv}.
Its elements are cochains.
A cochain $F$ is closed if $QF=0$ and exact if $F=QG$ for some $G$.
In degree $k$, the cohomology consists of closed cochains of degree $k$
modulo exact ones of that degree.
On $\clX$, we use the same class of densities by representing each class
modulo $\clD$ by its unique element in $\ker\ell$, as in \eqref{eq:5:l}.
On $\clR$, each $A_i$ varies in the orbit $\clO_i$.
On $\rclM$, it varies in all of $\frg$ with the Lie--Poisson bracket.
In both cases, the canonical pairs are $(\lambda,-p_0)$ and $(\gamma,\pi_0)$.
By \eqref{eq:5:plb}, the charge is $\clQ_{\rres}=(\chi,\gamma)_1$.

For a map $u\colon Y\to Z$ of field spaces,
its pullback $u^*\colon\Obs(Z)\to\Obs(Y)$ sends $F$ to $F\circ u$.
In particular, the two composites in \eqref{eq:8:str}
both map $\Obs(\rclX)$ to $\Obs(\clR)$.
For the quotient in \eqref{eq:5:f}, the pullbacks are
\[
 \Obs(\clX)\xr{q^*}\Obs(\rclX)\xr{a^*}\Obs(\clF),
 \quad f^*=a^*q^*.
\]

\begin{thm}\label{thm:8:poi}
\leavevmode
\begin{enumerate}[leftmargin=2em,itemsep=2pt]
\item
The pullbacks $a^*,a_0^*,p_{\clF}^*,p_+^*$
are strict morphisms of differential graded Poisson algebras.
The pullbacks $p_{\clF}^*$ and $p_+^*$ are quasi-isomorphisms and
\begin{equation}\label{eq:8:str}
 a^*p_+^*=p_{\clF}^*a_0^*.
\end{equation}
\item
The algebra $\Obs(\clX)$ has a Poisson bracket inherited
from $\Obs(\rclX)$ for which $q^*$ is a strict Poisson quasi-isomorphism.
In particular, $f^*$ is Poisson.
\end{enumerate}
\end{thm}

\begin{proof}
The inclusions of orbits are Poisson
by the definition of the Lie--Poisson tensor.
For either projection in \cref{thm:5:par},
we give a calculation valid for arbitrary values of $I_i\in\frg$.

In the inverse chart, the variables $H,\lambda$ depend only on $C$.
For smooth Cartan-valued loops $X,Y$,
define $F_X\ceq\int_{S^1}\pair{p_0}{X}\,\rmd s$ and similarly $F_Y$,
where $p_0=P(\Ad_{H^{-1}}b+H^{-1}\pd_s H)$.
The derivative of $F_X$ in $b$ is $\Ad_H X$.
Therefore, $\{C,F_X\}=-\kappa\Ad_H X$, a variation
with $\{\lambda,F_X\}=-X$ and $\{u,F_X\}=0$ by \eqref{eq:5:chr}.

The dependence of $F_Y$ on $C$ factors through $u$ and its spatial derivatives,
all of which are fixed by the flow generated by $F_X$.
For $V\in C^\infty(S^1_s,V_k)$ varying $C$, write $\langle\delta_C F,V\rangle_4$
for the directional derivative of $F$ along $V$, with all other fields fixed.
Explicitly, both $\langle\delta_C F_Y,\Ad_H X\rangle_4$
and $\langle\delta_C F_X,\Ad_H Y\rangle_4$ vanish.
It follows that $\{F_X,F_Y\}=0$.
The dependence of $A_i$ and of $\gamma,\pi_0$ on $C$ is entirely through $u$.
For $\gamma$, this follows by inverting the map $(\gamma,v)\mto c$
at fixed $u$ in \eqref{eq:5:chr}.
Hence they commute with $p_0$ and $\lambda$.

At fixed $C$, conjugation by $H(z_i)^{-1}$ preserves
the Lie--Poisson bracket of $I_i$ and its restriction to $\clO_i$.
At fixed $C$, the derivative of $\gamma$ in the direction $\delta c=\Ad_H X$
is $X$ by \eqref{eq:5:chr}.
Since $\pi_0=P\Ad_{H^{-1}}\pi$, we obtain
$\{(\gamma,X)_1,(\pi_0,Y)_1\}=(X,Y)_1$.
The brackets of two components of $\gamma$ or of two components of $\pi_0$
vanish.
Thus both $p_{\clF}^*$ and $p_+^*$ preserve the bracket
on the generators and hence on the completed algebras.
The contractions on functions in \cref{ss:5:par} prove the quasi-isomorphisms.
Equation \eqref{eq:8:str} follows from \eqref{eq:8:dia}.

The image of $q^*$ consists of functions independent of $I$ and invariant
under $\pi\mto\pi+\Delta R$ for arbitrary degree $-1$ tuples $R$.
The bracket of two such functions has no contribution
from the Lie--Poisson tensor on the variables $I_i$.
The remaining Poisson tensor has constant coefficients in $C,b,c,\pi$,
so translation of $\pi$ by $\Delta R$ preserves this bracket.
Hence the image of $q^*$ is closed under the bracket.
Conversely, all such functions descend
by the continuous linear splitting of \eqref{eq:5:l}.
This defines the bracket on $\Obs(\clX)$.
The section $j_q$ of \cref{thm:5:rsl} gives $j_q^*q^*=\id$.
By \eqref{eq:5:obs}, $q^*j_q^*$
is cochain homotopic to the identity,
so $q^*$ is a quasi-isomorphism.
\end{proof}

The projection $p_{\clF}$
and its section $j_{\clF}$ behave differently under the Poisson bracket.
By \eqref{eq:5:j}, $j_{\clF}^*$ sends $C'=C-PC$ to zero.
Choose smooth functions $X,Y\colon S^1_s\to\ker P$ with $(X,Y)_4\ne0$.
By \eqref{eq:4:brk}, the bracket of $(C',X)_4$
and $(b',Y)_4$ is the nonzero constant $-\kappa(X,Y)_4$.
Thus $j_{\clF}^*$ is a cochain map but does not preserve the bracket.

%%%%%%%%%%%%%%%%%%%%%%%%%%%%%%%%%%%%%%%%
\subsection{Transfer on the algebra of functions}
\label{ss:8:obs}

By \cref{thm:8:poi}, both projections in \cref{thm:5:par}
preserve Poisson brackets under pullback.
We now check that homotopy transfer gives these brackets
and that all brackets of arity at least three vanish.
Write $p\colon Y\to Z$ and $j\colon Z\to Y$ for the projection
and section, with $(Y,Z)=(\clF,\clR)$ or $(\rclX,\rclM)$.
Then $\iota\ceq p^*\colon\Obs(Z)\to\Obs(Y)$ extends a residual function
to the ambient fields,
and $\ep\ceq j^*\colon\Obs(Y)\to\Obs(Z)$ restricts a function to the section.
Use the homotopy $K\colon\Obs^k(Y)\to\Obs^{k-1}(Y)$ of \cref{ss:5:par},
where the superscript denotes cochain degree.
In $K=\sigma/N$, we count all the pair coordinates together and set $K=0$
on functions independent of both pairs and their spatial derivatives.
This is the usual elimination
of contractible pairs \cite[Section~2.6.1, p.~8]{BG}.

\begin{prp}\label[prp]{thm:8:trf}
For $m\ge1$, let $\ell_m\colon\Obs(Z)^{\otimes m}\to\Obs(Z)$
be the $m$-linear operation obtained by homotopy transfer.
Thus the subscript counts the inputs, and $\ell_m$ is distinct
from the interpolation map $\ell$ of \eqref{eq:5:l}.
\begin{enumerate}[leftmargin=2em,itemsep=2pt]
\item
For the contraction on observables just specified, one has
\begin{align}\label{eq:8:sdr}
 \ep\iota=1,\quad 
 QK+KQ=1-\iota\ep,\quad
 K^2=K\iota=\ep K=0.
\end{align}
\item
The derived Poisson structure
obtained by transfer consists here of the graded commutative product
and a family of brackets $\ell_m$ that are derivations in each argument
and satisfy the $L_\infty$ identities.
On observables, we write the operations in the unshifted convention,
with $\ell_m$ of degree $2-m$.
In particular, $\ell_2$ is a degree-zero graded antisymmetric bracket.
For residual observables $f,g$, we have the following formulas,
in which $\{\cdot,\cdot\}_{\rres}$ denotes the Poisson bracket
defined in \cref{ss:8:poi}.
\begin{equation}\label{eq:8:ell}
 \ell_1=Q_{\rres},\quad
 \ell_2(f,g)=\{f,g\}_{\rres},\quad
 \ell_m=0\quad(m\ge3).
\end{equation}
Here $Q_{\rres}$ is the differential in \eqref{eq:5:res}.
\end{enumerate}
\end{prp}

\begin{proof}
For homogeneous operators $A,B$,
write $[A,B]\ceq AB-(-1)^{|A||B|}BA$ for the graded commutator.
The homotopy identities follow from $[Q,\sigma]=N$,
$\sigma^2=0$ and evaluation at the zero section of the pairs.
The pullback $\iota$ is multiplicative and
\begin{equation}\label{eq:8:psh}
 \{\iota f,\iota g\}=\iota\{f,g\}_{\rres}
\end{equation}
by \cref{thm:8:poi}.

To match the convention in \cite{BCSX}, put $\sfH\ceq-K$.
Both $Q$ and $\sfH$ are odd, so the first identity of \eqref{eq:8:sdr}
becomes $[Q,\sfH]=Q\sfH+\sfH Q=\iota\ep-\id$.
We check the compatibility of the contraction with the product
required by \cite[Theorem~2.16]{BCSX}.
% Here and below the numbering in \cite{BCSX} refers to the published version.
% The transfer theorem is Theorem~2.15 in the arXiv version cited there.
Both $\iota$ and $\ep$ are algebra homomorphisms.
On the eigenspace of $N$ with eigenvalue $m>0$, $\sfH=-\sigma/m$.
Both $\sfH$ and $\sigma$ vanish on $\ker N$.
Since $\sigma$ preserves each eigenspace, $\ker\sfH=\ker\sigma$.
This kernel is a subalgebra because $\sigma$ is a derivation.
By \eqref{eq:8:sdr}, it contains the images of $\sfH$ and $\iota$.
These properties imply the product compatibility conditions
in \cite[Definition~2.12, (3)--(7), and Remark~2.13]{BCSX}.
Consequently, each transferred bracket is a derivation in every argument.

For two inputs, the formula is $\ep\{\iota f,\iota g\}=\{f,g\}_{\rres}$.
For $m\ge3$, every binary tree with $m$ leaves has a vertex
whose two inputs are leaves and whose output is an internal edge.
The contribution at that edge
is $\sfH\{\iota f,\iota g\}=\sfH\iota\{f,g\}_{\rres}=0$
by \eqref{eq:8:psh} and \eqref{eq:8:sdr}.
This holds for every tree and proves \eqref{eq:8:ell}.
\end{proof}

Once \eqref{eq:8:psh} holds, vanishing of the higher brackets
is a formal consequence of the tree formulas and $K\iota=0$.
The point specific to the two models is the verification
of \eqref{eq:8:psh} for their explicit pullbacks in \cref{thm:8:poi}.
In \cref{s:12}, we give an explicit symplectic splitting
that realizes the same projection on the fixed orbit model.

%%%%%%%%%%%%%%%%%%%%%%%%%%%%%%%%%%%%%%%%
\subsection{The meromorphic projection on cochains and on cohomology}
\label{ss:8:fal}

The space $\clM$ is obtained
by removing the contractible pair $(\pi_0,\chi)$ from $\rclM$.
The resulting isomorphism on cohomology lets us transport the Poisson bracket
on classes, but does not specify a bracket on cochains of $\clM$.

\begin{prp}\label[prp]{thm:8:obs}
For $n\ge2$, the image
of the cochain map $p_{\clX}^*\colon\Obs(\clM)\to\Obs(\clX)$
is not closed under the bracket of $\Obs(\clX)$.
In particular, no bracket on the cochains of $\clM$
can make this particular projection Poisson.
\end{prp}

\begin{proof}
Let $X,Y\in C^\infty(E,\frg)$ be test functions independent of $s$.
Recall the field $U$ in \eqref{eq:5:nrm} and set $U_X=(U,X)_4=(G,\Ad_H X)_4$.
Since $U_X$ and $U_Y$ depend only on $C$ and $b$,
we can compute their bracket using the first formula in \eqref{eq:4:brk}.
Write $X'\ceq(1-P)X$ and $Y'\ceq(1-P)Y$
for the components of $X$ and $Y$ in $\ker P$.
At $u=0$, one has
\begin{equation}\label{eq:8:obs}
 \{U_X,U_Y\}=(G,[X,Y]-[X',Y]-[X,Y'])_4.
\end{equation}
Indeed, $G_X=(G,X)_4$ obeys $\{G_X,G_Y\}=G_{[X,Y]}$ by curvature covariance.
At $u=0$, the identity $\{C,G_Y\}=\kappa T_\lambda Y$ gives $\{u,G_Y\}=Y'$.
Differentiating $\Ad_H X$ and $\Ad_H Y$ with respect to $C$
gives the last two terms of \eqref{eq:8:obs}.
Their mutual bracket vanishes since $H$ depends only on $C$.

Fix a marked point $z_i\in E$ and a root $\alpha\in\Phi$.
Take $X=\psi_i e_\alpha$ and $Y=\psi_i e_{-\alpha}$
with $\psi_i$ as in \eqref{eq:5:l}.
By \eqref{eq:6:prj},
$U_X$ is the pullback of $-\int_{S^1}\pair{A_i^\natural}{e_\alpha}\,\rmd s$,
and similarly for $U_Y$ with $-\alpha$ in place of $\alpha$.
Since $PX=PY=0$, the bracket is
\begin{align*}
 -(G,\psi_i^2[e_\alpha,e_{-\alpha}])_4.
\end{align*}

The function $\psi_i^2$ is outside the span of the $\psi_j$.
Otherwise, evaluation at the marked points would imply $\psi_i^2=\psi_i$,
impossible for a continuous function taking both values zero
and one on a connected curve.
There is therefore a smooth $\frh$-valued test function $V$ with $\ell V=0$
and $(V,\psi_i^2[e_\alpha,e_{-\alpha}])_4\ne0$.
This follows by linear independence of the corresponding functionals
on smooth functions and nondegeneracy of the form on $\frh$.
In particular, $PV=0$.

Vary $b$ at $u=0$ by $-h_\lambda V$ with all other coordinates fixed.
Then $G$ varies by $V$, whereas $PB$ and $\ell U$ do not vary.
The bracket changes along a fiber of $p_{\clX}$
and so cannot be pulled back from $\clM$.
\end{proof}

The functions $U_X,U_Y$ used
in the proof of \cref{thm:8:obs} need not be $Q$-closed.
Thus their bracket does not rule out a Poisson isomorphism on cohomology.
To obtain one, we transport the bracket
along $\varpi^*$ as in \eqref{eq:8:trp}.

We use the same symbol for a pullback of observables
and its induced map on cohomology.
A subscript on the cohomology bracket specifies the underlying space of fields.

\begin{prp}\label[prp]{thm:8:coh}
Use the isomorphism $\varpi^*\colon H^\bullet\Obs(\clM)\to H^\bullet\Obs(\rclM)$
of \cref{ss:8:rsl}
to define the bracket of two classes $x,y\in H^\bullet\Obs(\clM)$
by transporting the bracket on $H^\bullet\Obs(\rclM)$,
\begin{equation}\label{eq:8:trp}
 \{x,y\}_{\clM}\ceq
  (\varpi^*)^{-1}\{\varpi^*x,\varpi^*y\}_{\rclM}.
\end{equation}
Here $(\varpi^*)^{-1}$ acts on classes by restricting representatives
to $\pi_0=\chi=0$ in the coordinates of \cref{ss:8:rsl}.
\begin{enumerate}[leftmargin=2em,itemsep=2pt]
\item
The induced map $p_{\clX}^*\colon H^\bullet\Obs(\clM)\to H^\bullet\Obs(\clX)$
is a Poisson isomorphism.
\item
The induced map $\Lambda^*\colon H^\bullet\Obs(\clM)\to H^\bullet\Obs(\clR)$
is Poisson and satisfies
\begin{equation}\label{eq:8:coh}
 p_{\clF}^*\Lambda^*=f^*p_{\clX}^*
 \quad\text{on cohomology}.
\end{equation}
\end{enumerate}
\end{prp}

\begin{proof}
The homotopy following \eqref{eq:8:cmp}
gives $q^*p_{\clX}^*=p_+^*\varpi^*$ on cohomology.
Hence $p_{\clX}^*=(q^*)^{-1}p_+^*\varpi^*$ is a Poisson isomorphism
by \cref{thm:8:poi} and \eqref{eq:8:trp}.
Similarly, $\Lambda^*=a_0^*\varpi^*$ is Poisson.
Using $f=q a$ and \eqref{eq:8:str} gives
\[
 f^*p_{\clX}^*=a^*q^*p_{\clX}^*=a^*p_+^*\varpi^*
   =p_{\clF}^*a_0^*\varpi^*=p_{\clF}^*\Lambda^*.
\]
\end{proof}

%%%%%%%%%%%%%%%%%%%%%%%%%%%%%%%%%%%%%%%%%%%%%%%%%%%%%%%%%%%%%%%%%%%%%%%%%%%%%%%%
%%%%%%%%%%%%%%%%%%%%%%%%%%%%%%%%%%%%%%%%%%%%%%%%%%%%%%%%%%%%%%%%%%%%%%%%%%%%%%%%
\section{The bracket of the Lax matrix}
\label{s:9}

By \cref{thm:8:coh}, the pullback $\Lambda^*$
preserves Poisson brackets on cohomology.
To compute the reduced bracket on $\clR$,
we begin with the matrix $L_A$ of \eqref{eq:6:L} before imposing $\chi=0$.
We then choose a local section
for the action of loops in the Cartan subgroup
on the constraint surface.
This order allows us to distinguish two sources of derivatives in the bracket.
One comes from differentiating the spectral kernel in $\lambda$.
The other comes from differentiating the gauge transformation
in the spatial direction.

%%%%%%%%%%%%%%%%%%%%%%%%%%%%%%%%%%%%%%%%
\subsection{The spatial exchange relation}
\label{ss:9:exc}

We use the orthonormal basis $(H_a)_a$ of \cref{ss:1:spc}
and write $p_a\ceq\pair{p}{H_a}$, $p_{0,a}\ceq\pair{p_0}{H_a}$
and $\lambda_a\ceq\pair{\lambda}{H_a}$ for the corresponding components.
Take $z,w\in\bbC$ distinct modulo $\Lambda_\tau$
and away from all lifts of the marked points.
In this section, $s,t\in S^1_s$ are spatial arguments at the same time.
Write
\begin{align*}
 \delta=\delta(s-t),\quad\delta'=\pd_s\delta(s-t),\quad
 r_{12}=r(\lambda(s),z-w).
\end{align*}
The symbols $L_1$ and $L_2$ refer to the matrices $L(s,z)$
and $L(t,w)$ placed in the first and second tensor factors, respectively.

The change of variables $(\lambda,p_0,A)\mto(\lambda,p,J)$
with $J=(J_i)_i$ in \eqref{eq:6:L} preserves the product Poisson bracket
when the lifts $z_i$ are fixed.
Indeed, the dependence of $J_i$
on $\lambda$ gives $\{p_{0,a}(s),J_i(t)\}=-S_i[H_a,J_i(t)]\delta$.
The orbit bracket gives $\{\pair{A_i}{H_a}(s),J_i(t)\}=-[H_a,J_i(t)]\delta$,
while the terms with $A_j$ for $j\ne i$ Poisson commute with $J_i$.
Thus the shift in \eqref{eq:1:mom} cancels the mixed bracket
created by the $\lambda$-dependence of $g_\lambda(z_i)$, giving
\[
 \{p_a(s),J_i(t)\}=-S_i[H_a,J_i(t)]\delta+S_i[H_a,J_i(t)]\delta=0.
\]
The components of the momentum shift $p-p_0$ Poisson commute,
and each conjugation $A_i\mto J_i$ preserves the Lie--Poisson bracket.
Thus $\{p_a(s),\lambda_b(t)\}=\delta_{ab}\delta$
and each $J_i$ Poisson commutes with both $p$ and $\lambda$.

We call the formula for the Poisson bracket of $L(z)$
and $L(w)$ the \emph{exchange relation}.
On $\rclM$, where the residues $J_i$ vary freely in $\frg$, it reads
\begin{equation}\label{eq:9:exc}
 \{L_1,L_2\}
 =-\bigl([r_{12},L_1+L_2]+\pd_\mu r_{12}\bigr)\delta ,
 \quad L=L_A ,
\end{equation}
where $\pd_\mu=\sum_a\pair{\mu}{H_a}\pd_a$
differentiates only the dependence of $r_{12}$ on $\lambda$,
holding $\mu$ fixed.

To prove \eqref{eq:9:exc}, use \eqref{eq:1:cdy} for $r$
as established in \cref{thm:3:fel}.
Fix $i$ and assign spectral arguments $z,w,z_i$ to factors $1,2,3$.
Contract the third factor with $J_i$ by the map
\[
 \frg^{\otimes3}\to\frg^{\otimes2},\quad
 X\otimes Y\otimes Z\lmto\pair{J_i}{Z}\,X\otimes Y.
\]
Suppress the common factor $\delta(s-t)$.
By the Lie--Poisson bracket of $J_i$, the bracket of the two summands
involving $J_i$ in $L(z)$ and $L(w)$ is the contraction of $[r^{13},r^{23}]$.
The sum of the two brackets with $p$
is the contraction of $\sum_a(H_a^{(1)}\pd_a r^{23}-H_a^{(2)}\pd_a r^{13})$.
By \eqref{eq:1:cdy}, the sum of these three tensors before contraction is
\begin{align*}
 -[r^{12},r^{13}+r^{23}]
 -\sum_a H_a^{(3)}\pd_a r^{12}.
\end{align*}

Contracting $-\sum_a H_a^{(3)}\pd_a r^{12}$
with $J_i$ gives $-\pd_{P_\frh J_i} r^{12}$.
Summing over the marked points
and using $[r^{12},p_1+p_2]=0$ gives \eqref{eq:9:exc}.
Since each coadjoint orbit is a Poisson submanifold of $\frg^*$,
the formula restricts to $\clR$.

Recall that $\chi=\mu+\pd_s\lambda$.
Differentiation in the direction $\pd_s\lambda$
gives precisely $\pd_s r_{12}$ at fixed spectral arguments.
By skewness of $r$, we get
\begin{equation}\label{eq:9:wk}
 \{L_1,L_2\}=\sfM_{-r}(L)_{12}-(\pd_\chi r_{12})\delta.
\end{equation}
The coefficient of $\delta'$
in $\sfM_{-r}(L)_{12}$ vanishes by the skewness of $r$.
Setting $\chi=0$ in \eqref{eq:9:wk} removes the term
involving $\pd_\chi r_{12}$, but $L$ still varies along the gauge orbits.

%%%%%%%%%%%%%%%%%%%%%%%%%%%%%%%%%%%%%%%%
\subsection{The effect of changing representatives}
\label{ss:9:bar}

The matrices $L^\natural$ and $L$ agree on $\chi=0$ by \eqref{eq:1:ans}.
Their brackets before reduction differ
because the correction $-\rho(z)\chi$ contains $\pd_s\lambda$.
By \eqref{eq:5:res} and \cref{thm:5:act}, $\{\chi_1,\chi_2\}=0$.
The derivative terms of $\{L_1,\chi_2\}$ and $\{\chi_1,L_2\}$
are both $-\oh\delta'$, since $\{p_a(s),\lambda_b(t)\}=\delta_{ab}\delta(s-t)$
and $\pd_t\delta(s-t)=-\pd_s\delta(s-t)$.
Since \eqref{eq:9:exc} contains no derivative of $\delta$,
the coefficient of $\delta'$ in $\{L^\natural_1,L^\natural_2\}$
on $\clR$ before choosing a section of the Cartan action is
\begin{equation}\label{eq:9:bar}
 \bigl(\rho(z)+\rho(w)\bigr)\oh.
\end{equation}
The identity $L^\natural-L=Q(-\rho(z)\pi_0)$
does not by itself give an equality of cohomology classes.
Indeed, $QL^\natural=QL=\pd_s\gamma-[\gamma,L]$, which need not vanish.
We next construct $Q$-closed matrices
by a gauge transformation depending on the orbit variables.

%%%%%%%%%%%%%%%%%%%%%%%%%%%%%%%%%%%%%%%%
\subsection{A local section for the residual Cartan action}
\label{ss:9:sec}

Since $P_\frh J_i=P_\frh A_i$, the moment map of \cref{thm:5:act}
in the $J_i$ coordinates is $\mu\colon\prod_{i=1}^n\clO_i\to\frh$,
$(J_i)_i\mto\sum_iP_\frh J_i$.
For $\mu_a=\pair{\mu}{H_a}$, the Hamiltonian flow with parameter $u$
is conjugation by $\exp(uH_a)$ (see \cref{thm:5:act}).
Each $\mu_b$ is invariant under this flow, so $\{\mu_b,\mu_a\}_{\orb}=0$.
At a point where the differentials $\rmd\mu_a$ are independent,
the Hamiltonian vector fields of the $\mu_a$ are independent as well.
By the holomorphic Carath\'eodory--Jacobi--Lie theorem
\cite[Theorem~2.1 and Remarks~2.2 and~2.4]{LMV},
we can complete the functions $\mu_a$ to local Darboux coordinates
after subtracting their values at the point if necessary.
We choose the signs of their conjugates $\xi^a$
so that $\{\xi^a,\mu_b\}_{\orb}=\delta^a_b$.
In particular, the $\xi^a$ commute with each other.

The Hamiltonian flows of the $\mu_a$ translate the corresponding $\xi^a$.
On the chosen open set $O\subset\prod_i\clO_i$,
the functions $\xi^a$ define a map $\xi\colon O\to\frh$.
For $X\in\frh$ sufficiently small,
$\xi(\Ad_{\exp X}J)=\xi(J)+X$ by the translation property,
where conjugation acts on every entry of $J=(J_i)_i$.
Here $\xi=\sum_a\xi^a H_a$.
After shrinking the chart around a point with $\xi=0$,
the map $J\mto\Ad_{\exp(-\xi(J))}J$ takes $O$ to the slice $\xi=0$
and fixes the slice pointwise.
It selects the unique intersection with each local Cartan orbit.
For loops, we assume that the image of $J\colon S^1_s\to\prod_i\clO_i$
lies in a single such chart $O$, so that $\xi\circ J$ is a loop in $\frh$.

At fixed spectral parameters,
$\delta'$ denotes differentiation of $\delta(s-t)$ with respect to $s$.
Integrating $\delta'$ against a test function $f(t)$ gives $\pd_s f(s)$.
For a smooth coefficient $F$, we use the distribution identity
\begin{equation}\label{eq:9:dst}
 F(t)\delta'=F(s)\delta'+(\pd_s F)(s)\delta.
\end{equation}
It follows by differentiating $F(t)\delta=F(s)\delta$ in $s$.
This convention fixes the sign of the derivative of the kernel
in \eqref{eq:1:mlt}.

\begin{thm}\label{thm:9:mlt}
Assume the differentials of the $\mu_a$ are independent
on the orbit product near the chosen loop.
Choose pairwise Poisson-commuting functions $\xi^a$ of the residues $J_i$ alone
such that $\{\xi^a,\mu_b\}_{\orb}=\delta^a_b$.
Complete the algebra of observables at a loop satisfying $\chi=\xi=0$.
A hat denotes the gauge transformation
by the loop $\exp(-\xi)$ in the Cartan subgroup.
It selects a representative of a residual gauge orbit
while keeping the holomorphic trivialization on the cover.
Since $\xi$ commutes with $\pd_s\xi$,
the logarithmic derivative $-(\pd_s\exp(-\xi))\exp(\xi)$ equals $\pd_s\xi$.
Accordingly, set
\begin{equation}\label{eq:9:drs}
 \wh L=\Ad_{\exp(-\xi)}L+\pd_s\xi,\quad
 \wh L^\natural=\Ad_{\exp(-\xi)}L^\natural+\pd_s\xi.
\end{equation}

\begin{enumerate}[leftmargin=2em,itemsep=2pt]
\item
For each $f\in C^\infty(S^1_s,\bbC)$, the integrals of corresponding entries
of $\wh L^\natural$ and $\wh L$ against $f(s)\,\rmd s$ are $Q$-closed
and represent the same class in $H^0\Obs(\clR)$.
\item
On the slice $\chi=\xi=0$, the bracket of these classes is represented by
\begin{align}\label{eq:9:mlt}
\begin{split}
 \sfM_R(L_{\tred})
 &=\bigl([R_{12},L_{\tred,1}]
  -[R_{21},L_{\tred,2}]-\pd_sR_{12}\bigr)(s)\delta
  -(R_{12}+R_{21})(s)\delta',\\
 R_{12}&=-r_{12}-\sum_a H_a\otimes
       \left.\{\xi^a,L(w)\}_{\orb}\right|_{\chi=\xi=0}.
\end{split}
\end{align}
Here $L_{\tred}=L|_{\chi=\xi=0}$, $R_{21}$ is the flip
with exchanged spectral arguments and the subscript $\orb$ denotes
the Poisson bracket on $\prod_i\clO_i$ with $p$ and $\lambda$ held fixed.
\item
The pullback $p_{\clF}^*$ identifies the bracket in \eqref{eq:9:mlt}
with the bracket of the corresponding classes in $H^0\Obs(\clF)$.
\end{enumerate}
\end{thm}

\begin{proof}
By \eqref{eq:5:res} and \eqref{eq:5:lop}, $Q$ acts on degree-zero fields
by the infinitesimal Cartan action with parameter $-\gamma$. In particular,
\[
 Q\xi^a=-\sum_b\gamma_b\{\xi^a,\mu_b\}_{\orb}=-\gamma_a,\quad
 QL=\pd_s\gamma-[\gamma,L],
\]
where the second identity follows from \eqref{eq:5:Lac}.
Put $a=\exp(-\xi)$.
Since $Q\xi=-\gamma$ and both are Cartan-valued, $(Qa)a^{-1}=\gamma$. Hence
\[
 Q(\Ad_a L)=[\gamma,\Ad_a L]+\Ad_a(\pd_s\gamma-[\gamma,L])
 =\pd_s\gamma.
\]
Adding $Q\pd_s\xi=-\pd_s\gamma$ proves $Q\wh L=0$.
Moreover,
\begin{equation}\label{eq:9:ex}
 \wh L^\natural-\wh L=-\rho(z)\chi=Q(-\rho(z)\pi_0).
\end{equation}

Complete the orbit coordinates $(\xi^a,\mu_a)$ to Darboux coordinates
and denote the remaining pairs by $Y$.
They commute with both $\xi$ and $\mu$.
Replace $(p,\mu)$ by $(p^\circ,\chi)$,
where $p^\circ\ceq p+\pd_s\xi$ and $\chi=\mu+\pd_s\lambda$.
At fixed $\lambda,\xi$, the inverse is
\[
 p=p^\circ-\pd_s\xi,\quad \mu=\chi-\pd_s\lambda.
\]
The shift ensures that $p^\circ$ commutes with $\chi$
because $(\pd_s+\pd_t)\delta(s-t)=0$.
Thus $\lambda,p^\circ,Y$ commute with the two contractible pairs $(\xi,-\gamma)$
and $(\pi_0,\chi)$ and carry the product of the canonical and orbit brackets.

On functions of $\lambda,p^\circ,Y$, the differential vanishes.
On the other coordinates, it is the sum of the two pair differentials,
including all their spatial derivatives.
In these coordinates, the projection from $\clR$
to the reduced coordinate space keeps $(\lambda,p^\circ,Y)$.
Its section restores $p=p^\circ$,
$\mu=-\pd_s\lambda$ and sets $\xi=\gamma=\pi_0=0$.
The homotopy $K$ of \cref{ss:5:par} counts
the variables of both pairs together.
For a closed expression $F$, let $F_0$ be its restriction
to $\xi=\gamma=\pi_0=\chi=0$, extended independently of these four variables.
Then $F-F_0=Q(KF)$ by \eqref{eq:5:obs},
so $F_0$ represents the class of $F$.
In particular, $\wh L$ restricts to $L_{\tred}$.

For completeness, evaluate the bracket of $\wh L$ at the section.
On $\chi=0$, equation \eqref{eq:9:exc} is $\sfM_{-r}(L)$
because $\mu=-\pd_s\lambda$.
Let $\delta_{\mathrm{var}}$ denote a first variation of the fields.
At $\xi=0$, we have $\delta_{\mathrm{var}}\wh L=\delta_{\mathrm{var}}L
-[\delta_{\mathrm{var}}\xi,L]+\pd_s\delta_{\mathrm{var}}\xi$.
Terms containing the bracket of two components of $\xi$
or their spatial derivatives vanish because the $\xi^a$ commute.

Write $B^a(w)\ceq\{\xi^a,L(w)\}_{\orb}$ and evaluate at $\chi=\xi=0$.
We write $B^a(s,w)$ when displaying the spatial argument $s$ explicitly.
The two cross terms involving commutators give
\begin{align*}
 \sum_a\bigl(-[H_a,L(z)]\otimes B^a(w)+B^a(z)\otimes[H_a,L(w)]\bigr)\delta.
\end{align*}
These are the commutator terms in \eqref{eq:1:mlt}
for the additional kernel $-\sum_a H_a\otimes B^a(w)$.
The two cross terms involving spatial derivatives are
\begin{align*}
 \sum_a\bigl(H_a\otimes B^a(t,w)+B^a(s,z)\otimes H_a\bigr)\delta'.
\end{align*}

The first summand has its coefficient evaluated at $t$.
By \eqref{eq:9:dst},
it contributes the additional term $\sum_a H_a\otimes\pd_s B^a(s,w)\delta$.
This is precisely the change in $-\pd_s R_{12}\delta$
when the kernel is changed by $-\sum_a H_a\otimes B^a(w)$.
The coefficient of $\delta'$ is the negative sum of that change and its flip.
This proves \eqref{eq:9:mlt}.
The assertion for $\clF$ follows by \cref{thm:8:poi}.
\end{proof}

%%%%%%%%%%%%%%%%%%%%
\subsubsection*{A representative on the meromorphic model}
To apply \cref{thm:8:coh}, we describe a class on $\clM$
whose pullback by $\Lambda$ is the class of $\wh L$.
Extend each $\xi^a$ locally from the orbit product to $\frg^n$
so that its derivatives
along the infinitesimal Cartan action keep the prescribed values $\delta^a_b$.
To see that this is possible, recall that these commuting vector fields
are linearly independent at the chosen point.
On a submanifold transverse to their span,
extend the functions from the intersection with the orbit product.
Then extend along the local flows by translation.
The extended functions need not Poisson commute away from the orbits.

For $M=L_{A^\natural}$ on $\clM$, evaluate the extended functions
at the residue tuple $J^\natural\ceq(J_i^\natural)_{i=1}^n$
and set $\xi_{\clM}\ceq\sum_a\xi^a(J^\natural)H_a$.
By construction, $Q\xi_{\clM}=-\gamma$.
Hence $\Ad_{\exp(-\xi_{\clM})}M+\pd_s\xi_{\clM}$ is $Q$-closed
by the same calculation as in \cref{thm:9:mlt}.
Under pullback by $\Lambda$, the argument of $\xi_{\clM}$
becomes $(J_1-\chi,J_2,\ldots,J_n)$ by \eqref{eq:7:cor}.
On $\chi=\xi=0$, we therefore have $\Lambda^*\xi_{\clM}=0$
and the transformed matrix restricts to $L_{\tred}$.
The contraction used in the proof of \cref{thm:9:mlt}
identifies its class with that of $\wh L$.
This argument requires no assumption
that the corrected tuple stays on the original orbits.

\begin{proof}[Proof of \cref{thm:1:C}]
The strict pullbacks in part~\ref{item:C:transfer}
are those of \cref{thm:8:poi}.
The calculation of all transferred brackets is \cref{thm:8:trf}.
In part~\ref{item:C:cohomology},
the assertion about cochains follows from \cref{thm:8:obs},
and \cref{thm:8:coh} establishes the comparison on cohomology.
For part~\ref{item:C:maillet}, \cref{thm:9:mlt} computes the bracket
on the section and identifies the two classes by \eqref{eq:9:ex}.
\end{proof}

%%%%%%%%%%%%%%%%%%%%%%%%%%%%%%%%%%%%%%%%
\subsection{A residue sum in \texorpdfstring{$\frh\otimes\frh$}
{the tensor square of the Cartan subalgebra}}
\label{ss:9:sum}

By skewness, the term $-r_{12}$ in \eqref{eq:1:R}
makes no contribution to the coefficient of $\delta'$.
This coefficient depends on $\xi$, but after projection onto $\frh\otimes\frh$,
the sum of its residues in $z$ is independent of the section.

\begin{cor}\label[cor]{thm:9:sum}
Under the assumptions of \cref{thm:9:mlt}, denote by $D_{\frh}(z,w)$
the projection of the coefficient of $\delta'$ onto $\frh\otimes\frh$.
Thus
\begin{equation}\label{eq:9:ctn}
 D_{\frh}(z,w)\ceq-(P_\frh\otimes P_\frh)(R_{12}(z,w)+R_{21}(w,z)),
\end{equation}
where $R_{21}(w,z)$ denotes the flip of $R_{12}(w,z)$.
At a fixed spatial point and for $w$ away from the marked points, one has
\begin{equation}\label{eq:9:sum}
 \sum_{i=1}^n\Res_{z=z_i}D_{\frh}(z,w)\,\rmd z=\oh.
\end{equation}
In particular, the reduced bracket is non-ultralocal
for every choice of commuting coordinates $\xi^a$ as in the theorem.
\end{cor}

\begin{proof}
On the section $\chi=\xi=0$,
define the $\frh$-valued vectors $U_i^a\ceq\{\xi^a,P_\frh J_i\}_{\orb}$
for each marked point $z_i$ and basis index $a$.
Pairing $\sum_iU_i^a$ with $H_b$ gives $\{\xi^a,\mu_b\}_{\orb}=\delta^a_b$.
Thus $\sum_iU_i^a=H_a$.
Since $p$ is independent of the residues $J_i$
in the coordinates of \cref{ss:9:exc}, we obtain
\begin{align*}
 P_\frh B^a(z)=\sum_i\rho(z-z_i)U_i^a.
\end{align*}
Here $B^a(z)=\{\xi^a,L(z)\}_{\orb}$ as in the proof of \cref{thm:9:mlt}.

By skewness of $r$, the projection of the coefficient of $\delta'$ is
\begin{equation}\label{eq:9:cfr}
 D_{\frh}(z,w)=\sum_{a,i}
 \bigl(\rho(z-z_i)U_i^a\otimes H_a+
        \rho(w-z_i)H_a\otimes U_i^a\bigr).
\end{equation}
Only the first summand contributes to the residues in $z$.
The residue of $\rho$ at the origin is one.
Summing gives $\sum_a H_a\otimes H_a$, as claimed.
For a simple Lie algebra, this tensor is nonzero,
so the coefficient cannot vanish identically in the spectral variables.
\end{proof}

The residue sum is taken on the universal cover,
with one chosen lift per marked point.
In fact, \eqref{eq:9:cfr}
implies $D_{\frh}(z+\tau,w)-D_{\frh}(z,w)=-\kappa\oh$.
Thus the coefficient need not descend to an elliptic function.
For a single marked point, the entire projection is fixed
by \eqref{eq:10:tst}.
For several marked points, the individual residues can vary,
as the example in \cref{ss:10:two} shows.
Their sum is fixed because $\xi^a$ is conjugate to the \emph{sum}
of the Cartan components paired with $H_a$.

This conclusion concerns only the sections of \cref{thm:9:mlt}.
For example, the transformation in \cite[Theorem~3, (4.18)--(4.19)]{Zotov}
relating a non-ultralocal bracket to an ultralocal one
depends on the spectral parameter and the particle coordinates.
It is outside the class of Cartan transformations defined by the $J_i$ alone.

%%%%%%%%%%%%%%%%%%%%%%%%%%%%%%%%%%%%%%%%%%%%%%%%%%%%%%%%%%%%%%%%%%%%%%%%%%%%%%%%
%%%%%%%%%%%%%%%%%%%%%%%%%%%%%%%%%%%%%%%%%%%%%%%%%%%%%%%%%%%%%%%%%%%%%%%%%%%%%%%%
\section{Matrix examples}
\label{s:10}

For the one-point calculations, the marked point is the origin,
so that $p=p_0$ and $J_1=A_1$.

%%%%%%%%%%%%%%%%%%%%%%%%%%%%%%%%%%%%%%%%
\subsection{A test for non-ultralocality}
\label{ss:10:prj}

Assume that the differentials of $\mu_a=\pair{\mu}{H_a}$ are independent
as in \cref{thm:9:mlt}.
Here, $\mu=P_\frh J_1$, so \eqref{eq:1:fel} gives
$P_\frh L(w)=p+\rho(w)\mu$.
Since the orbit bracket holds $p$ fixed
and $\{\xi^a,\mu_b\}_{\orb}=\delta^a_b$, we find
\begin{align*}
 P_\frh\{\xi^a,L(w)\}_{\orb}=\rho(w)H_a.
\end{align*}
It follows that the projection of the coefficient of $\delta'$
to $\frh\otimes\frh$ is
\begin{equation}\label{eq:10:tst}
 (\rho(z)+\rho(w))\oh.
\end{equation}
Thus, changing the coordinates conjugate to $\mu$
cannot eliminate the $\delta'$ term.
Indeed, the tensor in \eqref{eq:10:tst} has residue $\oh\ne0$
at $z=0$ for fixed $w$ away from the lattice.

One can recover \eqref{eq:10:tst} directly.
On the section $\xi=\chi=0$, we have $p=p^\circ$ and $P_\frh J_1=-\pd_s\lambda$.
Thus $P_\frh L_{\tred}(z)=p^\circ-\rho(z)\pd_s\lambda$.
Its two cross brackets are determined
by the components $p^\circ_a\ceq\pair{p^\circ}{H_a}$
and the identity $\{p^\circ_a(s),\lambda_b(t)\}=\delta_{ab}\delta(s-t)$.
Differentiating in the corresponding spatial variable gives \eqref{eq:10:tst}.
Thus the Cartan projection of the reduced bracket of $L_{\tred}$
and the unreduced bracket of $L^\natural$ in \eqref{eq:9:bar}
have the same coefficient of $\delta'$.

%%%%%%%%%%%%%%%%%%%%%%%%%%%%%%%%%%%%%%%%
\subsection{The one-point matrix calculation}
\label{ss:10:zot}

Let $N\ge2$ be an integer and let $\frg=\fsl_N$
be the Lie algebra of traceless complex $N\times N$ matrices
with the trace form $\pair{X}{Y}=\mathrm{tr}(XY)$,
where $\mathrm{tr}$ denotes the trace.
Here $i,j,k,l$ are matrix indices from $1$ to $N$.
For a matrix $X$, write $X_{ij}$ for its entry in row $i$ and column $j$,
and let $E_{ij}$ be the matrix with a single nonzero entry,
a one in that position.
Write $1$ for the identity matrix.

Take $z_1=0$ and put $J\ceq J_1$.
Here $S_1=0$, so $J=A_1$ and $p=p_0$ by \eqref{eq:1:res}
and \eqref{eq:1:mom}.
Take $\frh$ to be the diagonal Cartan subalgebra of $\fsl_N$.
At each $s\in S^1_s$, write $\lambda\in U_\tau$ and $p\in\frh$ as
$\lambda=\diag(\lambda_1,\ldots,\lambda_N)$ and $p=\diag(p_1,\ldots,p_N)$.
Here the indices on $\lambda_i,p_i$ refer to diagonal entries.
They are subject to $\sum_i\lambda_i=\sum_i p_i=0$ and need not equal
the components in an orthonormal basis used in \cref{ss:9:exc}.
With $\theta$ as in \eqref{eq:3:tht}
and $\rho,\phi$ as in \eqref{eq:3:rph}, formula \eqref{eq:6:L} gives
\begin{align}
 L_{ij}(z)=
 \begin{cases}
 p_i+\rho(z)J_{ii} & i=j,\\
 J_{ij}\phi(z,\lambda_i-\lambda_j) & i\ne j.
 \end{cases}
 \label{eq:10:mat}
\end{align}
The trace pairing
gives $\{J_{ij},J_{kl}\}=(\delta_{il}J_{kj}-\delta_{kj}J_{il})\delta$.

To compare with Zotov \cite[(1.12), (3.32)--(3.40)]{Zotov},
restrict to traceless matrices.
Identify his $x,q_i,S$ with $s,\lambda_i,J$, respectively,
and set his parameter $k$ equal to $-1$.
His $q_i$ are unrelated to the coordinates $\xi^a$ in \eqref{eq:9:drs}.
The space of all diagonal matrices splits as $\frh\oplus\bbC 1$
since the identity matrix has trace $N$.
The projection onto $\frh$ along $\bbC 1$
is the map $\diag(x_1,\ldots,x_N)\mto\diag(x_1,\ldots,x_N)-N^{-1}(\sum_i x_i)1$.
This removes the conjugate variables in the direction of the identity matrix.
We then have $\{p_i,\lambda_j\}=(\delta_{ij}-1/N)\delta$
and use $\oh=\sum_i E_{ii}\otimes E_{ii}-\frac{1}{N}1\otimes1$.
Then $\mu_i$ in \cite[(3.38)]{Zotov}
equals our diagonal entry $\chi_i\ceq J_{ii}+\pd_s\lambda_i$.
The common value in \cite[(3.40)]{Zotov} cancels in $\mu_i-\mu_j$.

Write $\pd_2\phi$ for the derivative of $\phi$ in its second argument.
The two terms involving derivatives of the kernel in \cite[(3.37)]{Zotov} become
\begin{align*}
 +\pd_s r_{12}\,\delta
 -\sum_{i\ne j}(\chi_i-\chi_j)
  \pd_2\phi(z-w,\lambda_i-\lambda_j)E_{ij}\otimes E_{ji}\,\delta.
\end{align*}
Their sum is $-\pd_\mu r_{12}\,\delta$, as in \eqref{eq:9:wk}.
The commutator terms agree by skewness.
For several marked points, identify the matrix $S^a$ at $z_a$
in \cite[(3.45)--(3.48)]{Zotov} with $J_a$.
With $k=-1$, the quantity denoted there by $\mu_i$ becomes
$\chi_i=\sum_a (J_a)_{ii}+\pd_s\lambda_i$.
Thus the same cancellation gives \eqref{eq:9:exc}
before reduction, now with $\mu=\sum_a P_\frh J_a$.

For a rank-one residue in the matrix model,
Zotov \cite[(3.41)--(3.44)]{Zotov} obtains a non-ultralocal bracket
by fixing the Cartan gauge.
In \cite[Theorem~1, (3.17)]{Zotov}, the diagonal tensor has coefficient
$\rho(z-w)+\rho(w)$ in our notation.
Adding the flipped tensor with $z,w$ interchanged cancels $\rho(z-w)$.
With $k=-1$, projection to the traceless diagonal subalgebra
therefore gives precisely \eqref{eq:10:tst} for the $\delta'$ coefficient.

\subsubsection*{Comparison with the gauge transformation formula}
The section-dependent term in \eqref{eq:1:R} can also be read off
from \cite[Lemma~1, (4.11)--(4.13)]{Zotov}.
There is a qualification in applying that lemma.
By \eqref{eq:9:wk}, the original bracket has an extra term
$-(\pd_\chi r_{12})\delta$ away from $\chi=0$.
We first compute brackets in the ambient space and then evaluate
on $\chi=\xi=0$, as in the proof of \cref{thm:9:mlt}.
The extra term enters only through the bracket of the two copies of $L$,
conjugated in both factors, and hence vanishes there.

In Zotov's notation, take $G=\exp(-\xi)$ and $U=L$.
Since the $\xi^a$ commute and depend only on the $J_i$,
we have $\{G_1,G_2\}=0$ and
\[
 G_1^{-1}\{G_1(s),L_2(t,w)\}
 =-\sum_a H_a\otimes\{\xi^a,L(w)\}_{\orb}(s)\,\delta(s-t).
\]
On the section, $G=1$.
With the opposite sign for the kernel in \eqref{eq:1:mlt},
the mixed bracket term in \cite[(4.13)]{Zotov}
thus gives exactly the correction in \eqref{eq:1:R}.
The identification of the classes of $\wh L$ and $\wh L^\natural$
uses the additional BFV identity \eqref{eq:9:ex}.
The residue sum \eqref{eq:9:sum} follows from the conjugacy relations
with the Cartan moment map, independently of the matrix realization.

%%%%%%%%%%%%%%%%%%%%%%%%%%%%%%%%%%%%%%%%
\subsection{A local section for an orbit in \texorpdfstring{$\fsl_2$}{sl(2)}}
\label{ss:10:rnk}

Take $N=2$ in the matrix notation of \cref{ss:10:zot}
and keep the trace form on $\fsl_2$.
Put
\begin{align*}
 H=\frac{E_{11}-E_{22}}{\sqrt{2}},\quad
 E_+=E_{12},\quad E_-=E_{21},\quad a=\sqrt{2}.
\end{align*}
Then $[H,E_\pm]=\pm a E_\pm$ and $[E_+,E_-]=aH$.
Define scalar coordinates $m,u,v$ on the ambient Lie algebra
and $q,P_q$ for $\lambda,p\in\frh$, respectively,
by writing $J=mH+uE_++vE_-$, $\lambda=qH$ and $p=P_qH$.
The orbit bracket has $\{v,m\}_{\orb}=-av$ and $\{v,u\}_{\orb}=am$.

On a chart where $v\ne0$, fix a reference value $v_*\ne0$ in its range.
Choose the branch of $\log(v/v_*)$ that vanishes at $v=v_*$.
The quadratic invariant $c_*\ceq\mathrm{tr}(J^2)=m^2+2uv$
is constant on the orbit.
Since $v\ne0$, the equation $m^2+2uv=c_*$ determines $u=(c_*-m^2)/(2v)$,
leaving $m,v$ as local coordinates on the orbit.
We can take
\begin{equation}\label{eq:10:ang}
 \xi^1=-a^{-1}\log(v/v_*),\quad
 \{\xi^1,J\}_{\orb}=H-(m/v)E_+.
\end{equation}
Indeed, $\{\xi^1,m\}_{\orb}=1$ follows from $\{v,m\}_{\orb}=-av$,
and $\{\xi^1,u\}_{\orb}=-m/v$ follows from $\{v,u\}_{\orb}=am$.
Since $\{\xi^1,v\}_{\orb}=0$, this proves \eqref{eq:10:ang}.

The conditions $\xi^1=0$ and $\chi=0$,
together with the fixed value of $c_*$, give
\begin{equation}\label{eq:10:slc}
 v=v_*,\quad m=-\pd_s q,\quad
 u=(c_*-m^2)/(2v_*).
\end{equation}
Put $P_q^\circ\ceq P_q+\pd_s\xi^1$, so that $p^\circ=P_q^\circ H$.
Substitution into \eqref{eq:10:mat} yields
\begin{align}\label{eq:10:rnk}
 L_{\tred}(z)
 =(P_q^\circ+\rho(z)m)H
  +\frac{c_*-m^2}{2v_*}\phi(z,aq)E_+
  +v_*\phi(z,-aq)E_-.
\end{align}

The correction to the kernel $-r_{12}$ in \eqref{eq:1:R} is $-H\otimes B(w)$,
where $B(w)$ denotes $B^1(w)$ from the proof of \cref{thm:9:mlt}.
In these coordinates,
\begin{equation}\label{eq:10:B}
 B(w)=\rho(w)H-\frac{m}{v_*}\phi(w,aq)E_+.
\end{equation}

There is a direct check which uses only $\{P_q^\circ(s),q(t)\}=\delta(s-t)$.
Regard \eqref{eq:10:rnk} as a function of $q,m,P_q^\circ$
before substituting $m=-\pd_s q$.
Its derivative with respect to $m$ is precisely $B(z)$.
Both $\{P_q^\circ(s),m(t)\}$ and $\{m(s),P_q^\circ(t)\}$ equal $\delta'$.
Hence the part coming from the dependence on $m$ is
\begin{align*}
 \bigl(H\otimes B(t,w)+B(s,z)\otimes H\bigr)\delta'.
\end{align*}
By \eqref{eq:9:dst}, this yields both the symmetric coefficient
and the derivative of $B(w)$ in the Maillet bracket.
The part coming from the explicit dependence on $q$
agrees with the contribution of the canonical pair $(q,P_q)$
to \eqref{eq:9:exc} before reduction.

To see why this gives the remaining commutators,
express the orbit bracket in the Darboux coordinates $(\xi^1,m)$.
On the section, $\pd_{\xi^1}L=[H,L]$ and $\pd_m L=B$.
The omitted term is therefore
\begin{align*}
 \bigl([H,L(z)]\otimes B(w)-B(z)\otimes[H,L(w)]\bigr)\delta.
\end{align*}
Subtracting it gives exactly the commutators contributed by $-H\otimes B(w)$.
This verifies all coefficients of \eqref{eq:9:mlt} in the example.

Even on the locus $m=0$,
the projection of the coefficient of $\delta'$ onto $\frh\otimes\frh$
is $(\rho(z)+\rho(w))H\otimes H$.
For $m\ne0$, the $E_+$ term in \eqref{eq:10:B} distinguishes the reduced bracket
from the bracket of the entries of $L^\natural$
in \eqref{eq:9:bar}, which need not be $Q$-closed.

%%%%%%%%%%%%%%%%%%%%%%%%%%%%%%%%%%%%%%%%
\subsection{Two marked points in rank one}
\label{ss:10:two}

With two marked points, the choice of a local section
can move a pole of the projected coefficient of $\delta'$
from one point to the other.
Place two $\fsl_2$ orbits $\clO_1,\clO_2$ at $0$
and $z_2\in\bbC\setminus\Lambda_\tau$, respectively.
For $i=1,2$, write $J_i=m_iH+u_iE_++v_iE_-\in\clO_i$.
As in \eqref{eq:10:ang}, work on a chart where $v_i\ne0$
and choose a reference value $v_{i,*}\ne0$ for $v_i$.
The subscript in $\xi_i\ceq-a^{-1}\log(v_i/v_{i,*})$ labels the orbit.
Thus $\{\xi_i,m_j\}_{\orb}=\delta_{ij}$
and $\mu=(m_1+m_2)H$ by \eqref{eq:1:map}.

For a constant $c\in\bbC$, set
\begin{align*}
 \xi^1=c\xi_1+(1-c)\xi_2.
\end{align*}
Since $\{\xi^1,m_1+m_2\}_{\orb}=c+(1-c)=1$,
the equation $\xi^1=0$ defines a local section of the Cartan action.
On this section, the two vectors $U_i^1=\{\xi^1,m_iH\}_{\orb}$
in the proof of \cref{thm:9:sum} are $cH$ and $(1-c)H$, respectively.
Substituting into \eqref{eq:9:cfr} gives
\begin{align*}%\label{eq:10:two}
 D_{\frh}(z,w)=(f_c(z)+f_c(w))H\otimes H,\quad
 f_c(z)=c\rho(z)+(1-c)\rho(z-z_2).
\end{align*}
For $c=1$ and $c=0$, the pole in $z$ occurs
at the first and second marked point, respectively.
For every $c$, the sum of the two residues is the same.
The parameter $c$ here chooses a section of the residual gauge action.
The weights in \eqref{eq:7:wgt} choose a projection of the curvature,
which is an earlier and independent choice.

%%%%%%%%%%%%%%%%%%%%%%%%%%%%%%%%%%%%%%%%%%%%%%%%%%%%%%%%%%%%%%%%%%%%%%%%%%%%%%%%
%%%%%%%%%%%%%%%%%%%%%%%%%%%%%%%%%%%%%%%%%%%%%%%%%%%%%%%%%%%%%%%%%%%%%%%%%%%%%%%%
\section{A contraction for Hamiltonian reduction}
\label{s:11}

The two terms of the kernel in \eqref{eq:1:R}
come from the Dolbeault homotopy on $E$
and the choice of a section $\xi=0$
for the residual gauge action, respectively.
We explain the second term by linearizing the constraints and gauge conditions.
For comparison, we derive the spectral kernel in the rational case
by inverting the derivative of the gauge condition along gauge orbits.
In this complex, $Q$ denotes the derivative of the gauge conditions.
We return to the BFV differential in \cref{s:12}.

%%%%%%%%%%%%%%%%%%%%%%%%%%%%%%%%%%%%%%%%
\subsection{The linearized complex}
\label{ss:11:cpx}

Let $V$ be the tangent space of a symplectic phase space
at a regular point of a first-class constraint surface.
Here the constraint surface is the zero set of a moment map.
At a regular point, the derivative of the moment map is surjective.
The first-class condition means
that the Hamiltonian vector fields of the constraints
are tangent to this surface.
Write $V^*$ for the dual of the ambient tangent space $V$.
We use a superscript $*$ on linear maps for the transpose
with respect to the dual pairings.
The linear map $\pi^\sharp\colon V^*\to V$ sends the differential $\rmd f$
of a function $f$ to its Hamiltonian vector $X_f$,
with $X_f(g)=\{g,f\}$ for every function $g$.

Let $U$ be the space of gauge parameters and $W$ the space
in which the gauge conditions take values.
Denote the derivative of the moment map by $C\colon V\to U^*$
and the infinitesimal gauge action by $G\ceq\pi^\sharp C^*\colon U\to V$.
Write $Q\colon V\to W$ for the derivative of the gauge conditions.
The map $F\colon W^*\to V$ and the derivative $D$ of the gauge conditions
along the gauge directions are given by
\begin{align*}
 F\ceq\pi^\sharp Q^*,\quad D\ceq QG\colon U\lto W.
\end{align*}

Assume $CG=0$, $QF=0$ and $D$ invertible.
The identity $CG=0$ expresses tangency of the gauge directions
to the zero set of the moment map.
The identity $QF=0$ says that the gauge conditions Poisson commute
at the chosen point.
In infinite dimension, all maps and their transposes are taken
on paired spaces where the displayed compositions exist.
In particular, the inverse
and its transpose must respect the boundary conditions.
We use the transposes $C^*\colon U\to V^*$ and $Q^*\colon W^*\to V^*$.
The isomorphism $D\colon U\to W$ gives
\[
 D^{-1}\colon W\to U,\quad D^*\colon W^*\to U^*,\quad
 (D^*)^{-1}=(D^{-1})^*\colon U^*\to W^*.
\]

\begin{prp}\label[prp]{thm:11:trf}
\leavevmode
\begin{enumerate}[leftmargin=2em,itemsep=2pt]
\item
The complex $U\xr{G}V\xr{C}U^*$ in degrees $-1,0,1$
contracts onto the reduced tangent space $V_{\tred}\ceq\ker Q\cap\ker C$
in degree zero.
This is the space of variations satisfying both the linearized constraints
and the linearized gauge conditions.
We refer to it as the linear slice.
There is a direct sum decomposition
\[
 V=V_{\tred}\oplus\im G\oplus\im F.
\]
Write $\rmd$ for the differential of the complex.
In degree zero, let $i\colon V_{\tred}\to V$ be the inclusion
and $p\colon V\to V_{\tred}$ the projection onto the first summand.
In all other degrees, both maps vanish.
Then $pi=\id$ and $ip$ is cochain homotopic to the identity.
With the convention $\rmd h+h\rmd=i p-\id$,
the nonzero components $h_0\colon V\to U$, $h_1\colon U^*\to V$ of the homotopy
and the endomorphism $\Pi\ceq i p$ of $V$ are
\begin{align}
 h_0&=-D^{-1}Q,\quad h_1=F(D^*)^{-1},\label{eq:11:h}\\
 \Pi&=\id-GD^{-1}Q+F(D^*)^{-1}C.\label{eq:11:prj}
\end{align}
\item
The reduced bivector is $p\pi^\sharp p^*\colon V_{\tred}^*\to V_{\tred}$.
Precomposing with restriction $i^*\colon V^*\to V_{\tred}^*$
and postcomposing with $i$ gives the ambient expression
\begin{align}\label{eq:11:pi}
 \Pi\pi^\sharp\Pi^*=\pi^\sharp-GD^{-1}Q\pi^\sharp+F(D^*)^{-1}C\pi^\sharp.
\end{align}
It is the Poisson tensor
associated with the restriction of the symplectic form to $V_{\tred}$.
\end{enumerate}
\end{prp}

\begin{proof}
Skewness gives $CF=-D^*$.
For $v\in V$, subtract $GD^{-1}Qv$ and add $F(D^*)^{-1}Cv$.
The result lies in $\ker Q\cap\ker C$ since $QG=D$ and $QF=CG=0$.
Conversely, if $v=v_0+Gx+Fy$ with $v_0\in V_{\tred}$,
then $Qv=Dx$ and $Cv=-D^*y$.
These equations determine $x$ and $y$ uniquely and hence also $v_0$.
This proves \eqref{eq:11:prj}.
Hence $h_0G=-\id$, $Ch_1=-\id$, $Gh_0+h_1C=\Pi-\id$ and $h_0h_1=0$.
Moreover, $Q\Pi=C\Pi=0$ and $\Pi$ fixes $V_{\tred}$ pointwise.
The remaining side conditions follow from $\Pi F=\Pi G=0$ and $Q i=0$.
The two correction terms of $\Pi\pi^\sharp$ are negative transposes
of each other, so $\Pi\pi^\sharp=\pi^\sharp\Pi^*$.
Idempotence gives \eqref{eq:11:pi}.

For a covector $\alpha\in V^*$,
the correction $\Pi\pi^\sharp\alpha-\pi^\sharp\alpha$ belongs to $\im G+\im F$.
This sum is symplectically orthogonal to $V_{\tred}$ because $G=\pi^\sharp C^*$,
$F=\pi^\sharp Q^*$ and both $C$ and $Q$ vanish on $V_{\tred}$.
Thus $\Pi\pi^\sharp\alpha$ is the Hamiltonian vector on the slice
associated with the restriction of $\alpha$.
Equivalently, combine the two derivatives
into the map $A\colon V\to U^*\oplus W$ given by $Av=(Cv,Qv)$.
The bracket matrix $A\pi^\sharp A^*$ maps $U\oplus W^*$ to $U^*\oplus W$.
In these decompositions, it and its inverse are
\[
 A\pi^\sharp A^*=\begin{pmatrix}0&-D^*\\D&0\end{pmatrix},\quad
 (A\pi^\sharp A^*)^{-1}=
 \begin{pmatrix}0&D^{-1}\\-(D^*)^{-1}&0\end{pmatrix}.
\]
Substituting the inverse into Dirac's bracket formula \cite{Dirac}
$\pi^\sharp-\pi^\sharp A^*(A\pi^\sharp A^*)^{-1}A\pi^\sharp$
gives \eqref{eq:11:pi}.
\end{proof}

This argument transfers the binary tensor at each point.
When the slices form a smooth symplectic submanifold,
closedness of its restricted form implies the Jacobi identity.
Projecting an arbitrary bivector
along a deformation retract would not suffice for this step.

%%%%%%%%%%%%%%%%%%%%%%%%%%%%%%%%%%%%%%%%
\subsection{The exchange kernel}
\label{ss:11:ker}

Let $z$ be the spectral argument and $s\in S^1_s$ the spatial coordinate
of a $\frg$-valued observable $L(z,s)$.
At fixed $z,s$, write $\rmd L(z,s)\colon V\to\frg$
for the derivative in the phase space variables.
To express the correction in \eqref{eq:11:pi} as a tensor kernel,
we need the action of the gauge algebra on $L$.
For $X\in U$, write $X(z,s)$ for its $\frg$-valued representative
at the spectral and spatial arguments of $L$.
Assume that the infinitesimal transformation is
\begin{align}\label{eq:11:gge}
 (\rmd L)GX=[X,L]-\pd_s X.
\end{align}
Here $GX$ is the tangent vector generated by $X$.
We use the invariant form to identify the dual of $\frg$ with $\frg$.
At fixed spectral parameter $w$,
we take the transpose after pairing in the spatial variable.
For $f\in C^\infty(S^1_s,\frg)$ and $v\in V$, this means
\[
 ((\rmd L(w))^*f)(v)=\int_{S^1}\pair{f(t)}{\rmd L(w,t)v}\,\rmd t.
\]
The successive maps in the kernel calculation are therefore
\[
 C^\infty(S^1_s,\frg)\xr{(\rmd L(w))^*}V^* \xr{\pi^\sharp} V\xr{h_0}U.
\]

Suppose this operator acts by multiplication in the spatial variable,
so its kernel contains $\delta(s-t)$ and no derivatives of this distribution.
In the kernel notation below, $(z,s)$ are the output variables
and $(w,t)$ the input variables.
Define the tensor $R_{12}$ by
\begin{align}\label{eq:11:R}
 R_{12}(z,w;s)\delta(s-t)
 \ceq\bigl(h_0\pi^\sharp(\rmd L)^*\bigr)(z,s;w,t).
\end{align}
For a residual gauge algebra embedded in $\frg$,
use this embedding in the first factor.
When the spectral arguments are fixed, we write $R_{12}(s)$
for $R_{12}(z,w;s)$ and use the conventions of \eqref{eq:1:mlt}
for the flipped kernel and the distributions.

\begin{thm}\label{thm:11:brk}
Under these assumptions,
the bracket of the restrictions of $L$ is the original bracket
evaluated on the slice plus $\sfM_R(L)_{12}$ of \eqref{eq:1:mlt}.
\end{thm}

\begin{proof}
Compose \eqref{eq:11:pi} with the derivative $\rmd L$
on the left and its transpose on the right.
The term $-GD^{-1}Q\pi^\sharp$ in \eqref{eq:11:pi}
contributes $(\rmd L)G h_0\pi^\sharp(\rmd L)^*$ since $h_0=-D^{-1}Q$.
By \eqref{eq:11:gge}, it is $[R_{12}(t),L_1(s)]\delta-R_{12}(t)\delta'$.
Subtract its transpose, exchanging both tensor factors and spatial arguments.
The derivative terms sum to $-(R_{12}(t)+R_{21}(s))\delta'$.
By \eqref{eq:9:dst}, the term at $t$ supplies
the additional coefficient $-\pd_s R_{12}$ of $\delta$.
The two commutators and the derivative terms now give \eqref{eq:1:mlt}.
\end{proof}

For the residual Cartan action,
\eqref{eq:5:lop} gives the infinitesimal generator $G$
and differentiation of \eqref{eq:5:Lac} gives \eqref{eq:11:gge}.
We can therefore apply \cref{thm:11:brk}
once we verify the conditions on the slice.
The constraints are $\chi$ and the gauge conditions are $\xi$.
In the coordinates of \cref{ss:9:exc},
$\xi^a$ depends only on the $J_i$ and hence commutes with $\pd_s\lambda$.
Thus \eqref{eq:1:map} and $\{\xi^a,\mu_b\}_{\orb}=\delta^a_b$
give $\{\xi^a(s),\chi_b(t)\}=\delta^a_b\delta(s-t)$.
This distribution represents the identity on $\frh$-valued loops.
Thus $D=\id$ and $h_0=-\rmd\xi$.
The components of $\chi$ commute by equivariance in \cref{thm:5:act},
and the $\xi^a$ commute by construction.
These are the conditions $CG=0$ and $QF=0$ of \cref{thm:11:trf}.
Consequently, \eqref{eq:11:R} gives the correction
\[
 -\sum_a H_a\otimes
 \left.\{\xi^a,L(w)\}_{\orb}\right|_{\chi=\xi=0}
\]
in \eqref{eq:9:mlt}.
The original bracket restricted to $\chi=\xi=0$
is $\sfM_{-r}(L)$ by \eqref{eq:9:wk}.
The two terms add because \eqref{eq:1:mlt} is linear in its kernel.

%%%%%%%%%%%%%%%%%%%%%%%%%%%%%%%%%%%%%%%%
\subsection{The spectral homotopy in the gauge direction}
\label{ss:11:ell}

We now apply \cref{thm:11:trf} to the complementary gauge directions.
At fixed $s$, the splitting $V_{k+1}=\frh\oplus V'_{k+1}$
of \cref{ss:2:sdr} separates the residual parameters from those in $\ker P$.
At a point satisfying $\clG=0$ and $C=\kappa\lambda$,
restrict the infinitesimal gauge parameters to $V'_{k+1}$.
The derivative of the gauge condition $C'=0$
in the direction of a parameter $X$ is $\kappa T_\lambda X$
by \eqref{eq:4:gge}.
At fixed $s$, the gauge condition projects $V_k=\frh\oplus V'_k$ onto $V'_k$.
Thus the map $D$ of \cref{thm:11:trf}
is $\kappa T_\lambda\colon V'_{k+1}\to V'_k$,
with inverse $-\kappa^{-1}h_\lambda|_{V'_k}$ by \eqref{eq:2:bnd}.
For a variation $\delta C$ of the connection coefficient,
\eqref{eq:11:h} thus gives the homotopy component
\begin{align*}
 \kappa^{-1}h_\lambda\colon V_k\to V'_{k+1},\quad
 \delta C\lmto \kappa^{-1}h_\lambda\delta C.
\end{align*}
This is the operator multiplying $\delta C'$ in the formula
for $k_1\delta c'$ in \eqref{eq:6:lin}, extended by zero on $\frh$.

Since the Poisson bracket of $C$ and $b$ in \eqref{eq:4:brk}
contributes $-\kappa$ times the identity,
the kernel of the composition in \eqref{eq:11:R} for $b$ is $-K_\lambda$.
This equality holds in the sense of distributions on $E\times E$.
Away from the diagonal, it gives an identity of smooth kernels.

This application of \cref{thm:11:trf} is pointwise
on the full constraint surface.
Indeed, $\ker P$ need not be a Lie subalgebra.
For example, $e_\alpha$ and $e_{-\alpha}$, viewed as constant functions,
belong to $\ker P$, whereas their bracket is a nonzero element of $\frh$.
If we impose only $(1-P)\clG=0$,
the derivative of this constraint
need not vanish on infinitesimal gauge variations.
For this reason, we retain the term involving $\chi$ in \eqref{eq:9:wk}
until we impose $\chi=0$ and take the quotient by the residual Cartan action.
To pass from the kernel $-K_\lambda$ in the periodic trivialization
to the first summand of \eqref{eq:1:R}, we use \eqref{eq:3:r},
\[
 -r(\lambda,z)=e^{-S(z)\ad\lambda}
       \bigl(-K_\lambda(z)+S(z)\oh\bigr).
\]
In \eqref{eq:6:fib}, the two fiber transformations send $-K_\lambda(z-w)$
to $-r(\lambda,z-w)-S(z-w)P_\frh$.
The added Cartan term in the displayed formula cancels the last summand.
It removes the contribution of $P$ in the Green equation as in \cref{ss:3:mer}.

%%%%%%%%%%%%%%%%%%%%%%%%%%%%%%%%%%%%%%%%
\subsection{The rational normalization}
\label{ss:11:rat}

For comparison, we now change the spectral curve
to the complex projective line with affine coordinate $z$.
Write $\omega=\varphi(z)\,\rmd z$
for a meromorphic differential with rational coefficient $\varphi$.
We follow the conventions and the choice of inverse
in \cite[(2.5b), (2.9a)--(2.9b), (2.12)--(2.14)]{Vicedo}.
Here $\sigma$ denotes the spatial coordinate, $A_\sigma$
and $A_{\bar{z}}$ are components of the partial connection, and $\Pi_{\bar{z}}$
denotes the momentum conjugate to $A_{\bar{z}}$ with the normalization below.
We use $\gamma$ for the constraint in Vicedo's notation in this subsection only.

The spectral measure is $\rmd z\wedge\rmd\bar{z}$.
The gauge parameters $X$
paired with the constraint $\gamma$ below
obey the vanishing conditions
at the poles of $\omega$ specified in \cite[Section 2.5]{Vicedo}.
We use the Cauchy kernel away from the poles and zeros
and take distinct spectral arguments.

Take $L=A_\sigma$, gauge condition $A_{\bar{z}}=0$
and generator $-\langle\!\langle X,\gamma\rangle\!\rangle/(2\pi)$,
where the double brackets are integration of the invariant pairing
over space and the spectral curve.
The minus sign puts the generator in the second slot.
Let $\delta$ denote the periodic Dirac distribution in the spatial variables
and $\delta_{zw}$ the point mass at $z=w$ for the spectral measure.
Write $\Omega_{12}$ for the inverse tensor of the invariant form
and $\{\cdot,\cdot\}_*$ for the bracket
after eliminating the primary second-class constraints.
These are the relations among the original canonical variables
whose matrix of Poisson brackets is invertible on their common zero set.
The bracket $\{\cdot,\cdot\}_*$ is the resulting Dirac bracket,
prior to imposing $A_{\bar z}=0$.
Then $D=-\pd_{\bar{z}}$ and
\begin{align*}
 \{A_{\bar{z}\,1},\Pi_{\bar{z}\,2}\}_*=\pi\Omega_{12}\delta\,\delta_{zw},
 \quad L=4\pi\rmi\,\Pi_{\bar{z}}/\varphi,\quad \{L_1,L_2\}_*=0.
\end{align*}

Here $D$ sends an admissible gauge parameter to the variation of $A_{\bar z}$.
Locally on an open set $O$ in the affine chart
avoiding the poles and zeros,
we test the kernel of $-D^{-1}$
on compactly supported smooth $\frg$-valued functions on $O$
and restrict the output to $O$.
This uses the chosen global normalization of the inverse.
Since $\pd_{\bar{z}}(1/(z-w))=-2\pi\rmi\,\delta_{zw}$,
the kernel of $-D^{-1}$ is $-1/(2\pi\rmi(z-w))$.
Thus
\begin{align}\label{eq:11:rat}
 R_{12}(z,w)
 =-\frac{1}{2\pi\rmi(z-w)}\frac{4\pi^2\rmi\,\Omega_{12}}{\varphi(w)}
 =\frac{2\pi\Omega_{12}}{w-z}\frac{1}{\varphi(w)}.
\end{align}
The kernel \eqref{eq:11:rat} agrees with Vicedo's
$\clR$-matrix \cite[(1.4)]{Vicedo}.
Since $\pd_\sigma R_{12}=0$,
\cref{thm:11:brk} recovers his Dirac bracket \cite[(1.3)]{Vicedo}.

The factor $1/\varphi(w)$
comes from the mixed Poisson bracket in \eqref{eq:11:R}.
This comparison uses Vicedo's choice of inverse.
When the prescribed poles or zeros of sections change,
this local calculation does not show
that the resulting Dolbeault homotopy agrees globally with that inverse.

%%%%%%%%%%%%%%%%%%%%%%%%%%%%%%%%%%%%%%%%%%%%%%%%%%%%%%%%%%%%%%%%%%%%%%%%%%%%%%%%
%%%%%%%%%%%%%%%%%%%%%%%%%%%%%%%%%%%%%%%%%%%%%%%%%%%%%%%%%%%%%%%%%%%%%%%%%%%%%%%%
\section{A symplectic splitting for the fixed orbits}
\label{s:12}

We finish by constructing the projection $p_{\clF}$ of \cref{thm:8:poi}
in canonical coordinates.
The symplectic form then splits into a sum of forms
on the residual fields and on the contractible pairs.
The calculation also explains the term $H^{-1}\pd_s H$ in \eqref{eq:5:nrm}.
We use the notation of \cref{ss:5:chr}.
In particular, $H=\exp u$ and $v=Qu$.
By \eqref{eq:5:plb}, the residual charge is $\clQ_{\rres}=(\chi,\gamma)_1$.
It pairs the moment map of \cref{thm:5:act} with the ghost.
The residual Lie algebra is abelian,
so the term involving the bracket of two ghosts vanishes.
In this section, we regard $(C,c)$ as configuration variables
and $(-b/\kappa,\pi)$ as their conjugate momenta,
with the brackets of \cref{ss:4:brk,ss:4:bfv}.
Each orbit carries its given symplectic form.

\begin{thm}\label{thm:12:spl}
There is a formal symplectic change of variables $\Psi$
from the product of $\clR$
with two canonical pairs $(u,P_u),(v,\beta)$ to $\clF$.
Here $P_u$ and $\beta$ denote the momenta
conjugate to $u$ and $v$, respectively.
The degrees of the pairs are $(0,0)$ and $(1,-1)$.
The variables $u,v$ take values in $V'_{k+1}$.
By the duality of the complementary summands in \cref{ss:2:sdr},
their conjugate momenta $P_u,\beta$ take values in $V'_{-k-1}$.
\begin{enumerate}[leftmargin=2em,itemsep=2pt]
\item
The restriction of $\Psi$ to $u=P_u=v=\beta=0$ is $j_{\clF}$.
\item
The BFV charge splits as
\begin{equation}\label{eq:12:spl}
 \Psi^*\clQ=\clQ_{\rres}-(P_u,v)_4.
\end{equation}
\end{enumerate}
\end{thm}

\begin{proof}
\emph{Step 1. The configuration variables.}
The configuration map in \eqref{eq:5:chr} sends $(\lambda,u,\gamma,v)$
to $(C,c)$, with $c=\Ad_H\gamma-((\rmd\exp)_u v)H^{-1}$.
Its derivative is invertible in the Sobolev spaces of \eqref{eq:4:scl}.
On each orbit $\clO_i$, put $I_i=\Ad_{H(z_i)}A_i$.
In these coordinates,
\begin{equation}\label{eq:12:act}
 Q\lambda=Q\gamma=Qv=0,\quad Qu=v,\quad QA_i=-[\gamma,A_i]
\end{equation}
by \eqref{eq:5:nQ}.
We give the new pairs canonical brackets $\{u,P_u\}=\id$ and $\{v,\beta\}=\id$,
where $\id$ means that testing the two entries of either bracket
against dual test fields gives their pairing $(\cdot,\cdot)_4$.
The differential is the bracket with the charge in the first slot.

\emph{Step 2. The momenta.}
Consider the configuration
map $(\lambda,u,\gamma,v)\mto(C,c)$ of \eqref{eq:5:chr}.
At each $s$, its derivative
maps $(\frh\oplus V'_{k+1})\oplus(\frh\oplus V'_{k+1})$
isomorphically onto $V_k\oplus V_{k+1}$.
Indeed, it is block triangular since $C$ is independent of $\gamma,v$,
and both diagonal blocks are invertible by \cref{ss:5:chr}.
Dualizing the inverse gives a map
\[
 (\frh\oplus V'_{-k-1})\oplus(\frh\oplus V'_{-k-1})
 \lto V_{-k}\oplus V_{-k-1}.
\]
In the order $(\lambda,u,\gamma,v)$,
the conjugate momenta are $(-p_0,P_u,\pi_0,\beta)$.
The cotangent lift sends this covector
to the covector $(-b/\kappa,\pi)$ conjugate to $(C,c)$ by the inverse transpose
of the derivative of this map with respect to the graded pairing.
This preserves the tautological one-form, whose value on a variation
is the pairing of the momentum with the variation of the configuration.
The momentum conjugate to $\lambda$ is $-p_0$.

To incorporate the orbit change,
first apply the time-one Hamiltonian flow in the new variables.
For an observable $F$, let $\dot F$ denote its derivative
with respect to the flow parameter $t\in[0,1]$.
We use the convention $\dot F=\{F,\clH\}$ with Hamiltonian
\begin{align*}
 \clH\ceq\sum_i\int_{S^1}\pair{A_i}{u(s,z_i)}\,\rmd s.
\end{align*}
It sends $A_i$ to $\Ad_{H(z_i)}A_i$ and translates $P_u$
by the integral of the negative $u$-derivative of $\clH$ along the flow.
At each $s$, testing the $u$-derivative
against $\delta u\in V'_{k+1}$ gives $\sum_i\pair{A_i}{\delta u(z_i)}$.
Since $P\delta u=0$, the representative of this functional
in $V'_{-k-1}$ is $(1-P)\Delta A$.
Thus the translation stays in $V'_{-k-1}$ even when $\sum_iP_\frh A_i\ne0$.
The flow fixes the other coordinates.
The composition with the cotangent lift is symplectic.

Write $\clQ_0=\clQ_{\rres}-(P_u,v)_4$, with the residual charge now using $A_i$.
By \eqref{eq:12:act}, the transformed charge and $\clQ_0$ induce
the same differential on all configuration and orbit variables.
Their difference is independent of momenta.
To compare the terms involving $A_i$, let $U_v\ceq H^{-1}(\rmd\exp)_u v$
be the left logarithmic derivative of $H$ in the direction $v$.
Set $u_i\ceq u(z_i)$ and $v_i\ceq v(z_i)$.
Write $P_u(t)$ for the momentum at time $t$
of the Hamiltonian flow generated by $\clH$.
Pairing its change over $0\le t\le1$ with $v$ gives
\begin{align}
 (P_u(1)-P_u(0),v)_4
 &=-\sum_i\int_{S^1}\int_0^1
     \pair{\Ad_{\exp(tu_i)}A_i}{v_i}\,\rmd t\,\rmd s
   =-\sum_i(A_i,U_v(z_i))_1 ,
 \label{eq:12:spn}
\end{align}
where the last equality uses the differential of the exponential.

The contribution of the orbit variables
to the transformed BFV charge is $\sum_i(A_i,\gamma-U_v(z_i))_1$.
By \eqref{eq:12:spn}, the terms containing $U_v$ cancel
the term $-(P_u(1)-P_u(0),v)_4$ from the translation of $P_u$.
Before the translation, the cotangent part of the charge is $-(P_u,v)_4$,
since it is linear in the momenta and induces
the configuration part of \eqref{eq:12:act} on $\lambda,u,\gamma,v$.
Thus the difference $\clE$ between the transformed charge and $\clQ_0$ is
\begin{align}
 \clE=\kappa^{-1}(\pd_s C,c)_4-(\pd_s\lambda,\gamma)_1,
 \label{eq:12:err}
\end{align}
expressed via \eqref{eq:5:chr}.

\emph{Step 3. The spatial derivative.}
Since $\clE$ depends on configuration variables alone, $\{\clE,\clE\}=0$.
The master equations for $\clQ_0+\clE$ and $\clQ_0$ imply $\{\clQ_0,\clE\}=0$.
On functions of the configuration variables, write $\du\ceq\{\clQ_0,-\}$
for the differential given by $\du u=v$, $\du v=\du\lambda=\du\gamma=0$
and extended to spatial derivatives by commuting with $\pd_s$.
The restriction of $\clE$ to $u=0$ vanishes even for arbitrary $v$,
by $c=\gamma-v$ and $Pv=0$.

Let $N_u$ count the total number of $u,v$ factors, including their derivatives.
Define the odd derivation $\sigma_u$ by $\sigma_u v=u$
and zero on the remaining configuration variables.
Since $\du$ and $\sigma_u$ are both odd,
their graded commutator is $[\du,\sigma_u]=\du\sigma_u+\sigma_u\du=N_u$.
As in \cref{ss:5:par}, $N_u$ acts by $m$
on terms of total degree $m$ in $u,v$ and their derivatives.
Since $\clE$ vanishes at $u=v=0$, only $m>0$ occurs in its expansion.
We can therefore apply $N_u^{-1}$ to $\clE$
by dividing each homogeneous term by its degree.
Since $\du$ commutes with $N_u$ and $\du\clE=0$, we obtain
\begin{align}\label{eq:12:W}
 W\ceq\sigma_u N_u^{-1} \clE,\quad \clE=\du W.
\end{align}

Since $\clE$ is linear in the ghosts,
$W$ depends only on $u,\lambda$ and has order at least two in $u$.
The exponential $\exp(\{W,-\})$ denotes
the formal exponential of the derivation $F\mapsto\{W,F\}$.
It acts by pullback along a translation of momenta
that is the identity at $u=0$.
It sends $\clQ_0+\clE$ to $\clQ_0$,
since $\{W,\clQ_0\}=-\clE$ and $\{W,\clE\}=0$.
This final change gives $\Psi$.

\emph{Step 4. Identification of the section.}
At $u=0$, we have $C=\kappa\lambda$ and $c=\gamma-v$ for arbitrary $v$.
The decomposition $V_{k+1}=\frh\oplus V'_{k+1}$ gives $\gamma=Pc$ and $v=-c'$.
Dually, pairing $\pi$ with $\delta\gamma-\delta v$
gives $\pi_0=P\pi$ and $\beta=-\pi'$.
For variations of $\lambda$ alone, we have $\delta C=\kappa\delta\lambda$
and $\delta c=0$, hence $p_0=Pb$.
The charge in \eqref{eq:12:spl} acts on the new pairs by $Qu=v$,
$Qv=0$, $Q\beta=-P_u$ and $QP_u=0$ in the split coordinates.
Thus the subspace $u=P_u=v=\beta=0$, the zero section of the two new pairs,
is invariant under this differential.
Therefore, $\pi'=0$ and $Q\pi'=0$ there.
The equation $Q\pi'=0$ reduces to $(1-P)\clG=0$ since $c=\gamma$
and $\pi=\pi_0$ both take values in $\frh$.
By \eqref{eq:2:h}, it has the unique solution $b'=h_\lambda\Delta A$.
This gives \eqref{eq:5:j}.
\end{proof}

%%%%%%%%%%%%%%%%%%%%%%%%%%%%%%%%%%%%%%%%
\subsection{The pullback of the residual coordinates}
\label{ss:12:exp}

The formal inverse $\Psi^{-1}$ of \cref{thm:12:spl} recovers
both the residual fields and the two canonical pairs.
The projection $p_{\clF}$ keeps only the residual fields.
We now compute the pullbacks of the residual coordinates
by $\iota=p_{\clF}^*\colon\Obs(\clR)\to\Obs(\clF)$.
As in \cref{ss:4:obs}, we integrate each coordinate against
a smooth test function on $S^1_s$ before applying $\iota$.
Given the original fields, solve \eqref{eq:5:chr} at each $s\in S^1_s$
for $u(s)\in V'_{k+1}$ and $\lambda(s)\in U_\tau$, and set $H=\exp u$.
The resulting loop $\lambda$ is the pullback of the residual coordinate.
The pullbacks of the orbit variables $A_i$ and the momentum $p_0$ are
\begin{align}\label{eq:12:exp}
 \iota A_i=\Ad_{H(z_i)^{-1}}I_i,\quad
 \iota p_0=P\bigl(\Ad_{H^{-1}}b+H^{-1}\pd_s H\bigr).
\end{align}
Here $H^{-1}$ is the periodic transformation that puts $C$ on the Cartan slice.
The further shift from $p_0$ to $p$ in \eqref{eq:1:mom}
arises only when we express the kernel on the cover in holomorphic coordinates.
The ghost $\gamma$ is given by \eqref{eq:5:chr},
and $\iota\pi_0=P\Ad_{H^{-1}}\pi$.

We now derive the term $P(H^{-1}\pd_s H)$ in \eqref{eq:12:exp}
from the translation of momenta generated by $W$ in \eqref{eq:12:W}.
Take a radial parameter $t\in[0,1]$, put $H_t\ceq e^{tu}$ and let $C_t$
be the value of $C$ in \eqref{eq:5:chr} with $H_t$ in place of $H$.
Write $\delta W/\delta\lambda$ for the variational derivative of $W$
with respect to $\lambda$ using the pairing $(\cdot,\cdot)_1$.
To obtain the integral formula for $W$ in \eqref{eq:12:rad},
scale $(u,v)$ to $(tu,tv)$ and integrate against $\rmd t/t$ from zero to one.

On a monomial of positive degree $m$ in $u,v$ and their derivatives,
this gives the factor $\int_0^1 t^{m-1}\,\rmd t=1/m$ in $N_u^{-1}$.
The derivation $\sigma_u$ then replaces $v$ by $u$.
Since $(\rmd\exp)_{tu}u=u H_t$, we obtain
\begin{align}\label{eq:12:rad}
 W=-\kappa^{-1}\int_0^1(\pd_s C_t,u)_4\,\rmd t,\quad
 \frac{\delta W}{\delta\lambda}
 =P\int_0^1\Ad_{H_t^{-1}}\pd_s u\,\rmd t
 =P(H^{-1}\pd_s H).
\end{align}
The formula for $\delta W/\delta\lambda$ in \eqref{eq:12:rad} follows
by integration by parts on the circle and the variation
$\delta_\lambda C_t=\kappa\Ad_{H_t}\delta\lambda$ of $C_t$ with $u$ fixed.
For the last equality in \eqref{eq:12:rad},
apply the differential of the exponential to $\pd_s u$
and translate to the identity on the left,
which gives $H^{-1}\pd_s H=\int_0^1\Ad_{H_t^{-1}}\pd_s u\,\rmd t$.

Before the translation by $W$,
the cotangent lift identifies $P\Ad_{H^{-1}} b$ with $p_0$,
since the inverse ghost formula $c=\Ad_H\gamma-((\rmd\exp)_u v)H^{-1}$
is independent of $\lambda$.
The pullback $\exp(\{W,-\})$ sends $p_0$
to $p_0-\delta W/\delta\lambda$ because $\{p_0,\lambda\}=1$.
Solving for the split momentum proves \eqref{eq:12:exp}.

In particular, \eqref{eq:12:exp} agrees
with the projection in \cref{thm:5:par}.
The ghost momentum formula follows
by differentiating the inverse ghost formula in $\gamma$.
The construction is local near a loop $\lambda$ in $U_\tau$
and does not require a choice of coordinates $\xi^a$ conjugate to the $\mu_a$.

%%%%%%%%%%%%%%%%%%%%%%%%%%%%%%%%%%%%%%%%
\subsection{Closedness of the one-form defining the momentum shift}
\label{ss:12:sgn}

The difference $\clE$ between the transformed BFV charge and $\clQ_0$
in \eqref{eq:12:err} is the differential of $W$ in the $u$ variables
by \eqref{eq:12:W}.
We verify directly that the corresponding one-form is closed.
For this calculation, keep the loop $\lambda\colon S^1_s\to U_\tau$ fixed
under variations $\delta$ in the gauge chart.
At each $s$, put $B_C\ceq D_E-\ad C\colon V_{k+1}\to V_k$.
Its transpose with respect to $(\cdot,\cdot)_4$ acts pointwise in $s$
as $B_C^t\colon V_{-k}\to V_{-k-1}$.
A tangent vector to the chart
at fixed $\lambda$ is a loop $\delta u$ in $V'_{k+1}$.
Right translation sends it pointwise
to $X=((\rmd\exp)_u\delta u)H^{-1}\in V_{k+1}$.
We use $X$ to evaluate the one-form on this tangent vector.
Thus $X=(\delta H)H^{-1}$.
Similarly, put $V\ceq(\pd_s H)H^{-1}$.
Then
\begin{align*}
 \delta C=B_C X,\quad
 \pd_s C=\kappa\Ad_H\pd_s\lambda+B_C V.
\end{align*}
Since $B_C^t=-B_C$ and $B_C\Ad_H\gamma=0$,
the part involving $\gamma$ cancels from \eqref{eq:12:err}.
The rest is the one-form $\alpha(X)=-\kappa^{-1}(\pd_s C,X)_4$
on the gauge chart, evaluated at $\delta u=v$.

Let $\delta_X,\delta_Y$ denote two commuting coordinate variations
with right logarithmic derivatives $X,Y$,
and write $\rmd\alpha$ for the exterior derivative of $\alpha$ on this chart.
The right Maurer--Cartan identity gives $\delta_XY-\delta_YX=[X,Y]$.
Hence
\begin{align*}
 -\kappa\,\rmd\alpha(X,Y)
 &= (\pd_s B_C X,Y)_4-(\pd_s B_C Y,X)_4
                         +(\pd_s C,[X,Y])_4\\
 &= ([\pd_s,B_C]X,Y)_4+(\pd_s C,[X,Y])_4=0.
\end{align*}
Here $\pd_s B_C X$ means $\pd_s(B_C X)$.
In the last line, we used $[\pd_s,B_C]X=-[\pd_s C,X]$
and invariance of the bilinear form.
This checks closedness directly, including the sign
which fixes the momentum translation in \eqref{eq:12:exp}.

Thus the symplectic splitting of \cref{thm:12:spl}
realizes the projection $p_{\clF}\colon\clF\to\clR$
of \cref{thm:5:par} as the projection onto the residual factor
in canonical coordinates.
In particular, it gives a symplectic explanation
of the Poisson property of $p_{\clF}^*$
established in \cref{thm:8:poi}.

%%%%%%%%%%%%%%%%%%%%%%%%%%%%%%%%%%%%%%%%%%%%%%%%%%%%%%%%%%%%%%%%%%%%%%%%%%%%%%%%
\subsection*{Acknowledgements}

The author thanks Vincent Caudrelier, Ryan Cullinan, Beno\^{i}t Vicedo,
and Masahito Yamazaki for their talks at the conference
``Unification of Integrable Systems 2026,''
held at Kyoto University in December 2026,
which inspired the present note.

The author was supported by JSPS KAKENHI Grant Number 26K06762
and the Asahipen Hikari Foundation.

%%%%%%%%%%%%%%%%%%%%%%%%%%%%%%%%%%%%%%%%%%%%%%%%%%%%%%%%%%%%%%%%%%%%%%%%%%%%%%%%
\subsection*{Use of AI tools}

During the preparation of this note, 
the author used OpenAI's ChatGPT (GPT-6.2 and GPT-6.3)
to assist with theoretical development, illustrative examples,
\LaTeX{} and TikZ coding, literature discovery, and editorial revision.
All arguments, computations, and references were independently verified
by the author.
The author takes full responsibility for the final content.

%%%%%%%%%%%%%%%%%%%%%%%%%%%%%%%%%%%%%%%%%%%%%%%%%%%%%%%%%%%%%%%%%%%%%%%%%%%%%%%%
%%%%%%%%%%%%%%%%%%%%%%%%%%%%%%%%%%%%%%%%%%%%%%%%%%%%%%%%%%%%%%%%%%%%%%%%%%%%%%%%

\end{document}